\documentclass[onecolumn,amsmath,amssymb,floatfix,nature,shownopacs,footinbib,superscriptaddress]{revtex4-1} 
\usepackage{amsmath,amssymb,natbib,bm,epsf,color}

\usepackage{hyperref}
\usepackage{etoolbox}
\appto\UrlBreaks{\do\-}

\usepackage[caption=false]{subfig}
\usepackage{graphicx}
\usepackage{color}
\usepackage{amsmath}
\usepackage{booktabs}
\usepackage{siunitx}
\usepackage{bbm}
\usepackage{dutchcal}
\usepackage{bbold}
\usepackage{placeins}

\usepackage{soul}

\AtBeginDocument{%
  \heavyrulewidth=.08em
  \lightrulewidth=.05em
  \cmidrulewidth=.03em
  \belowrulesep=.65ex
  \aboverulesep=.4ex
  \belowbottomsep=.65ex
}
\begin{document}

\title{Characterizing urban mobility pattern shifts during holidays: connecting urban structure and network reorganization}

\author{Federico Bellisardi}\email{fbellisardi@ifisc.uib-csic.es}\affiliation{Instituto de F\'{\i}sica Interdisciplinar y Sistemas Complejos IFISC (CSIC-UIB), Campus UIB, 07122 Palma de Mallorca, Spain}

\author{Erjian Liu}\affiliation{School of Systems Science, Beijing Jiaotong University, Beijing 100044, China}

\author{Massimiliano Luca}\affiliation{Mobile and Social Computing Lab, Fondazione Bruno Kessler, Via Sommarive 18, 38123, Povo (TN), Trento, Italy}\altaffiliation{Work done while at Instituto de F\'{\i}sica Interdisciplinar y Sistemas Complejos IFISC (CSIC-UIB)}

\author{Bruno Lepri}\affiliation{Mobile and Social Computing Lab, Fondazione Bruno Kessler, Via Sommarive 18, 38123, Povo (TN), Trento, Italy}

\author{Mattia Mazzoli}\affiliation{ISI Foundation, Via della Rocca 20, Turin, Italy}

\author{Jos\'e J. Ramasco}\affiliation{Instituto de F\'{\i}sica Interdisciplinar y Sistemas Complejos IFISC (CSIC-UIB), Campus UIB, 07122 Palma de Mallorca, Spain}

\begin{abstract}
Urban mobility emerges from the interplay between human activity patterns and the spatial organization of cities. While the transition from working days to holidays relaxes routine activity constraints, little is known about how the resulting reorganization of mobility networks varies across cities and relates to their underlying urban structure. Here, we analyze geolocated social media data collected between 2015 and 2022 across 56 metropolitan areas worldwide, combining mobility network analysis, deep learning, and explainable artificial intelligence. We find substantial heterogeneity in the stability of mobility networks across temporal regimes, with flow overlap ranging from 63.6\% to 88.3\% and city rankings remaining largely consistent across spatial resolutions. 
Despite this heterogeneity, a city-scale Deep Gravity model reproduces working-day and holiday mobility flows with comparable accuracy.
Changes in the explanatory importance of population, travel distance, and retail facilities are significantly associated with greater network reorganization, even after accounting for regional differences. Furthermore, cities preserving their mobility network structure tend to retain a similar hierarchy of urban attractors. Our findings establish temporal mobility stability as a multidimensional property of urban systems and provide a framework for understanding how the functional organization of cities shapes their mobility responses to recurrent changes in human activities. These insights have implications for urban planning and transport systems that account for the changing use of urban space across temporal contexts.

\end{abstract}

\maketitle

\smallskip

\section*{Introduction}

Human mobility follows recurrent temporal rhythms. On working days, a large share of trips is organized around commuting to workplaces and schools, whereas on weekends and public holidays people visit a broader set of places for leisure, shopping, social activities and services \cite{Axhausen2002Rhythms,Schlich2004Leisure,Lockwood2005Weekend}. These activities are constrained by where homes, jobs and services are located and by the time available to reach them \cite{Hagerstrand1970People,Cervero1997ThreeDs}. Individual trajectories are highly regular, with a few frequently visited locations accounting for most movements \cite{Gonzalez2008Mobility,Song2010Predictability,Pappalardo2015Returners,Alessandretti2018Conserved}, and visits to urban locations follow simple regularities in frequency and distance \cite{Schlapfer2021Visitation}. At the aggregate level, these movements reveal how activity is concentrated in a few hotspots and how cities are organized around one or several centres \cite{Roth2011Polycentric,Louail2014UrbanStructure,Barthelemy2016Cities}. The way mobility changes across the week therefore reflects the organization of cities: where activity concentrates when work-related constraints are relaxed, and which connections between locations persist from working days to holidays \cite{Grauwin2015Comparative}.

Digital traces have made it possible to observe these patterns at high spatial and temporal resolution \cite{Barbosa2018Review,Pappalardo2023Future}. Mobile phone records have been used to map the temporal use of urban space \cite{Ratti2006MobileLandscapes,Toole2012LandUse,Lenormand2015LandUse}, to estimate origin--destination (OD) flows \cite{Calabrese2011OD,Colak2015CellPhone} and to characterize the spatial structure of cities \cite{Louail2014UrbanStructure,Blondel2015Survey}. Geolocated social media data provide a complementary and publicly accessible source \cite{jurdak2015} covering many cities worldwide \cite{Noulas2012TaleCities,Hawelka2014Twitter}. Mobility inferred from Twitter has been cross-checked against census and mobile phone data \cite{Lenormand2014CrossChecking} and used to compare cities at the global scale \cite{Lenormand2015HumanDiffusion,Lamanna2018Immigrant,Mazzoli2019RecurrentMobility}. In these studies, aggregated movements are naturally represented as OD networks, in which nodes are spatial units and weighted links encode the flows between them \cite{Louail2015MobilityNetworks,Bassolas2019Hierarchical}. Comparing such networks requires a measure of similarity between flow distributions. The Common Part of Commuters (CPC), which quantifies the fraction of flows shared by two OD matrices, has become a standard choice for comparing observed and modelled mobility networks \cite{Gargiulo2012Commuting,Lenormand2012Commuting,Lenormand2016TripDistribution}.
However, network similarity alone does not show whether the same urban features remain important for predicting flows in both regimes. Land use, density, the mix of activities and the distribution of points of interest (POIs) shape where trips start and end \cite{Cervero1997ThreeDs,Ewing2010BuiltEnvironment,Yuan2012Functions,DeNadai2016Jacobs}, and differences in urban mobility across cities have been related to the spatial distribution of places \cite{Noulas2012TaleCities}. 
Moreover, comparing how mobility changes between working days and holidays across cities remains challenging. Most analyses of weekly variation focus on a single city, a single transport mode or a single type of dataset \cite{Lockwood2005Weekend,Zhong2016Variability,McKenzie2020Sharing}, while travel surveys and census data often have limited spatial resolution or are restricted to a generic working day \cite{Lenormand2014CrossChecking}. When several cities are considered, diverse methodologies in data collection and processing can hide differences between them \cite{Kung2014Commuting,Tizzoni2014Proxies}, and the population represented by digital traces varies across datasets and places \cite{Wesolowski2013Biases,Sloan2015Geotag}. Cities also differ in size and spatial structure, while measured patterns depend on how urban boundaries are defined \cite{Arcaute2015Scaling,Dijkstra2019FUA} and on the spatial scale used, a manifestation of the modifiable areal unit problem \cite{Fotheringham1991MAUP,Masucci2013GravityRadiation} and of the related uncertain geographic context problem \cite{Kwan2012UGCoP}. Moreover, OD matrices are large, sparse and heterogeneous, which makes them difficult to summarize and compare directly \cite{Louail2015MobilityNetworks}. 
As a result, there is a lack of a consistent framework for comparing urban mobility shifts between working days and holidays, which characterizes network rearrangements in light of the underlying urban attractors, such as POIs, land-use and population across cities worldwide.

Here, we address this gap using geolocated Twitter data collected between 2015 and 2022 in 56 metropolitan areas and processed with a common pipeline. For each city, we build separate OD networks for working days and holidays, the latter including weekends and public holidays, within its functional urban area \cite{Dijkstra2019FUA}. We first compare the two networks through CPC, which measures the overlap between the relative flows connecting the same pairs of locations in the two regimes \cite{Lenormand2012Commuting}. Because CPC is computed on a given spatial partition, we test whether comparisons across cities are robust to spatial resolution by aggregating flows into nested grids of 1, 2 and 4\,km. We find that CPC varies substantially across cities, from 0.64 to 0.88, and that the ranking of cities is largely preserved across resolutions, although CPC values increase with cell size.

In order to link observed shifts in network structure across the two regimes to changes in urban drivers, we employ state-of-the-art models of mobility informed by urban structure features. Gravity and radiation models describe flows in terms of population and distance \cite{Zipf1946Gravity,Simini2012Radiation,Lenormand2016TripDistribution}, whereas Deep Gravity models learn nonlinear relationships between flows and a large set of geographic features describing local aspects of urban structure, such as land-use, POI and road types \cite{Simini2021DeepGravity,Luca2023DeepLearning}. The calibrated Deep-Gravity allows us to examine how the relevance of urban locations changes during holidays with respect to working days. Explanation methods based on Shapley values (SHAP) quantify the contribution of each feature to the predictions of such models \cite{Lundberg2017SHAP,Lundberg2020TreeSHAP} and have been used to extract spatial effects from machine-learning models of urban mobility \cite{Li2022SHAP}. We therefore model flows separately for working days and holidays in each city and analyse the SHAP values shift from working to holiday periods. We test the significance of population, trips distance and urban structure importance shifts from working to holidays periods as potential drivers of the CPC of cities around the globe, accounting for regional differences, via a fixed-effect regression model. We find that population, trip distance and retail count at trip origins are significantly associated with lower stability of mobility networks between the two periods, whereas health facilities and natural land-use exhibit less significant effects in the same direction. 
These results connect observed mobility reorganization across working and holiday periods with local demographics and urban features where mobility originates. This reflects a shift in demand and use of local urban features between periods that is consistent across regions and it may inform urban planning of city areas characterized by high retail and population densities.

\section*{Methods}\label{sec:methods}

\subsection*{Mobility data collection and preprocessing}

We analysed geolocated Twitter data collected between 2015 and 2022 to reconstruct human mobility patterns across 56 metropolitan areas. Tweets containing valid geographic coordinates were retrieved within predefined urban bounding boxes, ensuring consistent spatial coverage across cities. Each record included a user identifier, timestamp, and geographic coordinates, which were used to reconstruct individual mobility trajectories.

To separate distinct temporal mobility regimes, all observations were assigned to either a working-day (WD) or a holiday (HD) context on the basis of local calendars and temporal metadata. Weekdays (Monday-Friday) were grouped as working days, whereas weekends and public holidays were grouped as holidays. This partition was designed to contrast mobility dominated by work- and school-related activity with mobility more strongly associated with leisure and non-routine behaviour.

For each city, space was discretized into a regular grid of 1\,km $\times$ 1\,km cells covering the functional urban area. We also repeated selected analyses at coarser resolutions (2\,km and 4\,km) to assess robustness to spatial aggregation. For each temporal context, we constructed origin-destination (OD) matrices by counting trips, defined as consecutive geolocated tweets of the same resident user within the same temporal context, between pairs of grid cells within the observation period. These OD matrices define weighted mobility networks, in which nodes represent spatial cells and edge weights encode the intensity of flows between locations. The number of trips per city and regime is reported in Supplementary Table S1.


To reduce noise, we applied three filters. First, we excluded users with an average posting rate above 3 tweets per hour over their active period, as indicative of automated accounts. Second, we discarded users with fewer than 3 geolocated tweets. Third, we removed individual tweets implying a travel speed above 900 km/h relative to the same user's previous tweet, as indicative of geolocation errors or non-human behaviour. These thresholds are conservative versions of previously adopted filtering pipelines \cite{Mazzoli2019RecurrentMobility, Hawelka2014Twitter, jurdak2015}. All downstream analyses were performed separately for working-day and holiday mobility networks.

The magnitude of detected resident users in each city scales approximately linearly with its population (log--log slope 0.90, 95\% CI 0.65--1.16; $r=0.70$)(Supplementary Section~3, Fig.~S2 and Table~S2).

\subsection*{Mobility metrics}

To compare mobility patterns between WD and HD, we first normalize the origin-destination flows within each regime. Let $n_{ij}^{WD,HD}$ denote the number of trips from cell $i$ to cell $j$ in each regime. The corresponding share of trips is defined as
\begin{equation}
    f_{ij}^{WD,HD}=\frac{n_{ij}^{WD,HD}}{\sum_{k,l}n_{kl}^{WD,HD}}.
\end{equation}
This normalization allows us to compare the relative distribution of flows independently of the total number of trips observed in each regime.

To identify changes in mobility between regimes at the origin-destination level, we computed the asymmetry $d_{ij}$ for each OD pair and aggregated it at the cell level. For each directed OD pair, we define its asymmetry as
\begin{equation}\label{eq:asymmetryij}
    d_{ij}=\frac{f_{ij}^{\mathrm{HD}}-f_{ij}^{\mathrm{WD}}}{f_{ij}^{\mathrm{HD}}+f_{ij}^{\mathrm{WD}}}, \qquad d_{ij}\in[-1,1].
\end{equation}

with $d_{ij}=-1$ for routes that are active only on weekdays, and $d_{ij}=1$ for routes that are active only on holidays.
To visualize where the outflows change between regimes, we aggregated $d_{ij}$ at the cell level. Let $O_i^{R}=\sum_j f_{ij}^{R}$ be the share of trips leaving cell $i$ in regime $R$. The flow-weighted sum of the asymmetries of the pairs leaving $i$ equals the change in its outflow share, $\sum_j d_{ij}\,(f_{ij}^{\mathrm{HD}}+f_{ij}^{\mathrm{WD}})=O_i^{\mathrm{HD}}-O_i^{\mathrm{WD}}$. We normalize this change by its total over all cells:
\begin{equation}\label{eq:asymmetryi}
    d_i = 100\,\frac{O_i^{\mathrm{HD}}-O_i^{\mathrm{WD}}}{\sum_k \left|O_k^{\mathrm{HD}}-O_k^{\mathrm{WD}}\right|}.
\end{equation}
Thus $d_i$ is the percentage of the total redistribution of outflows between regimes that occurs in cell $i$, and $\sum_i |d_i| = 100$. Negative values indicate cells with a larger share of outflows on working days, and positive values cells with a larger share on holidays. Since both regimes are normalized, $\sum_i (O_i^{\mathrm{HD}}-O_i^{\mathrm{WD}})=0$, so positive and negative values each sum to 50.

While asymmetry describes the direction and magnitude of changes in individual OD pairs and cells, we need a network-level measure to summarize the overall similarity in connectivity between the two mobility regimes' networks. We use the Common Part of Commuters (CPC), which measures the overlap between two mobility networks independently of geographic distance \cite{Lenormand2012Commuting}. Using the normalized flows, CPC is defined as
\begin{equation}
    \mathrm{CPC}=\sum_{i,j}\min\left(f_{ij}^{\mathrm{WD}},f_{ij}^{\mathrm{HD}}\right)
    =1-\mathcal{D}_{\mathrm{OD}},
    \label{eq:cpc_def}
\end{equation}
where $\mathcal{D}_{\mathrm{OD}}=\frac{1}{2}\sum_{i,j}|f_{ij}^{\mathrm{WD}}-f_{ij}^{\mathrm{HD}}|$ is the total-variation distance between the two distributions. The sums include all OD pairs observed in at least one regime. CPC ranges from 0, when the distributions have no overlap, to 1, when they are identical. Higher values therefore indicate greater similarity in the relative distribution of flows between working days and holidays.

\subsection*{City-scale Deep-Gravity model for mobility flow generation}

To test whether mobility flows under different temporal regimes can be explained from the built environment, we implemented a City-Scale Deep-Gravity-like (CSDG) model inspired by the Deep Gravity framework introduced by Simini et al. \cite{Simini2021DeepGravity}. The model extends classical gravity-based flow generation by learning nonlinear interactions between origin features, destination features, and geographic separation.

For each ordered pair of locations $(l_i,l_j)$, the model takes as input a 29-dimensional feature vector,
\[
\mathbf{x}(l_i,l_j)=\mathrm{concat}[\mathbf{x}_i,\mathbf{x}_j,r_{i,j}],
\]
where $\mathbf{x}_i$ and $\mathbf{x}_j$ are 14-dimensional vectors describing the characteristics of the origin and destination cells, respectively, and $r_{i,j}$ is the geographic distance between them. The 14 descriptors characterizing each location are organized into four groups: population (one feature), land use (five features), road infrastructure (three features), and points of interest (POIs, five features). Land-use descriptors capture the area occupied by residential, commercial, industrial, retail, and natural land, while road infrastructure descriptors quantify the total length of main, residential, and other roads. POI descriptors count establishments and facilities associated with transport, food and beverage, health, education, and retail. Geographic descriptors were derived from Overture Maps \cite{OvertureMaps}. To ensure comparability across spatial units of different sizes, all extensive variables were normalized by cell area before model fitting, yielding population density, land-use fractions, road length per unit area, and POI densities. The 14 location-specific descriptors are evaluated separately at the origin and destination, yielding 28 spatial inputs in addition to the geographic distance between the two cells. The corresponding feature categories are reported in Table~\ref{tab:model_summary_3dec}.

The neural architecture consists of four fully connected layers with hidden dimensions 64, 32, \ldots, culminating in a scalar score $s(l_i,l_j)$ for each origin-destination pair. Hidden layers use hyperbolic tangent activations. For a fixed origin $i$, destination scores are converted into a probability distribution over all candidate destinations using a softmax function,
\[
p_{i,j} = \frac{e^{s(l_i,l_j)}}{\sum_k e^{s(l_i,l_k)}}.
\]
Predicted flows are then obtained by multiplying these probabilities by the observed total outflow $O_i$ from the origin,
\[
y(l_i,l_j)=O_i\,p_{i,j}.
\]

Model parameters were estimated by minimizing the cross-entropy loss between predicted and empirical destination distributions,
\[
H = -\sum_i \sum_j \frac{y(l_i,l_j)}{O_i} \ln p_{i,j}.
\]
Training was performed for up to 50 epochs using the Adam optimizer with a learning rate of 0.001 and momentum 0.9, with early stopping when performance no longer improved. Models were trained separately for each city and for each temporal regime, thereby allowing context-specific calibration while preserving a common modelling framework across the full dataset.

\subsection*{Evaluation of flow-generation performance}

We evaluated model performance by comparing predicted and observed OD matrices using CPC. Since CPC can also be interpreted as a measure of predictive accuracy, for clarity and to avoid ambiguity, we distinguish between its two uses throughout the manuscript: we retain the notation CPC when quantifying network similarity across regimes and adopt ACC when evaluating the predictive performance of the Deep Gravity-like model. Both notations refer to the same underlying metric computed separately for working days and holidays. In this setting, ACC measures the extent to which the predicted flow structure overlaps with the empirical one and therefore provides a natural metric of generative accuracy for sparse and heterogeneous mobility networks \cite{Lenormand2012Commuting,Lenormand2016TripDistribution,Simini2021DeepGravity}. High ACC values indicate that the model successfully reproduces the relative organization of flows, rather than only aggregate traffic volumes.

To assess temporal consistency, we compared model performance across regimes within the same city (i.e., WD and HD). This allowed us to test whether the Deep-Gravity framework captures weekday and holiday mobility with comparable fidelity, despite behavioural differences between commuting-dominated and leisure-dominated contexts.

\subsection*{Model interpretability through SHAP analysis}

To identify which urban features drive mobility generation under each temporal regime, we performed model interpretability analysis using SHapley Additive exPlanations (SHAP) \cite{Lundberg2017SHAP,Lundberg2020TreeSHAP}. SHAP attributes the contribution of each input feature to a model prediction relative to a reference expectation, yielding a theoretically grounded decomposition of nonlinear model outputs based on Shapley values from cooperative game theory.

We computed SHAP values separately for working-day and holiday models in each city. Features were grouped into four broad classes: (i) POI composition, including transport, food, health, education, and retail-related categories; (ii) land-use structure, including residential, commercial, industrial, retail, and natural land-cover classes; (iii) population; and (iv) distance. This separation enabled us to assess whether the hierarchy of mobility drivers changes between temporal regimes, and whether those changes differ systematically across cities.

The main objective of the SHAP analysis was not only to identify the most important predictors of flow generation, but also to determine whether cities with similar mobility structure across regimes are also cities in which the same types of urban attractors remain important. In this way, SHAP complements CPC by moving from structural comparison of observed flows to mechanism-level comparison of the urban features generating those flows.

\subsection*{Comparing feature rankings with the Normalized Kendall Tau Distance}

To quantify differences in feature-importance rankings derived from SHAP, we used the Normalized Kendall Tau Distance (NKTD), which measures the proportion of pairwise disagreements between two ranked lists \cite{Kendall1938Rank}. Let $\pi_A$ and $\pi_B$ denote two rankings of the same set of features, where $\pi_A(i)$ is the rank assigned to feature $i$ in ranking $A$. The Kendall Tau distance is
\[
K(\pi_A,\pi_B)=\sum_{i<j}\mathbb{1}\left[(\pi_A(i)-\pi_A(j))(\pi_B(i)-\pi_B(j))<0\right],
\]
where $\mathbb{1}[\cdot]$ is the indicator function. This quantity counts the number of feature pairs whose relative ordering differs between the two rankings. We normalized this value by the maximum possible number of pairwise disagreements, yielding
\[
\mathrm{NKTD}(\pi_A,\pi_B)=\frac{K(\pi_A,\pi_B)}{\binom{n}{2}}=\frac{2K(\pi_A,\pi_B)}{n(n-1)},
\]
where $n$ is the number of ranked features. NKTD ranges from 0 for identical rankings to 1 for perfectly reversed rankings.

We used NKTD in two complementary ways. First, for each city, we computed the distance between the working-day and holiday SHAP rankings,
\[
\mathrm{NKTD}(\pi_c^{\mathrm{working}},\pi_c^{\mathrm{holiday}}),
\]
to quantify temporal stability in the hierarchy of mobility drivers. Low values indicate that the same features govern mobility generation across regimes, whereas high values indicate that the importance of urban attractors is reordered between working-day and holiday conditions. Second, we computed pairwise NKTD values across cities within the same temporal regime to quantify geographic variability in explanatory structure.

Because NKTD depends only on ordinal information, it is insensitive to the absolute scale of SHAP values and therefore provides a natural way to compare explanatory stability across cities and temporal contexts. In combination with CPC, it enables us to distinguish between stability in observed mobility networks and stability in the feature-level mechanisms that generate them.

\section*{Results}

\subsection*{Working-day and holiday mobility patterns}

\begin{figure*}[t]
\centering
\includegraphics[width=\textwidth]{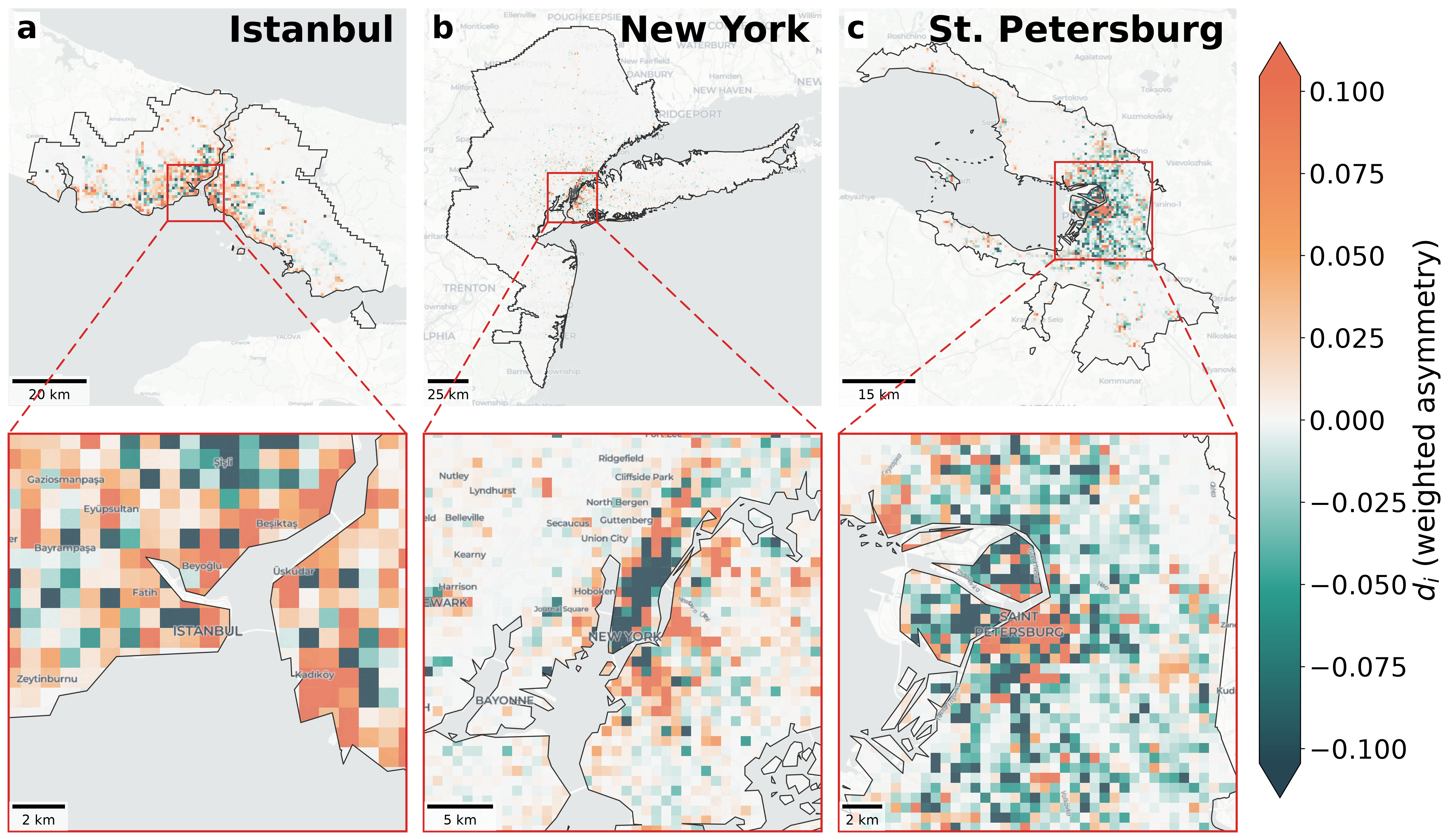}
\caption{\textbf{Spatial distribution of origin-destination asymmetry between working days and holidays.}
(\textbf{a--c}) (top row) Studied areas of Istanbul, New York and St.~Petersburg and enlarged views of their central areas (bottom row), corresponding to the red boxes. Colors show the cell-level asymmetry $d_i$, the percentage of the total redistribution of outflows between working days (WD) and holidays (HD) that occurs in each 1-km cell. Negative values (teal) indicate stronger flows on working days, while positive values (orange) indicate stronger flows on holidays. The color scale is restricted to $[-0.1,0.1]$ to highlight spatial variation; values outside this range are shown with the corresponding endpoint colors. The enlarged views cover approximately 20\,km (St.~Petersburg), 30\,km (New York) and 15\,km (Istanbul) per side. Basemap data: OpenStreetMap contributors and CARTO.}
\label{fig:fig1}
\end{figure*}

We first examine how origin-destination asymmetry varies across space. Figure~\ref{fig:fig1} displays the cell-level $d_i$ in St.~Petersburg, New York and Istanbul, showing where outflows gain relative importance on working days or holidays.

In all three cities, most areas show small asymmetry, while the largest shifts between regimes are concentrated in the central areas and their immediate periphery. In New York, the central business districts and parts of Manhattan show negative asymmetry, indicating stronger outflows on working days, while several peripheral areas, together with Central Park, show positive asymmetry, indicating shifts toward holiday activity. In Istanbul, the historic peninsula and parts of the Asian side show positive asymmetry (stronger on holidays), whereas areas further north, around \c{S}i\c{s}li, show negative asymmetry (stronger on working days). In St.~Petersburg, the pattern is more heterogeneous, with working-day-dominant cells (negative $d_i$) distributed across central and southern areas, while the historic center and northwestern islands show positive asymmetry.

These spatial patterns reflect how outflow structure changes between regimes. To understand whether this spatial reorganization reflects changes in how locations are connected to each other, we next examine the origin-destination flows directly.

\begin{figure*}[t]
\centering
\includegraphics[width=\textwidth]{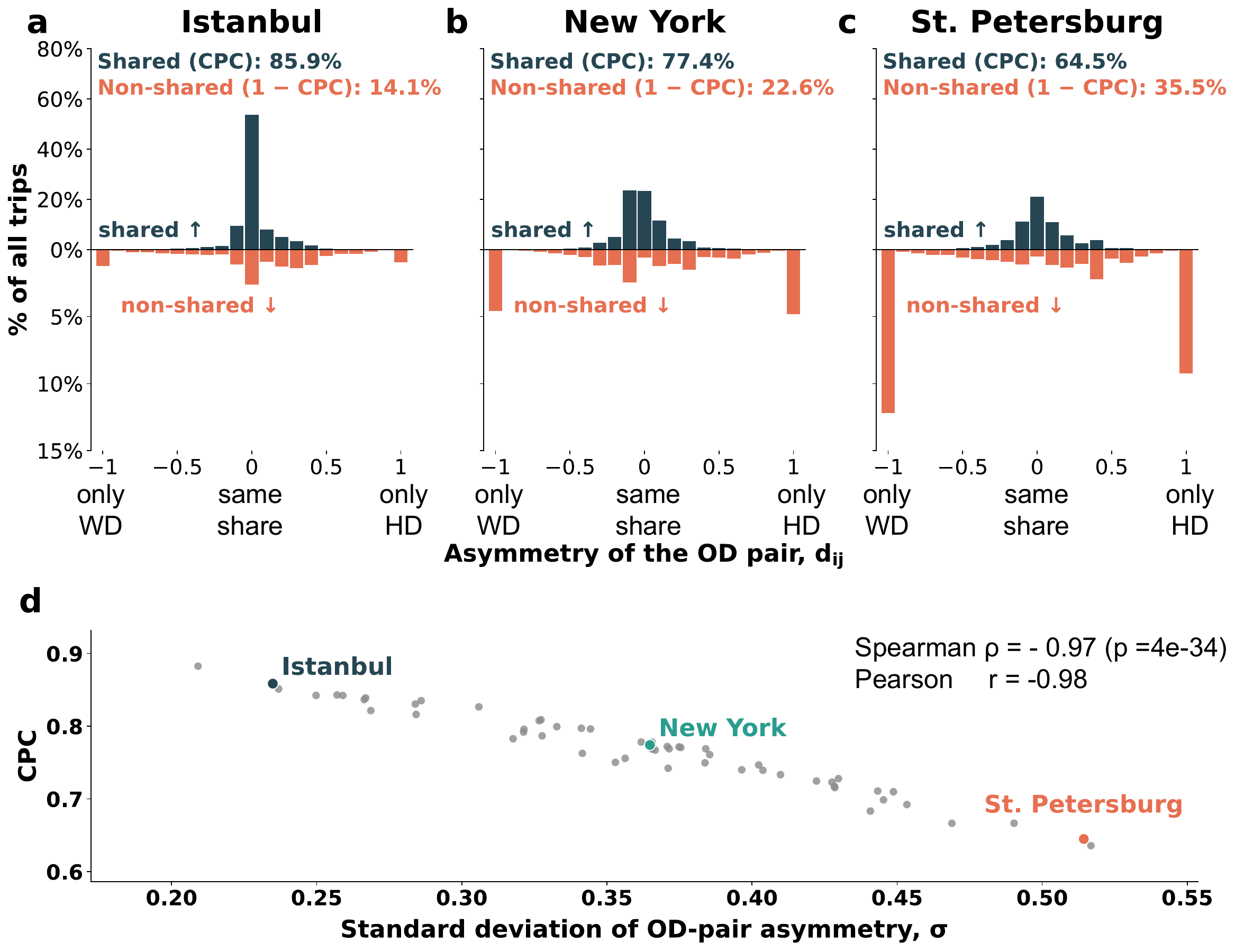}
\caption{\textbf{Shared and non-shared trips between working days and holidays.}
(\textbf{a}) Istanbul, (\textbf{b}) New York and (\textbf{c}) St.~Petersburg. OD pairs are grouped by their asymmetry $d_{ij}$: $-1$ means observed only on working days (WD), 0 means the same share of trips in both regimes, and $+1$ means observed only on holidays (HD). Bars show percentages of all trips. Blue bars, drawn upwards, are the trips common to both regimes and sum to CPC. Orange bars, drawn downwards, are the trips that differ and sum to $1-\mathrm{CPC}$. Blue and orange bars together sum to 100\%, as printed at the top of each panel. Orange values are positive, and their axis is expanded to make small bars visible, so heights cannot be compared between blue and orange. (\textbf{d}) CPC against $\sigma$, the standard deviation of $d_{ij}$ weighted by the share of trips of each pair, for all 56 cities. The three cities of panels a--c are shown in color and the other cities in gray. Spearman and Pearson correlations are reported in the plot.}
\label{fig:od}
\end{figure*}

The CPC measures how similar the commuting flows are between the two regimes. We find CPC values of 0.859 in Istanbul, 0.774 in New York and 0.645 in St.~Petersburg, showing that commuting patterns change the most in St.~Petersburg and the least in Istanbul.

Figure~\ref{fig:od}a--c shows how trips are distributed across OD pairs according to their asymmetry $d_{ij}$, which compares the share of trips of a pair on holidays and on working days. A value near zero means that a pair carries a similar share of trips in both regimes, and we call these pairs poly-functional routes. This describes the balance between regimes, not the volume of trips: a pair with few trips in both regimes can also have $d_{ij}$ near zero. Because the bars count trips rather than pairs, such pairs weigh little in the figure. Values of $-1$ and $+1$ identify pairs observed only on working days or only on holidays, and we call them mono-functional routes. Blue bars show the trips common to both regimes and orange bars the trips that differ. As percentages of all trips, they sum to CPC and $1-\mathrm{CPC}$, respectively, and therefore to 100\% together.

In all three cities, most shared trips lie on routes with small asymmetry: pairs with $|d_{ij}|<0.15$ hold 83\% of the shared trips in Istanbul, 75\% in New York and 67\% in St.~Petersburg. The cities differ in the trips on mono-functional routes, which are 2.2\% of all trips in Istanbul, 9.4\% in New York and 21.4\% in St.~Petersburg. To compare all 56 cities, we summarize the spread of asymmetry across trips with $\sigma$, the standard deviation of $d_{ij}$ weighted by the share of trips of each pair. Cities with larger $\sigma$ have lower CPC (Fig.~\ref{fig:od}d; Spearman $\rho=-0.97$, Pearson $r=-0.98$). This relation is expected, because both quantities measure how far trips lie from $d_{ij}=0$, so it describes the differences in CPC.

The maps in Fig.~\ref{fig:fig1} cannot capture these changes on their own. The value of a cell combines all its outgoing trips, so increases towards some destinations can offset decreases towards others, and the asymmetry of a cell can be close to zero even when its destinations change substantially. CPC instead compares individual connections, and in the following section we use it to examine how network similarity varies across spatial resolutions and metropolitan areas.

\subsection*{Stability of mobility networks across cities and spatial resolutions}

We first examine whether CPC provides a consistent basis for comparing cities across spatial resolutions. Starting from the working-day and holiday origin-destination networks at 1\,km resolution, we aggregate flows into nested grids with cell widths of 2 and 4\,km. The three resolutions therefore use the same underlying movements, and for each of the 56 cities CPC is computed within the Functional Urban Area of each city (Supplementary Section~2). We then compare the city rankings obtained at each resolution.

The rankings are strongly correlated across resolutions. Spearman's rank correlation is $\rho=0.970$ between the 1- and 2-km grids, $\rho=0.957$ between the 2- and 4-km grids, and $\rho=0.892$ between the 1- and 4-km grids (Supplementary Fig.~S1). The agreement decreases as the difference in cell width increases, but remains high even between 1 and 4\,km.

The CPC values themselves increase with cell width: the mean across cities is 0.77 at 1\,km, 0.84 at 2\,km and 0.90 at 4\,km. Aggregating cells merges origin-destination pairs that are distinct at finer resolution, increasing the measured overlap between the two networks. Thus, city rankings are relatively stable across the resolutions examined, whereas CPC values are not invariant to spatial aggregation. We use the 1-km networks for the remaining analyses to retain the finest spatial detail examined here.

\begin{figure*}[t!]
    \centering
    \includegraphics[width=\textwidth]{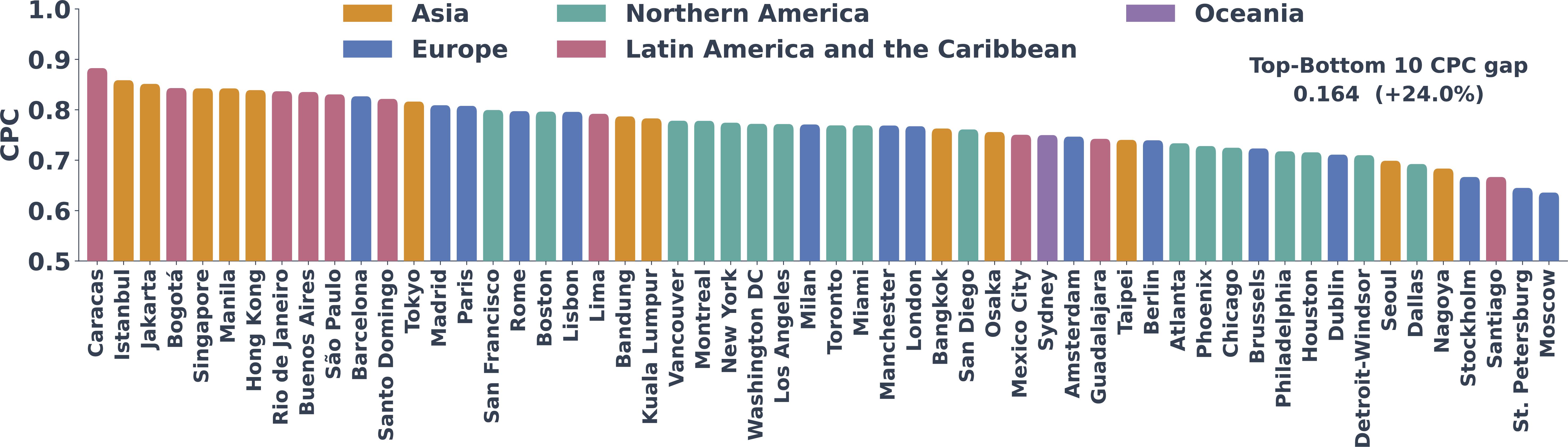}
    \caption{\textbf{Working-day versus holiday CPC across all cities.}
    CPC values are shown for the 56 analyzed cities at 1\,km resolution, with colors indicating the region to which each city belongs, following the United Nations M49 geoscheme \cite{UNM49} (the Americas are divided into Northern America and Latin America and the Caribbean). Higher values indicate greater overlap between the normalized origin-destination flows in the two regimes. The inset reports the difference between the mean CPC of the ten highest-ranked cities (0.846) and that of the ten lowest-ranked cities (0.682), together with its value relative to the latter.}
    \label{fig:stability_metrics}
\end{figure*}

At 1\,km resolution, CPC varies across the 56 cities (Fig.~\ref{fig:stability_metrics}; see Supplementary Table~S3 for the full ranking). Caracas (0.883), Istanbul (0.859) and Jakarta (0.851) have the highest values, while Santiago (0.667), St.~Petersburg (0.645) and Moscow (0.636) have the lowest. The median CPC is 0.770. The mean CPC of the ten highest-ranked cities (0.846) exceeds that of the ten lowest-ranked cities (0.682) by 0.164, i.e.\ by 24\%. These differences show that the share of origin-destination flow structure common to working days and holidays varies substantially across cities.

Coloring cities by region (UN M49 geoscheme \cite{UNM49}) reveals a geographical pattern in the ranking. Latin American cities cluster at the top: Caracas, Bogot\'a, Rio de Janeiro, Buenos Aires and S\~ao Paulo all fall within the ten highest values, followed by Santo Domingo and Lima in the upper half. Mexico City and Guadalajara lie below the median, and Santiago ranks among the lowest. Asian cities form a more heterogeneous group. Istanbul ranks second overall. Most large South-eastern Asian metropolises (Jakarta, Singapore, Manila, Kuala Lumpur, Bandung) occupy the upper part of the distribution, whereas Bangkok lies below the median. Among Eastern Asian cities, Hong Kong and Tokyo rank high, whereas Osaka, Taipei, Seoul and Nagoya lie in the lower half. Among European cities, Mediterranean and Southern European cities (Barcelona, Madrid, Rome, Lisbon), together with Paris, sit above the median, while Northern and Central European cities (Amsterdam, Berlin, Brussels, Dublin, Stockholm) sit below it, and the two Russian cities close the ranking. Northern American cities are concentrated in the middle and lower part of the distribution. San Francisco and Boston rank highest, followed by a broad group of large metropolitan areas with similar values (Vancouver, Montreal, New York, Washington DC, Los Angeles, Toronto, Miami) around the median. Several sprawling, car-oriented metropolitan areas of the Sun Belt and Midwest (Atlanta, Phoenix, Houston, Dallas, Detroit--Windsor) rank lower, but so do Chicago and Philadelphia, so urban form alone does not account for the ordering. Sydney, the only city in Oceania, also lies below the median.


A plausible reading of the pattern is that high CPC values characterize cities where the weekly rhythm is less sharply divided between work and leisure. Several factors may contribute to this: dense mixed-use urban fabrics, the prevalence of six-day working weeks and informal or service-sector employment, and leisure activities concentrated in the same central areas that attract commuting flows. Conversely, low CPC values point to a stronger functional separation between working-day and holiday mobility. In these cities, weekday trips converge on employment centers, while holiday trips redirect towards distinct destinations such as suburban retail and recreational areas or peri-urban second homes. These interpretations remain qualitative, and within-region variability (e.g.\ Santiago, Tokyo) indicates that regional membership alone does not determine a city's CPC.

At the same time, the median CPC indicates that a substantial part of the relative flow structure is shared between the two regimes in many cities. CPC provides a common measure for comparing this temporal stability across cities. In the following sections, we examine whether changes in network structure are associated with changes in the importance of urban features driving mobility flows.

\subsection*{Urban structure explains mobility flows across weekday and holiday regimes}

To test whether weekday and holiday mobility regimes can be explained from the spatial organization of cities, we trained a city-scale Deep-Gravity-like model. This model predicts origin-destination flows from the joint characteristics of origin and destination locations, combining distance with a broad set of geographic descriptors derived from the built environment, including land use, population, and POIs (see \textit{Methods} section for model specifications). This setting provides a stringent test of whether the measurable structure of cities contains sufficient information to generate regime-specific mobility patterns.

Across all cities, the model achieved consistently strong agreement with observed flows for both weekdays and holidays (see Supplementary Section 6 and Table S4). In order to measure model performance we compute the ACC score between observed and predicted mobility networks in each regime. ACC values exceeded 0.672 in every case, with the highest performance observed in Manchester (weekday: 0.823; holiday: 0.819), Toronto (weekday: 0.812; holiday: 0.818), and Boston (weekday: 0.807; holiday: 0.812). Even in the most challenging cases, including Istanbul (weekday: 0.677; holiday: 0.672), London (weekday: 0.691; holiday: 0.687), and Santiago (weekday: 0.706; holiday: 0.711), the model retained substantial overlap with empirical mobility patterns. These results indicate that mobility flows in both working-day and holiday regimes are strongly constrained by the geographic and functional structure of urban space.

A key result is that predictive performance remains remarkably stable across temporal regimes within the same city. The absolute difference between weekday and holiday ACC is typically below 0.01, indicating that the model captures both regimes with comparable fidelity. This is important because weekday and holiday mobility may differ substantially in observed structure, yet the model does not become systematically less accurate in one regime than in the other. Instead, it appears to learn context-specific flow organization from the same underlying urban substrate.

Taken together, these findings show that temporal mobility regimes are not merely observable in the data, but are also learnable from the built environment. This result provides the basis for the interpretability analysis that follows: because the model successfully reproduces flows under both regimes, differences in feature importance can be interpreted as meaningful changes in the urban mechanisms organizing mobility, rather than as artefacts of poor prediction. More broadly, this establishes a transition from descriptive analysis to mechanism-oriented modelling, showing that weekday and holiday mobility patterns emerge from systematic interactions between human activity regimes and urban structure.

\subsection*{Urban structural drivers of mobility network rearrangements across temporal regimes}

\begin{figure*}[ht!]
  \centering
  \includegraphics[width=.95\textwidth]{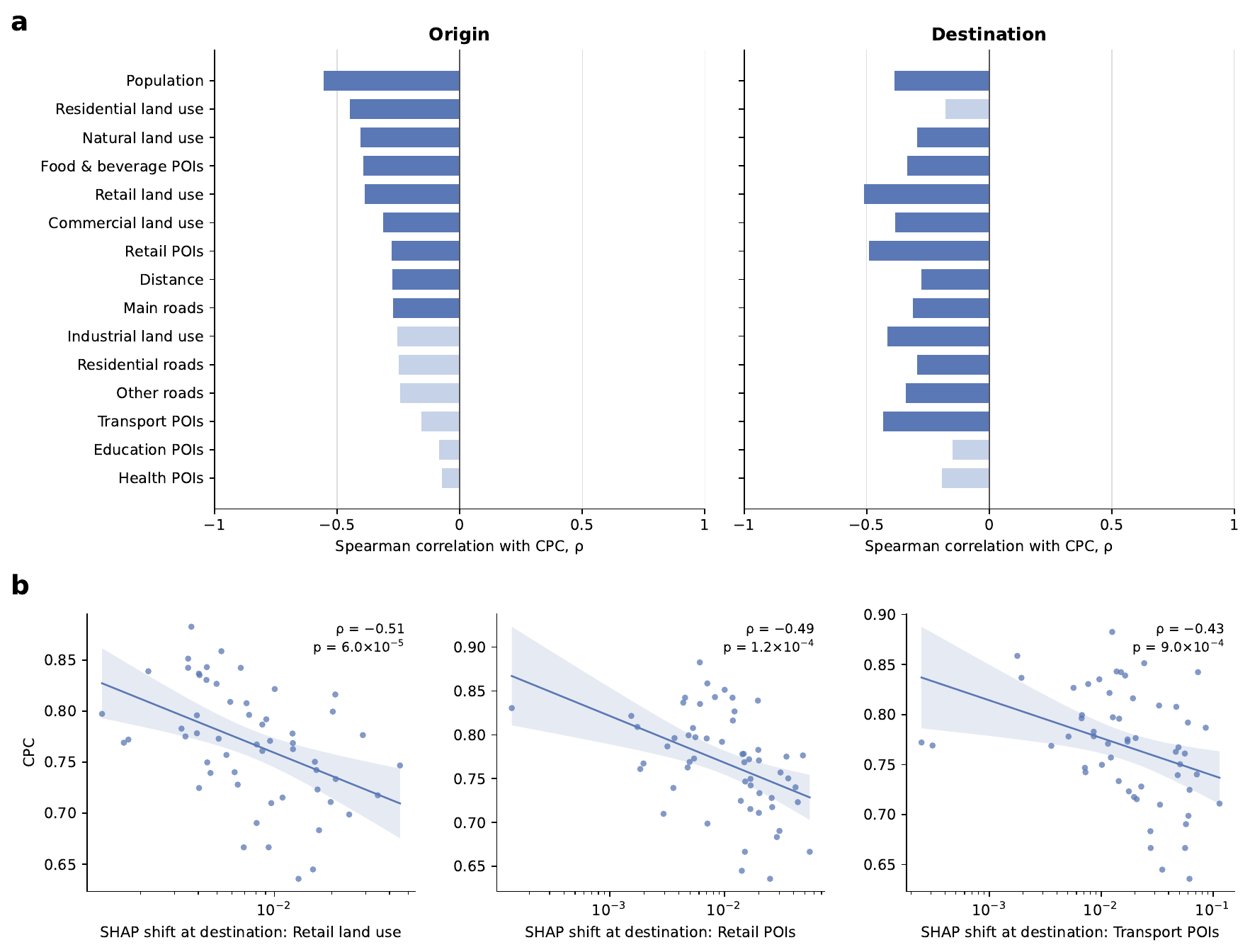}
  \caption{\textbf{SHAP shift correlation with network structure change during weekday-holiday regime change}. \textbf{a)} Univariate Spearman correlation coefficients between weekday-holiday CPC and urban structure features SHAP shifts. Features are ordered by correlation at flows origin (top = most correlation). \textbf{b)} Univariate scatter plots of the top three correlated destination-side urban structure features SHAP shifts with weekday-holiday CPC.}
  \label{fig:shap_shift}
\end{figure*}

Having established that the Deep Gravity model reproduces both weekday and holiday flows with high and comparable accuracy, we used SHAP analysis to determine which urban features drive flow generation in each temporal regime and whether those drivers remain stable across the weekday-holiday transition. For each city, we computed SHAP attributions separately for the two regimes and extracted the absolute SHAP difference across regimes (see Supplementary Section 8 for the SHAP contributions in all cities). Specifically, SHAP shifts were computed separately for origin and destination locations, in order to isolate the effect of features associated with flows generation and attraction.

At first glance, in Figure \ref{fig:shap_shift} we can observe the univariate correlations between the SHAP shifts of urban structure features and the weekday-holiday CPC. All correlations are negative, as SHAP shifts are computed as absolute variation, neglecting the order of shift from holiday to weekdays or viceversa. This negative association represents how shifts in mobility drivers across regimes systematically reflect into mobility network structural rearrangements on holidays, SHAP shifts never translate into a higher CPC, always to lower similarities. 
By analyzing urban structure features by origin and destination separately, at flows origin we find population, residential land-use and natural land-use to be the most strongly correlated SHAP shifts against weekday-holiday CPC (see Figure \ref{fig:shap_shift}a); on the destination side, SHAP shifts ranking changes, seeing retail land-use, retail count and transport count as the most correlated SHAP shifts against weekday-holiday CPC. In Figure \ref{fig:shap_shift}b) we can observe the scatter plots of the top three most correlated SHAP shifts at destination, all being significantly associated with CPC decrease.
However, univariate analyses can hide spurious correlations and confounding factors, hence in order to distinguish and compare the effects of all urban structure features SHAP shifts on the holiday mobility network rearrangement across the 56 cities, we build a multivariate analysis. In order to isolate the effect of SHAP shifts occurring at origin and destination, we parameterize origin and destination as dummy variables of a generalized linear model. The CPC score is distributed normally, hence we parameterize the family distribution of the regressed variable as Gaussian and the link function as the identity. SHAP shifts are all absolute variations and exhibit skewness towards the zero, hence we regress the CPC variable against the log-transforms of the SHAP shifts covariates. 

The generalized linear model is defined as an OLS regression of CPC on the log-absolute SHAP-shift covariates, a direction dummy (reference: destination), and region fixed effects (reference: Asia). Standard errors are computed using the HC3 heteroscedasticity-robust estimator. 
\[
Y_i = \beta_0 + \mathbf{x}_i^\top \boldsymbol{\beta}
       + \gamma \, \mathbbm{1}\{d_i = \text{origin}\}
       + \sum_{c \in \mathcal{C}} \delta_c \, \mathbbm{1}\{c_i = c\}
       + \varepsilon_i,
\]
\[
\qquad \varepsilon_i \mid \mathbf{x}_i \sim \mathcal{N}(0, \sigma_i^2),
\qquad i = 1, \dots, N
\]
where $Y_i$ denotes the CPC of observation $i$, $\mathbf{x}_i$ collects
the log-absolute SHAP-shift covariates (with \texttt{distance} entering
as a single city-level covariate), $d_i$ indicates whether the SHAP-shift for $i$
corresponds to the origin side, $\gamma$ is the side-specific intercept, absorbing systematic differences in the scale of origin- and destination-side SHAP shifts, $c_i \in \mathcal{C} =
\{\text{Europe}, \text{North America}, \text{Latin America and Caribbean}\}$ is the
region of the city (Asia is the omitted reference category), and
$\varepsilon_i$ is a mean-zero error term.

\begin{table}[htbp!]
\centering
\small
\begin{tabular}{
    l
    S[table-format=-1.4]
    S[table-format=1.3]
    S[table-format=-1.3]
    S[table-format=<1.3]
}
\toprule
\textbf{Predictor} & {\textbf{Coef.}} & {\textbf{SE}} 
& {$\boldsymbol{z}$} & {$\boldsymbol{p}$} \\
\midrule
Intercept                     &  0.4350 & 0.048 &  9.111 & <0.001 \\
Direction (origin)            & -0.0261 & 0.010 & -2.664 &  0.008 \\
\midrule
\multicolumn{5}{l}{\textit{Region (ref.\ Asia)}} \\
\quad Europe                  & -0.0427 & 0.013 & -3.331 & 0.001 \\
\quad Latin America \& Caribbean
                              &  0.0136 & 0.014 &  1.000 & 0.317 \\
\quad Northern America        & -0.0213 & 0.011 & -1.853 & 0.064 \\
\midrule
\multicolumn{5}{l}{\textit{SHAP shifts}} \\
\quad Population              & -0.0074 & 0.003 & -2.245 & 0.025 \\
\quad Residential land use    &  0.0004 & 0.003 &  0.135 & 0.893 \\
\quad Natural land use        & -0.0095 & 0.006 & -1.681 & 0.093 \\
\quad Food \& beverage POIs   & -0.0065 & 0.006 & -1.094 & 0.274 \\
\quad Retail land use         & -0.0036 & 0.006 & -0.639 & 0.523 \\
\quad Commercial land use     & -0.0050 & 0.004 & -1.229 & 0.219 \\
\quad Retail POIs             & -0.0101 & 0.004 & -2.358 & 0.018 \\
\quad Distance                & -0.0088 & 0.003 & -2.657 & 0.008 \\
\quad Main roads              & -0.0056 & 0.004 & -1.420 & 0.156 \\
\quad Industrial land use     & -0.0005 & 0.003 & -0.162 & 0.871 \\
\quad Residential roads       & -0.0039 & 0.003 & -1.124 & 0.261 \\
\quad Other roads             & -0.0038 & 0.004 & -1.054 & 0.292 \\
\quad Transport POIs          & -0.0053 & 0.005 & -1.167 & 0.243 \\
\quad Education POIs          & -0.0007 & 0.003 & -0.212 & 0.832 \\
\quad Health POIs             & -0.0053 & 0.003 & -1.603 & 0.109 \\
\bottomrule
\end{tabular}

\vspace{5pt}
\parbox{0.95\linewidth}{\centering\footnotesize
$N = 112$ observations, $R^2 = 0.620$, adjusted $R^2 = 0.542$, 
$F(19,92) = 7.834$, $p < 3 \times 10^{-12}$.
}

\caption{\textbf{Association between SHAP shifts and mobility 
network similarity across cities.}
Ordinary least squares (OLS) regression of the Common Part of 
Commuters (CPC) between weekday and holiday mobility networks 
on feature-specific SHAP shifts, controlling for direction and 
region. Each city contributes two observations, corresponding 
to origin- and destination-side SHAP shifts, respectively. 
Continuous predictors are the log-transformed absolute differences 
in SHAP values between weekday and holiday regimes for each feature. 
Destination and Asia are the reference categories for direction 
and region, respectively. Coefficients are reported alongside 
heteroscedasticity-robust standard errors (HC3), test statistics 
and two-sided $p$-values.}
\label{tab:model_summary_3dec}
\end{table}

The regression model explained a substantial share of the variation in CPC
across cities and directions ($R^2 = 0.62$; adjusted $R^2 = 0.54$;
$F(19, 92) = 7.83$, $p < 3 \times 10^{-12}$, Supplementary Fig. S4). Residual diagnostics were
satisfactory: the Omnibus and Jarque--Bera tests did not reject normality
of residuals ($p = 0.55$ and $p = 0.57$, respectively), and the
Durbin--Watson statistic ($1.43$) indicated no severe autocorrelation. Full results are
reported in Table~\ref{tab:model_summary_3dec}. All
standard errors were heteroscedasticity-robust (HC3). In Supplementary section 9 and Table S6 we report the same regression with city-clustered standard errors, reporting overall higher significance for all effects.

\paragraph{Direction of flow.}
Urban features SHAP shifts on the \emph{origin} side of a trip were associated with a \emph{lower} CPC than shifts of equal magnitude on the destination side. The effect was small but significant
($\beta = -0.026$, 95\% CI $[-0.045, -0.007]$, $p = 0.008$). In other
words, a given change in the features driving trip generation corresponds to a larger network reorganization than the same change in the features driving trip attraction, holding all other features constant.

\paragraph{Regional differences.}
Regions were defined following the United Nations M49 geoscheme, with
Oceania merged into Asia because it contained a single city (Sydney); Asia
serves as the reference category. Relative to \emph{Asian cities},
\emph{European cities} showed systematically \emph{lower} CPC
($\beta = -0.043$, $p = 0.001$, Supplementary Fig. S3), the strongest regional contrast in the
model. \emph{Northern American cities} also trended lower, and the
difference was marginally significant ($\beta = -0.021$,
95\% CI $[-0.044, 0.001]$, $p = 0.064$). \emph{Latin American and
Caribbean cities} did not differ significantly from their Asian
counterparts ($\beta = +0.014$, $p = 0.317$). These contrasts hold the
SHAP-shift profile of each city--direction observation constant, so they
reflect regional effects that are not explained by the urban structural
features included in the model.

\paragraph{SHAP-shift features.}
Three covariates showed statistically significant associations with CPC,
and two additional features tend to a $10\%$ significance:

\begin{itemize}
  \item \textbf{Population shift}: larger regime-driven SHAP shifts in
    the population feature were associated with lower CPC
    ($\beta = -0.007$, 95\% CI $[-0.014, -0.001]$, $p = 0.025$). Cities whose population SHAP values shift more between weekdays and holidays tend to have lower CPC.
  \item \textbf{Distance shift}: similarly, larger SHAP shifts in trip distance were associated with lower CPC
    ($\beta = -0.009$, 95\% CI $[-0.015, -0.002]$, $p = 0.008$). This is one of the strongest effects in the model.
  \item \textbf{Retail count shift}: larger SHAP shifts in retail POI counts were associated with lower CPC ($\beta = -0.010$, 95\% CI $[-0.019, -0.002]$, $p = 0.018$), suggesting that retail activity shifts between weekdays and holidays are associated with lower CPC.
  \item \textbf{Health facility count shift}: larger SHAP shifts in health facility counts were associated with lower CPC ($\beta = -0.005$, 95\% CI $[-0.012, 0.001]$, $p = 0.109$), though the effect tends to a 10\% significance and should be interpreted as exploratory.
  \item \textbf{Natural land-use shift}: larger SHAP shifts in natural land-use coverage were associated with lower CPC ($\beta = -0.010$, 95\% CI $[-0.021, 0.002]$, $p = 0.093$), only significant at the 10\% level and therefore not conclusive.
\end{itemize}

\begin{figure*}
    \centering
    \includegraphics[width=1\linewidth]{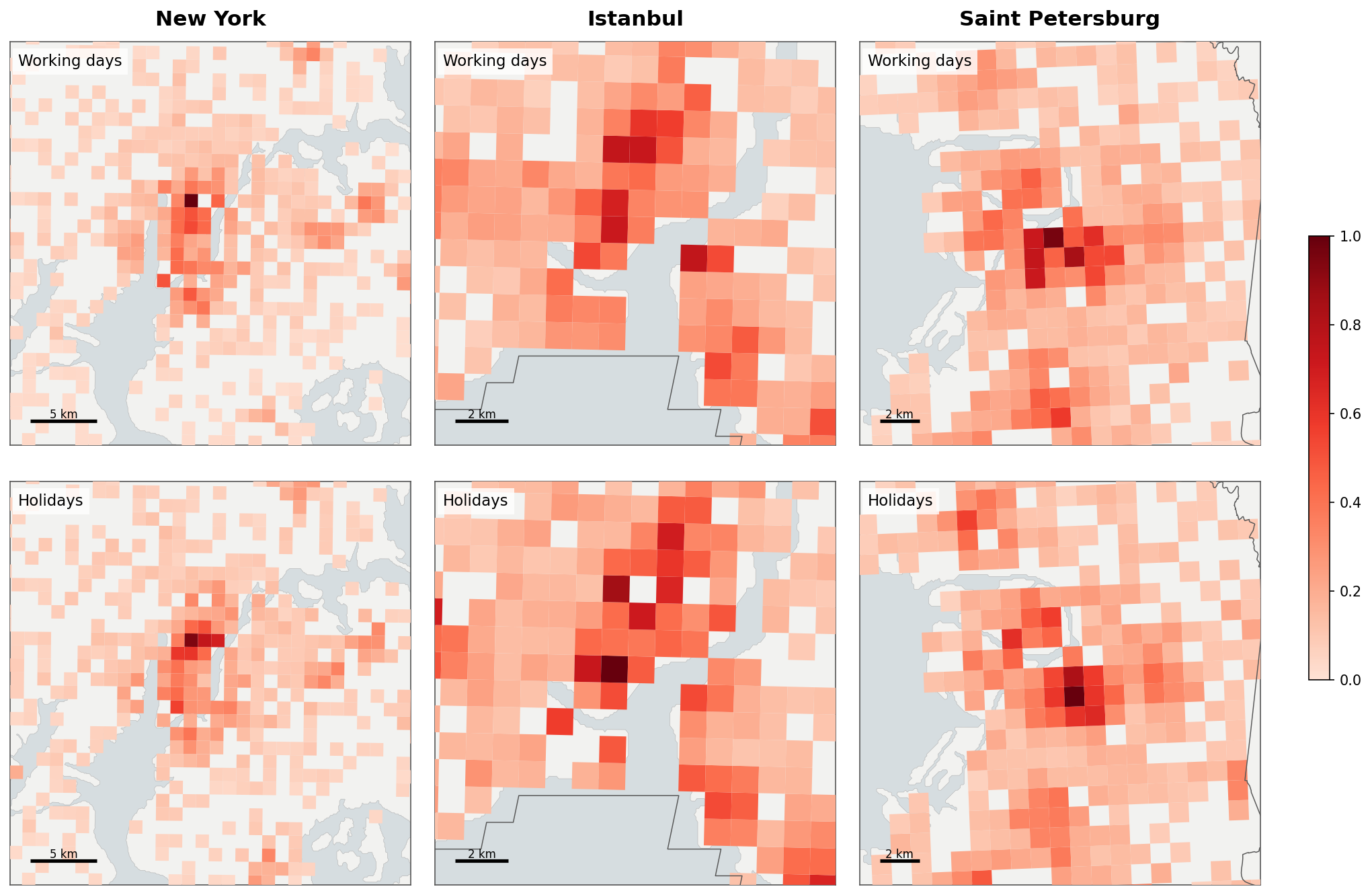}
    \caption{Spatial distribution of retail count importance on working days and holidays. Enlarged views of the central areas of New York, Istanbul and St. Petersburg (columns), for working days (top row) and holidays (bottom row). Each 1-km cell is colored by the importance of the origin-side retail count feature (i.e. SHAP value of the Deep Gravity model), min–max normalized to [0, 1] within each city using a common scale for both regimes, so that colors are comparable between the two rows of each column. Cells with no observed flows are left blank. The views cover approximately 30 km (New York), 15 km (Istanbul) and 20 km (St. Petersburg) per side.}
    \label{fig:cities_shap}
\end{figure*}

Figure \ref{fig:cities_shap} shows where retail activity contributes most to flow generation in each regime. In all three cities, the highest-importance cells are concentrated in the urban core, but their position shifts between working days and holidays. In New York, the working-day hotspot is centred on Midtown and Lower Manhattan, whereas on holidays it concentrates in Midtown and the shopping districts, with relatively more weight on cells in Brooklyn and Queens. In Istanbul, working-day importance peaks along the Şişli–Levent business axis and on the historic peninsula, while on holidays the maximum moves to Beyoğlu, around İstiklal Avenue and Nişantaşı, and the Asian side around Kadıköy gains relative importance. In St. Petersburg, the centre around Nevsky Prospekt dominates in both regimes, but on holidays importance spreads to secondary clusters to the north-west of the centre and in the outer districts.

These patterns indicate that retail importance is not static across regimes: the same feature is spatially relocated from employment-oriented centres on working days to leisure and shopping areas on holidays. This spatial reorganization is consistent with the regression results (see Table \ref{tab:model_summary_3dec}), where larger shifts in retail count SHAP values are associated with lower working–holiday CPC.

The remaining features such as main-road length, residential, industrial, and commercial land use, education facility counts, food outlets, transport infrastructure, and retail land-use area did not reach statistical significance at the $10\%$ level, though several (main roads, residential roads, transport) showed consistent negative point estimates in the expected direction.

\subsection*{Feature-attribution ranking stability reflects city-specific network rearrangement}
On a city-wise focus, we compared the SHAP rankings using the Normalized Kendall Tau Distance (NKTD). Low NKTD indicates that the same hierarchy of urban attractors organizes mobility across regimes; high NKTD indicates that the relative importance of those attractors is substantially reordered between weekdays and holidays. Across the 56 cities, NKTD values ranged from 0.063 to 0.411, with a median of 0.220. This variation is meaningful: it shows that, even among cities with comparable levels of structural mobility overlap, the underlying hierarchy of urban attractors can remain either firmly stable or substantially reorganize. Critically, NKTD and CPC are negatively correlated ($\rho = -0.61$, $p < 0.001$), indicating that cities with higher structural mobility stability also tend to preserve the same explanatory feature hierarchy across temporal regimes. However, this association is far from deterministic - several cities indeed deviate markedly from the overall trend, revealing a richer taxonomy of temporal urban organization than CPC alone would suggest.

Cities at the top of the CPC ranking exhibit the lowest NKTD values. Manila (CPC~$= 0.842$; NKTD~$= 0.063$), Istanbul (CPC~$= 0.859$; NKTD~$= 0.079$), and Tokyo (CPC~$= 0.816$; NKTD~$= 0.093$) are stable at two levels simultaneously: their flow networks change little across regimes, and the same functional geography continues to organize movement. In these cities, distance and transport-related POIs remain the dominant predictors of flow generation under both weekday and holiday conditions, with only marginal shifts in the relative weight assigned to food, retail, or recreational destinations. This double stability suggests that weekday and holiday mobility in these urban environments is driven by a largely invariant spatial logic - likely reflecting the dense, polycentricity-rich structure that characterizes their built environments and ensures that the same nodes attract movement regardless of the temporal context.

At the opposite extreme, Moscow (CPC~$= 0.636$; NKTD~$= 0.411$), St.~Petersburg (CPC~$= 0.645$; NKTD~$= 0.36$), and Santiago (CPC~$= 0.667$; NKTD~$= 0.38$) undergo a deeper temporal reconfiguration. In these cities, the hierarchy of mobility attractors is substantially reordered between regimes: employment- and transport-related features that dominate weekday flow generation are displaced on holidays by leisure, food, and retail destinations, reflecting a sharper functional segregation of the urban landscape across time.

A particularly instructive pattern emerges in cities that occupy intermediate or discordant positions in the CPC-NKTD space. Jakarta (CPC~$= 0.851$; NKTD~$= 0.244$) preserves the overall architecture of its mobility network-consistent with its high CPC - yet shows a non-negligible reordering of feature attributions. By contrast, Dublin (CPC~$= 0.711$; NKTD~$= 0.310$) undergoes moderate structural change while simultaneously exhibiting a pronounced shift in explanatory drivers, suggesting that weekday and holiday mobility in Dublin are organized by qualitatively different urban logics even when their aggregate flow structures appear similar (see Supplementary Section 7, Fig. S5 and Table S5 for a discussion of SHAP rankings and CPC in New York and Istanbul).

Taken together, the SHAP and NKTD analyses reveal that temporal mobility stability is not a single-dimensional property. Cities may be stable or unstable at the level of observed flow structure (captured by CPC), at the level of explanatory attractor hierarchy (captured by NKTD), or both simultaneously. The combination of these two metrics makes it possible to identify four qualitatively distinct urban profiles: \textit{doubly stable} cities (high CPC, low NKTD) in which neither flows nor attractors change substantially; \textit{structurally stable but mechanistically shifting} cities (high CPC, moderate NKTD) such as Jakarta, where network architecture is preserved despite large spatial redistribution and partial reordering of drivers; \textit{moderately reorganizing} cities (intermediate CPC, intermediate NKTD) such as New York, where both flow structure and attractor hierarchy shift in a coherent and interpretable direction; and \textit{doubly unstable} cities (low CPC, high NKTD) such as Moscow and Santiago, where the transition between weekdays and holidays implies a comprehensive reconfiguration of both the observed mobility network and the urban mechanisms that generate it.

\section*{Discussion}\label{sec:discussion}

Our results show that temporal mobility stability is a measurable and highly heterogeneous property of cities. Across 56 metropolitan areas, the Common Part of Commuters (CPC) reveals substantial variation in the extent to which working-day and holiday mobility networks preserve their structure, with values ranging from $0.64$ in Moscow to $0.88$ in Caracas. At the upper end of this distribution, cities such as Caracas, Istanbul, and Jakarta maintain $85$--$88\%$ structural overlap, indicating that the relative organization of flows remains remarkably stable despite the transition from work-oriented to leisure-oriented activity regimes. At the lower end, cities such as Moscow and St.~Petersburg preserve only $64$--$65\%$ of their flow structure, revealing a much deeper temporal reorganization of mobility. These findings suggest that cities differ not only in how much people move, but in how persistently their urban connectivity patterns are maintained across recurring temporal contexts.

A central contribution of this study is to show that temporal mobility stability is strongly associated with urban structural drivers of generation and attraction of human mobility flows. While CPC captures the extent to which the structure of the mobility network is preserved across weekdays-holiday regime shifts, urban structural features encoding land-use type, infrastructure presence, demography and trips distance, can provide important insights on the drivers of mobility holiday rearrangements in global metropolitan areas.

In this sense, the generative modelling results extend this descriptive picture by showing that these temporal regimes are not only observable, but also learnable from urban structure. The city-scale Deep-Gravity-like model reproduced both weekday and holiday flows with consistently high accuracy across all evaluated cities, indicating that the spatial organization of land use, population, points of interest, and distance contains sufficient information to explain a substantial fraction of mobility behavior under both regimes. Importantly, predictive performance remained highly stable between weekdays and holidays within each city. This suggests that the transition between temporal contexts does not render urban mobility less predictable; rather, it reorganizes flows in ways that remain systematically shaped by the built environment. In this respect, the modelling results support a stronger interpretation of the empirical findings: weekday and holiday mobility are not simply different observed patterns, but distinct yet learnable manifestations of the same city-scale spatial substrate.

The SHAP analysis adds a further layer of interpretation by revealing whether the same urban features continue to organize mobility across temporal regimes. This is a key conceptual step, because structural overlap in flows does not by itself reveal whether the underlying generation-attraction mechanisms remain stable. By comparing weekday and holiday feature-importance rankings, we can distinguish between cities in which the same types of urban areas continue to attract movement across time and cities in which the hierarchy of attractors is reordered between regimes. Under this view, a high-CPC city is not merely one in which flows look similar across weekdays and holidays, but potentially one in which the same functional geography continues to shape behaviour. Conversely, lower-CPC cities may reflect not only a redistribution of flows, but also a change in the kinds of places that organize mobility, for example from employment- and education-related destinations during weekdays to retail, leisure, or recreational areas during holidays. The combination of CPC and SHAP therefore allows temporal mobility stability to be interpreted not only as a property of observed networks, but also as a property of the mechanisms that generate them.

Via a multivariate analysis, we identified important and significant drivers of mobility network reorganisation during regime-shifts. Specifically, origin-side SHAP shifts are associated with lower CPC than destination-side shifts of equal magnitude in the same city. Among the features considered, the SHAP shifts of population, trip distance and retail POI counts exhibited a significant negative association with CPC, and are therefore related to larger network rearrangements between working days and holidays. This can be interpreted as a tendency to perform diverse trip lengths between working and leisure activities, with retail activities attracting a higher fraction of trips during weekends and public holidays with respect to weekdays. Natural land use and health facilities count also reported a negative association with network stability but only significant at $10\%$. These trends may reflect the disparate tendency to visit health centres, like hospitals and clinics, during weekdays rather than during holidays and weekends. On the other hand, natural land-use areas, like green and blue areas, may attract more visitors in weekends and public holidays, compared to working days.
In general, these drivers reflect how local economic activities (and natural areas and health facilities to a lesser extent) play a different role on weekdays recurrent mobility, typically dominated by commuting, with respect to weekends and public holidays travel patterns, traditionally less constrained by home-work travel and more reflective of leisure preferences.
Overall, the model explains about half of the variance of CPC across cities (adjusted $R^2=0.54$), hence more features, e.g. environmental, climate and demographic  aspects potentially altering mobility in weekdays and holidays remain to be explored in further research.

The robustness of CPC across spatial resolutions further strengthens its value as a comparative measure. Although some fine-grained heterogeneity is smoothed at coarser aggregation, city rankings remain largely preserved across the resolutions examined ($\rho\geq0.89$), whereas CPC values themselves increase with cell size. This robustness of the ranking, which does not imply scale invariance, is important for comparative urban science, where differences in spatial units often complicate cross-city benchmarking. The median CPC of $0.77$ suggests that the typical city retains approximately three quarters of its relative flow structure across working days and holidays, despite the behavioral transition between commuting and leisure. This points to the existence of a stable mobility backbone in many cities, upon which temporal fluctuations are superimposed.

Taken together, these results suggest a broader way of thinking about urban temporal organization and mobility regime-shifts. By contrasting the CPC and the NKTD of SHAP values in the 56 cities under study, some cities appear stable at two levels simultaneously: they preserve both the structure of their mobility networks and the explanatory hierarchy of urban attractors that generate those networks. Other cities undergo a deeper temporal transition, in which both the observed flows and their underlying functional drivers are substantially reorganized. This distinction may prove useful for comparative urban typologies, because it identifies whether temporal adaptation primarily reflects redistribution within a stable urban logic or a broader change in how the city is functionally used across time.

These findings also have practical implications for planning. Cities with high structural and explanatory stability may be those in which infrastructure oriented to working days remains broadly aligned with holiday demand, even if some spatial redistribution occurs. By contrast, cities with lower structural stability, or stronger reordering of mobility drivers, may require more adaptive strategies capable of responding to temporal shifts in the types of areas that attract activity. 
More tentatively, the regression results suggest that holiday mobility may be sensitive to changes in the role of retail activities and in the distribution of population.
More generally, the framework introduced here offers a way to identify whether temporal variation in urban mobility is best understood as persistence, displacement, or functional reorganization. This may be relevant for transport operations, land-use planning, tourism management, and the design of flexible services that need to remain effective under different activity regimes.

Several limitations should be considered. Geolocated Twitter data represent a self-selected and potentially biased subset of the population. At the city level, the number of detected resident users scales approximately linearly with population and the penetration rate is unrelated to city size (Supplementary Section~3), so larger cities are not systematically over- or under-sampled; however, penetration still varies by more than an order of magnitude across cities, ranging from 2.3 to 48.6 users per 1,000 inhabitants. The 1\,km grid provides a reasonable compromise between computational tractability and urban granularity, but inevitably smooths some local heterogeneity. 
In addition, the multi-year aggregation used here improves statistical robustness but suppresses year-specific shocks, seasonal variation, and short-term disruptions that may also reshape temporal mobility regimes. These limitations do not undermine the comparative logic of the framework, but they suggest caution in interpreting the results as a complete representation of the full population or of short-term urban dynamics.

Future work could extend this framework in several directions. First, applying CPC, and the associated interpretability analysis to other mobility data sources, including mobile-phone, GPS, or survey data, would help assess the generality of the patterns identified here. Second, linking temporal stability to broader urban properties, such as monocentricity, land-use mix, employment distribution, tourism intensity, or transport-network structure, may help explain why some cities preserve a stable mobility backbone whereas others reorganize more deeply across temporal regimes. Third, incorporating adaptive spatial tessellations and finer temporal stratification could reveal how structural and explanatory stability vary across seasons, events, or specific types of non-working days. Fourth, comparing mobility network stability and urban features importance across diverse temporal regime shifts, like summer seasonality or Christmas holidays, in order to measure urban areas attractiveness shifts and OD routes that serve both commuting and tourism. More generally, our results suggest that temporal mobility stability is not merely a descriptive feature of urban flows, but an emergent property of the relationship between behaviour and the built environment.

\section*{Data and Code Availability}

The geolocated Twitter data used in this study and the origin--destination matrices derived from them cannot be made publicly available due to restrictions imposed by 
the applicable terms of use. 

The city-scale Deep Gravity model employed in this study was adapted from the original implementation available at \href{https://github.com/scikit-mobility/DeepGravity}
{github.com/scikit-mobility/DeepGravity}.

\section*{Acknowledgements}

F.B. and J.J.R. acknowledge support by the Spanish State Research Agency
(MICIU/AEI/10.13039/501100011033) and FEDER (UE) under project COSASTI (PID2024-157493NB-C21 \& PID2024-157493NB-C22), and the Mar{\'\i}a de Maeztu project CEX2021-001164-M. 
M.M. acknowledges support from the Lagrange Project of the ISI Foundation, funded by Fondazione CRT.

\section*{Author Contributions}

F.B., E.L., M.L., B.L., M.M., and J.J.R. conceived and designed the research. F.B. and M.L. performed the computational analyses. M.M. performed the statistical analysis. All authors contributed to the interpretation of the results, the writing of the manuscript, and its critical revision. All authors approved the final version of the manuscript.

\bibliographystyle{nature}
\bibliography{references}


\clearpage
\setcounter{section}{0}
\setcounter{subsection}{0}
\setcounter{figure}{0}
\setcounter{table}{0}
\setcounter{equation}{0}
\renewcommand{\thesection}{S\arabic{section}}
\renewcommand{\thesubsection}{\thesection.\arabic{subsection}}
\renewcommand{\theHsection}{S\arabic{section}}
\renewcommand{\theHfigure}{S\arabic{figure}}
\renewcommand{\theHtable}{S\arabic{table}}
\renewcommand{\theHequation}{S\arabic{equation}}

\makeatletter
\setlength{\@fptop}{0pt}
\setlength{\@fpsep}{14pt plus 2pt}
\setlength{\@fpbot}{0pt plus 1fil}
\makeatother
\renewcommand{\topfraction}{0.95}
\renewcommand{\bottomfraction}{0.9}
\renewcommand{\textfraction}{0.05}
\renewcommand{\floatpagefraction}{0.7}
\setcounter{topnumber}{3}
\setcounter{bottomnumber}{2}
\setcounter{totalnumber}{4}
\setlength{\textfloatsep}{14pt plus 2pt minus 2pt}
\setlength{\floatsep}{12pt plus 2pt minus 2pt}

\begin{center}
  {\Large\bfseries Supplementary Material}
\end{center}
\vspace{1em}

\renewcommand{\thefigure}{S\arabic{figure}}
\renewcommand{\thetable}{S\arabic{table}}
\renewcommand{\theequation}{S\arabic{equation}}

\hypersetup{colorlinks=true,linkcolor=blue,urlcolor=blue}

\graphicspath{ {./figures/supp/} }

\section{Data coverage summary}
\label{sec:supp_data_coverage}

Table~\ref{tab:supp_data_coverage} summarizes the number of data points (trips of residents) collected in each city, separated by working days (WD) and holidays (HD). The 56 cities are listed in descending order of their CPC ranking.

\begin{table*}[ht]
\centering
\caption{\textbf{Data coverage by city}
(number of resident trips at 1-km resolution, Functional Urban Area).
Cities are ranked by CPC in descending order;
WD = working days, WE = weekends.}
\label{tab:supp_data_coverage}

\resizebox{\textwidth}{!}{%
\begin{tabular}{@{}r l r r r @{\hspace{1.5em}} r l r r r @{\hspace{1.5em}} r l r r r@{}}
\toprule
Rank & City & WD & HD & Total & Rank & City & WD & HD & Total & Rank & City & WD & HD & Total \\
\midrule
 1 & Caracas              &    1,872,345 &    1,015,021 &    2,887,366 & 20 & Lima                 &    1,634,447 &      823,765 &    2,458,212 & 39 & Guadalajara          &    1,153,490 &      574,244 &    1,727,734 \\
 2 & Istanbul             &   42,630,712 &   17,566,145 &   60,196,857 & 21 & Bandung              &    7,065,973 &    3,619,948 &   10,685,921 & 40 & Taipei               &      729,887 &      401,192 &    1,131,079 \\
 3 & Jakarta              &   53,433,588 &   30,360,170 &   83,793,758 & 22 & Kuala Lumpur         &   19,730,372 &    9,674,995 &   29,405,367 & 41 & Berlin               &    1,208,080 &      531,209 &    1,739,289 \\
 4 & Bogota               &    2,873,511 &    1,538,682 &    4,412,193 & 23 & Vancouver            &    2,102,559 &    1,135,887 &    3,238,446 & 42 & Atlanta              &    6,600,692 &    3,406,601 &   10,007,293 \\
 5 & Singapore            &    6,777,086 &    3,608,343 &   10,385,429 & 24 & Montreal             &    1,204,583 &      618,231 &    1,822,814 & 43 & Phoenix              &    3,598,777 &    1,818,855 &    5,417,632 \\
 6 & Manila               &   16,322,200 &    9,831,734 &   26,153,934 & 25 & New York             &   24,309,409 &   12,199,917 &   36,509,326 & 44 & Chicago              &    6,971,261 &    3,639,166 &   10,610,427 \\
 7 & Hong Kong            &    1,261,037 &      696,810 &    1,957,847 & 26 & Washington DC        &    9,566,807 &    4,815,444 &   14,382,251 & 45 & Brussels             &    3,263,702 &    1,485,700 &    4,749,402 \\
 8 & Rio de Janeiro       &   16,479,268 &    8,562,560 &   25,041,828 & 27 & Los Angeles          &   19,588,836 &    9,964,269 &   29,553,105 & 46 & Philadelphia         &   15,020,894 &    7,458,085 &   22,478,979 \\
 9 & Buenos Aires         &   12,011,020 &    6,322,369 &   18,333,389 & 28 & Milan                &    2,054,313 &    1,034,613 &    3,088,926 & 47 & Houston              &    5,793,925 &    2,784,548 &    8,578,473 \\
10 & Sao Paulo            &   15,725,707 &    7,951,733 &   23,677,440 & 29 & Toronto              &    5,982,069 &    3,131,295 &    9,113,364 & 48 & Dublin               &    1,435,006 &      632,639 &    2,067,645 \\
11 & Barcelona            &    3,077,961 &    1,764,911 &    4,842,872 & 30 & Miami                &    6,480,138 &    3,213,919 &    9,694,057 & 49 & Detroit--Windsor      &    4,657,537 &    2,329,929 &    6,987,466 \\
12 & Santo Domingo        &    1,743,933 &      828,442 &    2,572,375 & 31 & Manchester           &    8,020,391 &    4,365,713 &   12,386,104 & 50 & Seoul                &    1,749,276 &      952,563 &    2,701,839 \\
13 & Tokyo                &   70,869,531 &   53,656,218 &  124,525,749 & 32 & London               &   15,115,303 &    7,647,087 &   22,762,390 & 51 & Dallas               &    6,327,017 &    3,101,599 &    9,428,616 \\
14 & Madrid               &    3,713,826 &    2,056,669 &    5,770,495 & 33 & Bangkok              &   15,231,434 &    7,528,255 &   22,759,689 & 52 & Nagoya               &    8,301,621 &    6,751,485 &   15,053,106 \\
15 & Paris                &    4,537,271 &    2,122,338 &    6,659,609 & 34 & San Diego            &    4,091,957 &    2,007,388 &    6,099,345 & 53 & Stockholm            &      778,976 &      368,008 &    1,146,984 \\
16 & San Francisco        &    9,822,826 &    5,042,982 &   14,865,808 & 35 & Osaka                &   14,834,633 &   10,651,005 &   25,485,638 & 54 & Santiago             &    5,208,896 &    2,618,737 &    7,827,633 \\
17 & Rome                 &    1,270,479 &      611,001 &    1,881,480 & 36 & Mexico City          &    9,040,175 &    4,676,510 &   13,716,685 & 55 & St.~Petersburg       &    1,128,282 &      561,772 &    1,690,054 \\
18 & Boston               &    6,743,097 &    3,410,177 &   10,153,274 & 37 & Sydney               &    1,710,434 &      926,231 &    2,636,665 & 56 & Moscow               &    2,865,477 &    1,409,412 &    4,274,889 \\
19 & Lisbon               &    1,854,124 &      915,004 &    2,769,128 & 38 & Amsterdam            &    3,945,048 &    1,609,474 &    5,554,522 &    &                  &             &             &             \\
\bottomrule
\end{tabular}%
}
\end{table*}

\clearpage
\section{Sensitivity of CPC-based city rankings to spatial resolution}
\label{sec:supp_resolution}
We examined whether the Common Part of Commuters (CPC) provides a consistent basis for comparing working-day and holiday mobility across spatial resolutions. For each of the 56 cities, we started from the origin--destination (OD) networks for working days (WD) and holidays (HD) used in the main analysis, defined on a regular grid with 1-km cells. We then aggregated these networks into nested grids with cell widths of 2 and 4\,km by merging blocks of $2\times2$ and $4\times4$ adjacent 1-km cells and summing the corresponding flows. All three resolutions are therefore built from the same geolocated Twitter-derived movements. At each resolution, CPC is computed on the cells whose centroid lies within the Functional Urban Area (FUA) of the city, as in the main analysis; because coarser cells are selected by their own centroid, the area covered differs slightly along the FUA boundary. We calculated the WD--HD CPC separately at each resolution. This comparison tests the effect of spatial aggregation on the relative ordering of cities; it does not require CPC values themselves to be equal across resolutions.

Let $n_{ij}^{R,s}$ denote the number of trips from cell $i$ to cell $j$ (including intra-cell flows, $i=j$) in regime $R\in\{\mathrm{WD},\mathrm{HD}\}$ and at cell width $s\in\{1,2,4\}\,\mathrm{km}$. The corresponding normalized share is $f_{ij}^{R,s}$; the extra superscript $s$ identifies the grid width. At $s=1\,\mathrm{km}$ we omit it and write $n_{ij}^{R}$ and $f_{ij}^{R}$. Within each regime and resolution, we normalize flows by their sum,

\begin{equation}
    f_{ij}^{R,s}
    =\frac{n_{ij}^{R,s}}{\sum_{k,l} n_{kl}^{R,s}}.
\label{eq:supp_fij}
\end{equation}

The CPC between the WD and HD networks of a city at resolution $s$ is
\begin{equation}
    \mathrm{CPC}^{(s)}
    =\sum_{i,j}\min\!\left(
        f_{ij}^{\mathrm{WD},s},
        f_{ij}^{\mathrm{HD},s}
    \right).
    \label{eq:supp_cpc}
\end{equation}
The sum includes the union of OD pairs present in either regime, with absent flows assigned weight zero. Because the flows in each regime sum to one after normalization, CPC ranges from 0 for no overlap to 1 for identical normalized OD networks. For each grid width, we ranked cities by their WD--HD CPC and calculated Spearman's rank correlation between each pair of rankings. Confidence intervals (95\%) were obtained by bootstrap resampling of cities (10{,}000 resamples).

\begin{figure}[t]
    \centering
    \includegraphics[width=8cm]{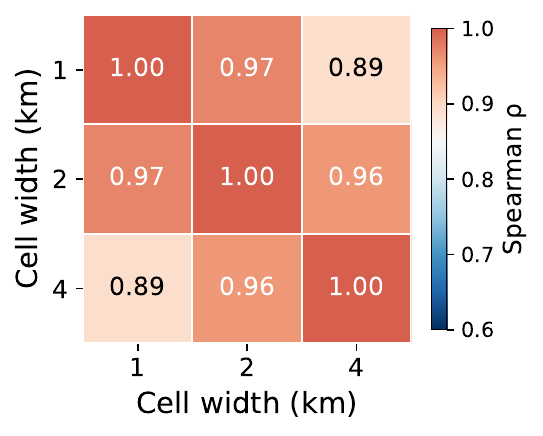}
    \caption{\textbf{Agreement between city rankings at different spatial resolutions.} Each entry is Spearman's rank correlation $\rho$ between city rankings based on working-day versus holiday CPC for the 56 cities, calculated within the Functional Urban Area on nested regular grids with the cell widths indicated on the axes. The 2- and 4-km grids are obtained by aggregating the 1-km OD networks. Diagonal entries compare each ranking with itself. Off-diagonal entries show $\rho=0.97$ for 1 versus 2\,km, $\rho=0.96$ for 2 versus 4\,km, and $\rho=0.89$ for 1 versus 4\,km.}
    \label{fig:supp_resolution}
\end{figure}

City rankings show very strong agreement between the 1- and 2-km grids ($\rho=0.97$, 95\% CI 0.94--0.98; Fig.~\ref{fig:supp_resolution}) and between the 2- and 4-km grids ($\rho=0.96$, 0.91--0.98). Agreement is lower between the finest and the coarsest grid: $\rho=0.89$ (0.80--0.95) between 1 and 4\,km. All correlations are significant ($p<10^{-19}$, $n=56$). Thus, moderate aggregation leaves the ordering of cities essentially unchanged, while the cumulative change from 1 to 4\,km is more noticeable, although the rankings remain strongly correlated. Absolute CPC values increase with cell width (mean 0.77, 0.84, and 0.90 at 1, 2, and 4\,km), because merging cells combines OD pairs that are distinct at finer resolution and thereby raises their measured overlap. The results support the use of CPC for ranking cities at a fixed resolution, with rankings that are robust to moderate changes in grid size, but they do not establish scale invariance of either CPC values or rankings. We use the 1-km grid for the main city-level analysis so that the OD networks retain the finest spatial detail examined here.

\clearpage
\section{Detected users and resident population}
\label{sec:supp_users_population}

To assess how the sample relates to the resident population, we compare the number of detected users in each city with its population. A user is counted in a city if they are classified as a resident and have at least one geolocated tweet assigned to a 1-km cell of the Functional Urban Area domain, i.e.\ a grid cell whose centroid lies in the FUA. Tweets are assigned to cells with the same rule used to build the OD networks, so tweets located only at a coarse scale (e.g.\ city-level places) are not counted. Population is the WorldPop 2020 estimate (unconstrained, people per pixel; \url{https://www.worldpop.org}) summed over the same FUA cells. In all cities this population differs by less than 1\% from the population of the full FUA polygon, so the collection window does not exclude populated parts of the FUAs. The WorldPop totals agree closely with the 2015 GHS population of the same FUAs (Pearson's $r=0.995$ on logarithmic scales; median ratio 1.05, range 0.81--1.31), and with the GHS values the correlation between users and population is unchanged ($r=0.70$ on logarithmic scales, Spearman's $\rho=0.70$). Table~\ref{tab:supp_users_population} lists the values for each city.

\begin{figure}[ht]
    \centering
    \includegraphics[width=14cm]{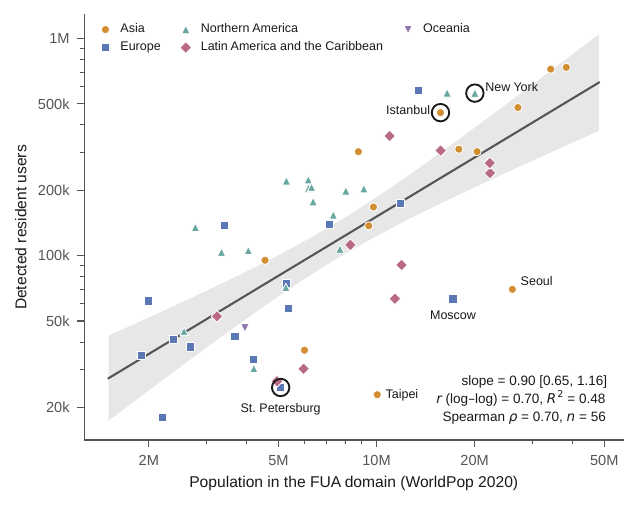}
    \caption{\textbf{Detected users and resident population} (1-km grid, Functional Urban Area, 56 cities). Detected resident users against WorldPop 2020 population of the FUA domain, on logarithmic axes. The line is the least-squares fit of $\log_{10}$ users on $\log_{10}$ population, with its 95\% confidence band; the slope is reported with its 95\% confidence interval. The three cities analysed in the main text (New York, St.~Petersburg and Istanbul) are circled. The fit corresponds to a typical penetration rate of about 15 detected users per 1,000 inhabitants (from about 18 at 2 million to 13 at 40 million inhabitants, since the slope is slightly below 1). The four labelled cities are the furthest from the fit: Taipei and Seoul have about one sixth of the typical rate, Moscow and St.~Petersburg about one quarter and one third. Distance from the line measures the deviation of a city's penetration from the typical rate, not the representativeness of its users. Colors and markers indicate the region.}
    \label{fig:supp_users_population}
\end{figure}

The number of detected users ranges from 18,025 (Stockholm) to 736,164 (Tokyo), for a total of 10.3 million users. It is strongly correlated with population (Fig.~\ref{fig:supp_users_population}): Pearson's $r=0.70$ on logarithmic scales ($R^2=0.48$), Spearman's $\rho=0.70$ ($p<10^{-8}$, $n=56$). The slope of the log--log fit is $0.90$ (95\% CI 0.65--1.16), and $1.01$ (0.72--1.29) when region fixed effects are included ($R^2=0.58$). Both are compatible with a number of users proportional to population. The proportionality factor, however, varies widely across cities: the penetration rate ranges from 2.3 users per 1,000 inhabitants (Taipei) to 48.6 (Boston), with a median of 17.3. Penetration is highest in Northern American cities (median 27.8) and lower in Asia (17.3), Europe (14.1), and Latin America and the Caribbean (11.4); the fit corresponds to a typical rate of about 15 users per 1,000 inhabitants (geometric mean across cities 15.5), and the cities furthest below it, Taipei, Seoul, Moscow and St.~Petersburg, have 15--30\% of this rate. Penetration is not related to city size (Spearman's $\rho=-0.04$, $p=0.78$), so larger cities are not systematically over- or under-sampled relative to their population.

\begin{table*}[ht]
\centering
\caption{\textbf{Detected users and population by city}
(1-km grid, Functional Urban Area).
Pop.: WorldPop 2020 population of the FUA domain, in millions;
Users: detected resident users; Pen.: users per 1,000 inhabitants.
Cities are ranked by CPC in descending order, as in Table~\ref{tab:supp_ranking}.
Users are distinct individuals and are not comparable with the trip counts of Table~\ref{tab:supp_data_coverage}:
each user contributes several trips (median 65 trips per user, range 38--169).}
\label{tab:supp_users_population}
\resizebox{\textwidth}{!}{%
\begin{tabular}{@{}r l r r r @{\hspace{1.5em}} r l r r r @{\hspace{1.5em}} r l r r r@{}}
\toprule
Rank & City & Pop. & Users & Pen. & Rank & City & Pop. & Users & Pen. & Rank & City & Pop. & Users & Pen. \\
\midrule
 1 & Caracas          &  3.24 &    52,506 & 16.2 & 20 & Lima             & 11.39 &    63,338 &  5.6 & 39 & Guadalajara      &  5.97 &    30,097 &  5.0 \\
 2 & Istanbul         & 15.72 &   455,537 & 29.0 & 21 & Bandung          &  9.46 &   137,154 & 14.5 & 40 & Taipei           & 10.05 &    22,885 &  2.3 \\
 3 & Jakarta          & 34.26 &   722,627 & 21.1 & 22 & Kuala Lumpur     &  8.80 &   300,977 & 34.2 & 41 & Berlin           &  4.19 &    33,363 &  8.0 \\
 4 & Bogota           & 11.94 &    90,566 &  7.6 & 23 & Vancouver        &  2.57 &    44,854 & 17.5 & 42 & Atlanta          &  6.39 &   177,262 & 27.8 \\
 5 & Singapore        &  4.55 &    95,166 & 20.9 & 24 & Montreal         &  4.20 &    30,217 &  7.2 & 43 & Phoenix          &  5.27 &    71,393 & 13.6 \\
 6 & Manila           & 27.16 &   480,865 & 17.7 & 25 & New York         & 20.04 &   560,170 & 28.0 & 44 & Chicago          &  9.14 &   203,395 & 22.3 \\
 7 & Hong Kong        &  6.01 &    36,678 &  6.1 & 26 & Washington DC    &  6.18 &   223,689 & 36.2 & 45 & Brussels         &  2.38 &    41,206 & 17.3 \\
 8 & Rio de Janeiro   & 10.97 &   355,519 & 32.4 & 27 & Los Angeles      & 16.47 &   561,784 & 34.1 & 46 & Philadelphia     &  6.32 &   206,525 & 32.7 \\
 9 & Buenos Aires     & 15.74 &   304,531 & 19.3 & 28 & Milan            &  5.36 &    57,048 & 10.6 & 47 & Houston          &  7.37 &   153,839 & 20.9 \\
10 & Sao Paulo        & 22.31 &   240,010 & 10.8 & 29 & Toronto          &  7.72 &   107,265 & 13.9 & 48 & Dublin           &  1.90 &    34,641 & 18.3 \\
11 & Barcelona        &  5.30 &    74,489 & 14.1 & 30 & Miami            &  6.19 &   205,143 & 33.2 & 49 & Detroit--Windsor &  4.04 &   105,631 & 26.1 \\
12 & Santo Domingo    &  4.95 &    26,377 &  5.3 & 31 & Manchester       &  3.42 &   137,942 & 40.4 & 50 & Seoul            & 26.13 &    69,904 &  2.7 \\
13 & Tokyo            & 38.23 &   736,164 & 19.3 & 32 & London           & 13.42 &   577,811 & 43.0 & 51 & Dallas           &  8.05 &   198,535 & 24.7 \\
14 & Madrid           &  7.17 &   139,014 & 19.4 & 33 & Bangkok          & 20.35 &   301,347 & 14.8 & 52 & Nagoya           &  9.79 &   167,393 & 17.1 \\
15 & Paris            & 11.86 &   174,309 & 14.7 & 34 & San Diego        &  3.34 &   103,869 & 31.1 & 53 & Stockholm        &  2.20 &    18,025 &  8.2 \\
16 & San Francisco    &  5.29 &   220,996 & 41.8 & 35 & Osaka            & 17.89 &   309,028 & 17.3 & 54 & Santiago         &  8.31 &   112,053 & 13.5 \\
17 & Rome             &  3.67 &    42,537 & 11.6 & 36 & Mexico City      & 22.28 &   266,746 & 12.0 & 55 & St.~Petersburg   &  5.08 &    24,696 &  4.9 \\
18 & Boston           &  2.78 &   134,982 & 48.6 & 37 & Sydney           &  3.95 &    46,427 & 11.8 & 56 & Moscow           & 17.17 &    63,071 &  3.7 \\
19 & Lisbon           &  2.69 &    37,946 & 14.1 & 38 & Amsterdam        &  1.99 &    61,954 & 31.1 &    &                  &       &           &      \\
\bottomrule
\end{tabular}%
}
\end{table*}

\clearpage
\section{City ranking by working-day--holiday CPC}
\label{sec:supp_ranking}

Table~\ref{tab:supp_ranking}  reports the CPC values of the 56 cities at 1-km resolution, computed within the Functional Urban Area of each city. Cities are ranked in descending order of CPC, with higher values indicating greater overlap between working-day and holiday OD flow distributions. CPC values range from 0.636 in Moscow to 0.883 in Caracas, with a median of 0.770. Values are displayed to three decimal places, while city rankings are determined using the unrounded values.

\begin{table*}[ht]
\centering
\caption{\textbf{Ranking of cities by CPC} (1-km grid, Functional Urban Area).
Values are rounded to three decimal places; ranks follow the unrounded values.}
\label{tab:supp_ranking}
\resizebox{\textwidth}{!}{%
\begin{tabular}{@{}r l r @{\hspace{1.5em}} r l r @{\hspace{1.5em}} r l r@{}}
\toprule
Rank & City & CPC & Rank & City & CPC & Rank & City & CPC \\
\midrule
 1 & Caracas         & 0.883 & 20 & Lima           & 0.792 & 39 & Guadalajara      & 0.742 \\
 2 & Istanbul        & 0.859 & 21 & Bandung        & 0.787 & 40 & Taipei           & 0.740 \\
 3 & Jakarta         & 0.851 & 22 & Kuala Lumpur   & 0.783 & 41 & Berlin           & 0.739 \\
 4 & Bogota          & 0.843 & 23 & Vancouver      & 0.778 & 42 & Atlanta          & 0.733 \\
 5 & Singapore       & 0.842 & 24 & Montreal       & 0.778 & 43 & Phoenix          & 0.728 \\
 6 & Manila          & 0.842 & 25 & New York       & 0.774 & 44 & Chicago          & 0.725 \\
 7 & Hong Kong       & 0.839 & 26 & Washington DC  & 0.772 & 45 & Brussels         & 0.723 \\
 8 & Rio de Janeiro  & 0.837 & 27 & Los Angeles    & 0.772 & 46 & Philadelphia     & 0.718 \\
 9 & Buenos Aires    & 0.835 & 28 & Milan          & 0.771 & 47 & Houston          & 0.716 \\
10 & Sao Paulo       & 0.830 & 29 & Toronto        & 0.769 & 48 & Dublin           & 0.711 \\
11 & Barcelona       & 0.827 & 30 & Miami          & 0.769 & 49 & Detroit--Windsor & 0.710 \\
12 & Santo Domingo   & 0.822 & 31 & Manchester     & 0.769 & 50 & Seoul            & 0.699 \\
13 & Tokyo           & 0.816 & 32 & London         & 0.767 & 51 & Dallas           & 0.692 \\
14 & Madrid          & 0.809 & 33 & Bangkok        & 0.763 & 52 & Nagoya           & 0.683 \\
15 & Paris           & 0.808 & 34 & San Diego      & 0.761 & 53 & Stockholm        & 0.667 \\
16 & San Francisco   & 0.799 & 35 & Osaka          & 0.756 & 54 & Santiago         & 0.667 \\
17 & Rome            & 0.797 & 36 & Mexico City    & 0.750 & 55 & St.~Petersburg   & 0.645 \\
18 & Boston          & 0.796 & 37 & Sydney         & 0.750 & 56 & Moscow           & 0.636 \\
19 & Lisbon          & 0.796 & 38 & Amsterdam      & 0.747 &    &                  &       \\
\bottomrule
\end{tabular}%
}
\end{table*}

\clearpage

\section{CPC regression model: region effects}
\label{sec:supp_model}

\begin{figure}[ht]
    \centering
    \includegraphics[width=0.6\textwidth]{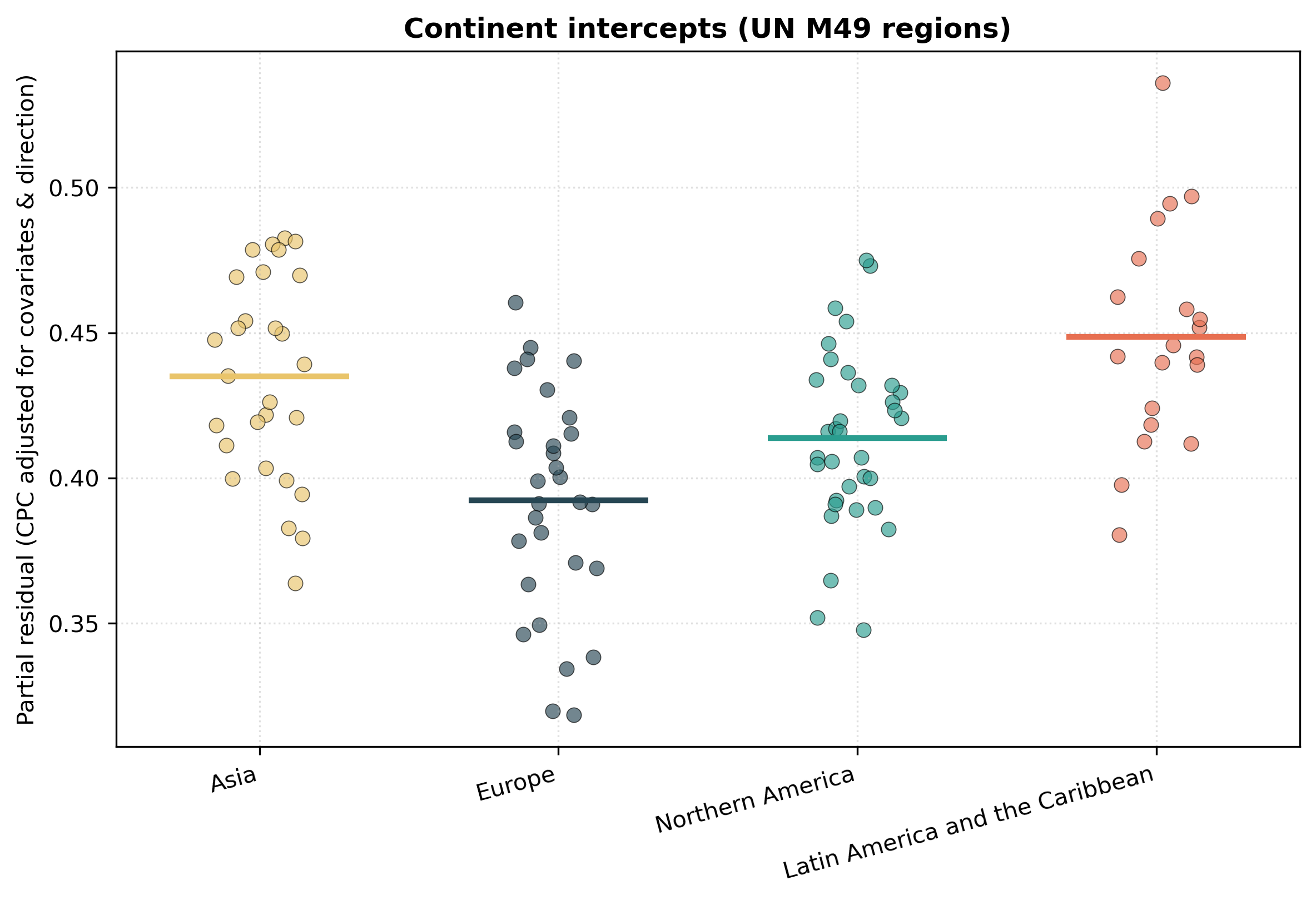}
    \caption{\textbf{Region effects: partial residuals.} Distribution of the partial residuals of CPC for the cities of each region. Sydney, the only city in Oceania, is grouped with the Asian cities in the model.}
    \label{fig:cpc_model_residuals}
\end{figure}

\begin{figure}[ht]
    \centering
    \includegraphics[width=0.6\textwidth]{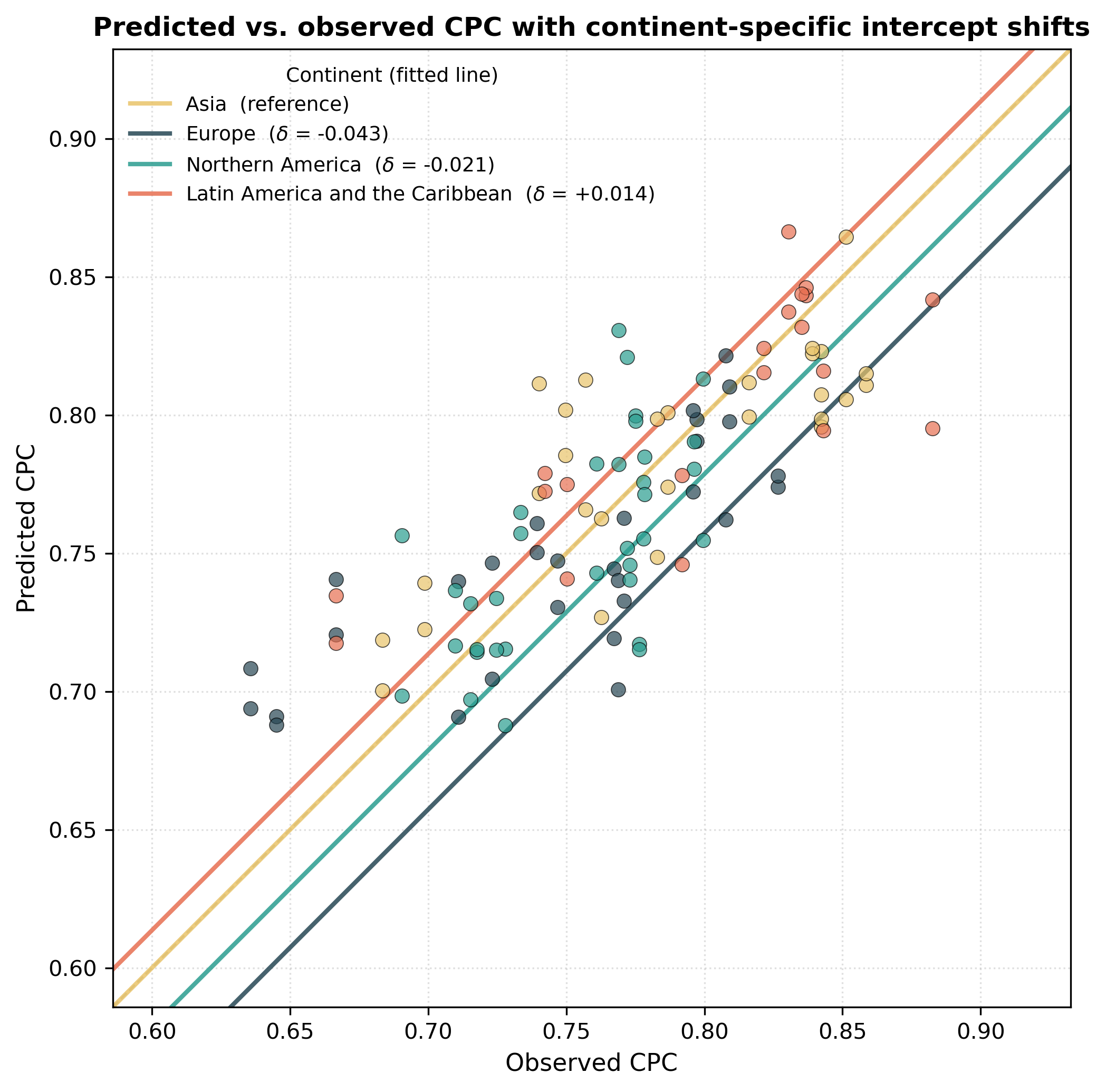}
    \caption{\textbf{Predicted versus observed CPC.} Each point is a city, colored by region. The model combines global covariate effects with region fixed effects, so the region-specific fits (lines) are parallel. The model explains $R^2=0.62$ of the variance of CPC across cities; the remaining 38\% is not captured by the covariates and appears as the spread of the points around the region-specific lines.}
    \label{fig:cpc_continent_fit}
\end{figure}

\FloatBarrier

\clearpage
\section{Deep Gravity model performance}
In Table~\ref{tab:cpc_results} the performances of the Deep Gravity-like model per city and regime are shown.

\begin{table*}[ht]
\centering
\caption{\textbf{Deep Gravity-like model performance by city and regime.}
ACC between observed and predicted origin-destination flows on working days (WD) and holidays (HD).}
\label{tab:cpc_results}
\resizebox{\textwidth}{!}{%
\begin{tabular}{@{}l c c @{\hspace{1.5em}} l c c @{\hspace{1.5em}} l c c@{}}
\toprule
City & WD & HD & City & WD & HD & City & WD & HD \\
\midrule
Amsterdam        & 0.773 & 0.774 & Jakarta          & 0.770 & 0.766 & Phoenix          & 0.742 & 0.737 \\
Atlanta          & 0.763 & 0.765 & Kuala Lumpur     & 0.756 & 0.753 & Rio de Janeiro   & 0.761 & 0.760 \\
Bandung          & 0.743 & 0.738 & Lima             & 0.763 & 0.768 & Rome             & 0.779 & 0.782 \\
Bangkok          & 0.787 & 0.790 & Lisbon           & 0.788 & 0.798 & San Diego        & 0.762 & 0.760 \\
Barcelona        & 0.745 & 0.742 & London           & 0.691 & 0.687 & San Francisco    & 0.776 & 0.778 \\
Berlin           & 0.753 & 0.758 & Los Angeles      & 0.788 & 0.784 & Santiago         & 0.706 & 0.711 \\
Bogota           & 0.760 & 0.762 & Madrid           & 0.776 & 0.773 & Santo Domingo    & 0.776 & 0.783 \\
Boston           & 0.807 & 0.812 & Manchester       & 0.823 & 0.819 & Sao Paulo        & 0.761 & 0.769 \\
Brussels         & 0.767 & 0.775 & Manila           & 0.726 & 0.730 & Seoul            & 0.735 & 0.743 \\
Buenos Aires     & 0.724 & 0.735 & Mexico City      & 0.785 & 0.792 & Singapore        & 0.759 & 0.758 \\
Caracas          & 0.788 & 0.786 & Miami            & 0.764 & 0.772 & St.~Petersburg   & 0.770 & 0.766 \\
Chicago          & 0.735 & 0.739 & Milan            & 0.771 & 0.771 & Stockholm        & 0.795 & 0.794 \\
Dallas           & 0.747 & 0.738 & Montreal         & 0.746 & 0.740 & Sydney           & 0.752 & 0.758 \\
Detroit--Windsor & 0.729 & 0.726 & Moscow           & 0.762 & 0.768 & Taipei           & 0.755 & 0.762 \\
Dublin           & 0.732 & 0.731 & Nagoya           & 0.759 & 0.759 & Tokyo            & 0.755 & 0.758 \\
Guadalajara      & 0.755 & 0.750 & New York         & 0.795 & 0.793 & Toronto          & 0.812 & 0.818 \\
Hong Kong        & 0.766 & 0.757 & Osaka            & 0.777 & 0.774 & Vancouver        & 0.761 & 0.765 \\
Houston          & 0.753 & 0.755 & Paris            & 0.774 & 0.773 & Washington DC    & 0.748 & 0.749 \\
Istanbul         & 0.677 & 0.672 & Philadelphia     & 0.789 & 0.785 &                  &       &       \\
\bottomrule
\end{tabular}
}
\end{table*}

\clearpage
\section{A practical comparison of urban features rankings and CPC}

\begin{figure*}[h]
  \centering
  \includegraphics[width=\textwidth]{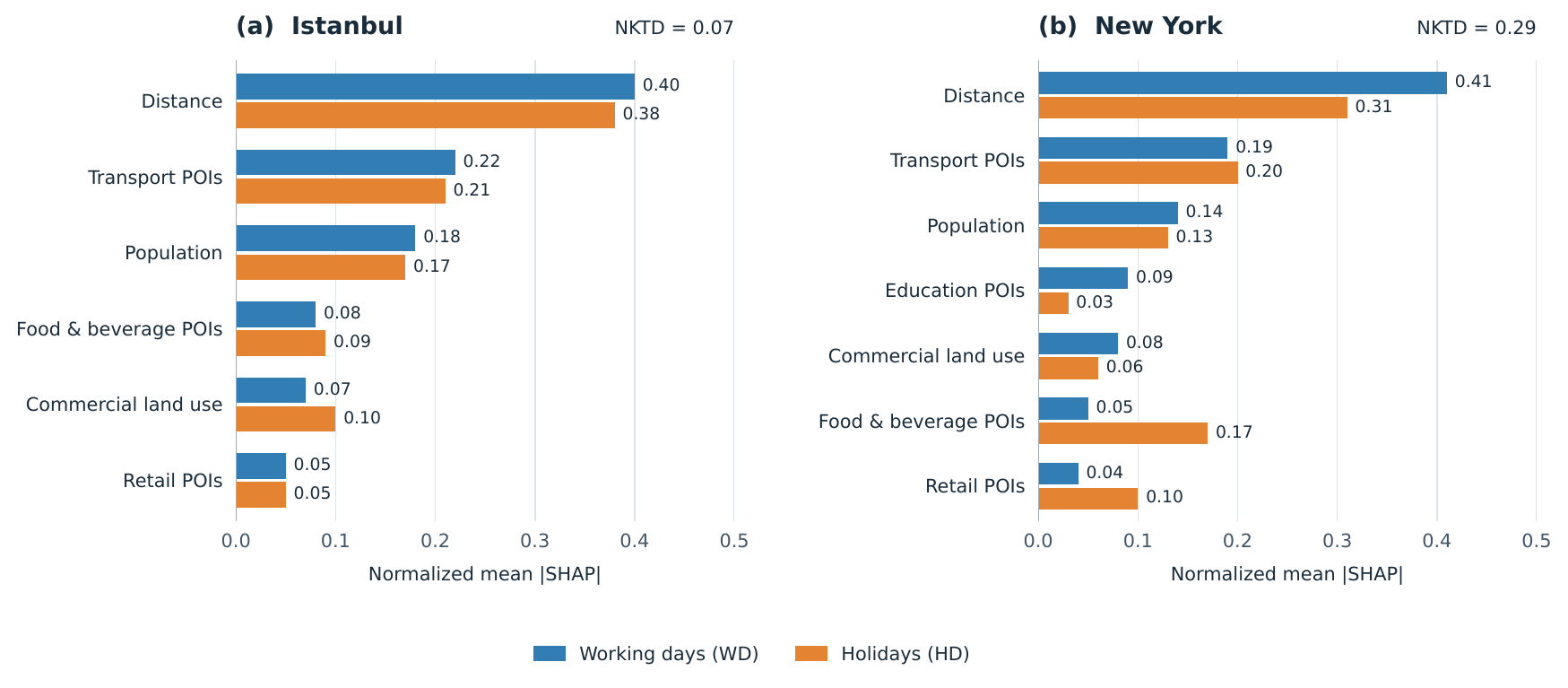}
    \caption{\textbf{Changes in SHAP feature importance between working days and holidays.}
    Mean absolute SHAP values for (\textbf{a}) Istanbul (CPC $=0.859$, NKTD $=0.07$) and (\textbf{b}) New York 
    (CPC $=0.774$, NKTD $=0.29$). Features are ordered by decreasing importance on working days (WD). SHAP values 
    are normalized to sum to unity within each city and temporal regime. Blue and orange bars represent working days (WD) and holidays (HD), respectively. Istanbul exhibits a nearly invariant feature hierarchy, with a single pairwise inversion between food and beverage POIs and commercial land use. New York exhibits a more pronounced reordering, with six discordant pairs out of 21, driven primarily by the increased importance of food and beverage and retail POIs and the decreased importance of education POIs on holidays.}
  \label{fig:shap}
\end{figure*}

To illustrate how SHAP attributions differ in practice, we examine Istanbul and New York as representative cases of contrasting temporal attractor stability (Fig.~\ref{fig:shap}; Table~\ref{tab:shap_ny_ist}). In both cities, distance is the single most important predictor of flow generation under both temporal regimes, consistent with the gravity-based intuition underlying the CSDG model. Beyond distance, however, the two cities diverge sharply.

In Istanbul, the feature-importance ranking is nearly identical across regimes. Transport-related POIs constitute the second strongest predictor under both weekday (mean $|\mathrm{SHAP}| = 0.22$) and holiday conditions ($0.21$), reflecting the central role of Istanbul's dense transit infrastructure in organizing movement regardless of temporal context. Population ranks third in both regimes ($0.18$ and $0.17$, respectively). Food and beverage POIs and commercial land use exchange ranks marginally in the holiday regime (WD: $0.08$ and $0.07$; HOL: $0.09$ and $0.10$), but this single pairwise inversion is the only discordant element in an otherwise invariant attractor hierarchy (NKTD~$= 0.07$). This near-zero NKTD indicates that Istanbul's mobility is governed by a stable spatial logic in which transit accessibility and population density jointly constrain flows across both working and leisure periods.

New York presents a markedly different picture. On weekdays, the dominant predictors after distance are transport POIs ($0.19$) and population ($0.14$), with education-related POIs ranking fourth ($0.09$)-consistent with a mobility regime organized around commuting and institutional activity. On holidays, food and beverage POIs rise from sixth to third place ($0.17$), while retail POIs climb from seventh to fifth ($0.10$). Education-related POIs fall to the lowest-ranked position ($0.03$), and population drops from third to fourth. Transport POIs remain the second strongest predictor under both regimes, though their absolute share changes little ($0.19$ on weekdays, $0.20$ on holidays). This reordering (NKTD~$= 0.29$, corresponding to six discordant feature pairs out of twenty-one) captures a genuine functional shift in the types of urban areas that attract movement: the holiday geography of New York is organized around consumption and dining rather than institutional destinations, whereas weekday mobility is structured around commuting corridors and employment centres. This finding is consistent with New York's strongly polycentric holiday mobility, visible in Figure~1a, where leisure activity disperses across commercial and waterfront districts rather than concentrating along the radial transit axes that dominate weekday patterns.

\begin{table}[h]
\centering
\caption{SHAP feature attributions for Istanbul and New York under weekday (WD) and holiday (HD) regimes. Values report the mean absolute SHAP contribution of each feature group, normalized to sum to unity within each city-regime combination. Features are listed in weekday rank order for each city; ranks in parentheses. Values may not sum to exactly 1.00 due to rounding.}
\label{tab:shap_ny_ist}
\begin{tabular}{lcccc}
 & \multicolumn{2}{c}{\textbf{Istanbul}} & \multicolumn{2}{c}{\textbf{New York}} \\
\textbf{Feature \ / \ Regime} & \textbf{WD} & \textbf{HD} & \textbf{WD} & \textbf{HD} \\
\hline
Distance              & 0.40\;(1) & 0.38\;(1) & 0.41\;(1) & 0.31\;(1) \\
Transport POIs        & 0.22\;(2) & 0.21\;(2) & 0.19\;(2) & 0.20\;(2) \\
Population            & 0.18\;(3) & 0.17\;(3) & 0.14\;(3) & 0.13\;(4) \\
Food \& Bev.\ POIs   & 0.08\;(4) & 0.09\;(5) & 0.05\;(6) & 0.17\;(3) \\
Commercial LU         & 0.07\;(5) & 0.10\;(4) & 0.08\;(5) & 0.06\;(6) \\
Retail POIs           & 0.05\;(6) & 0.05\;(6) & 0.04\;(7) & 0.10\;(5) \\
Education POIs        & -       & -       & 0.09\;(4) & 0.03\;(7) \\
\hline
NKTD (WD vs.\ WE)   & \multicolumn{2}{c}{0.07} & \multicolumn{2}{c}{0.29} \\
\end{tabular}
\end{table}

\FloatBarrier
\clearpage

\section{SHAP feature contributions for all cities}
\label{sec:supp_shap_all}

The following Figures report, for each of the 56 cities in alphabetical order, the SHAP contributions of the eight features with the largest absolute contribution in the working-day and holiday Deep Gravity models.

\newcommand{\shapcity}[2]{%
\begin{figure}[!htbp]
    \centering
    \includegraphics[width=\textwidth,height=0.4\textheight,keepaspectratio]{shap/shap_#1.pdf}
    \caption{\textbf{SHAP feature contributions, #2.} Contributions of the eight features with the largest absolute SHAP values in the working-day and holiday Deep Gravity models.}
    \label{fig:shap_#1}
\end{figure}\FloatBarrier}%

\shapcity{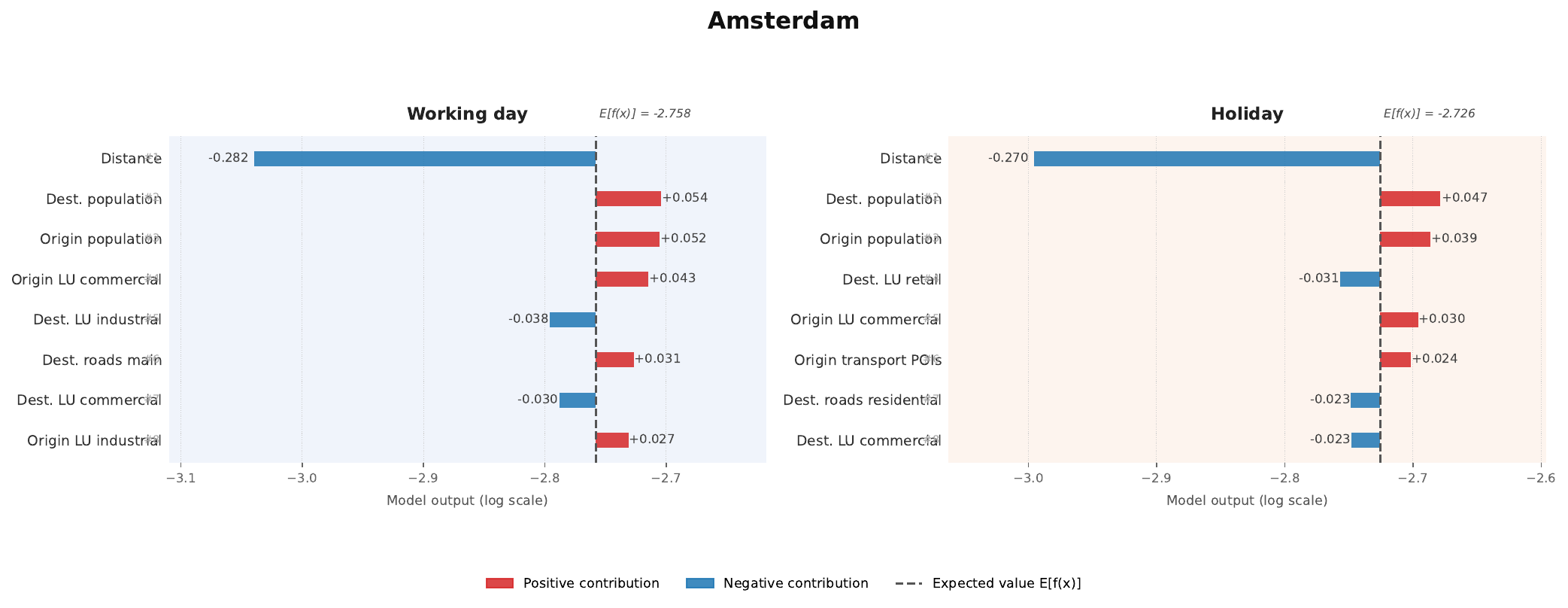}{Amsterdam}
\shapcity{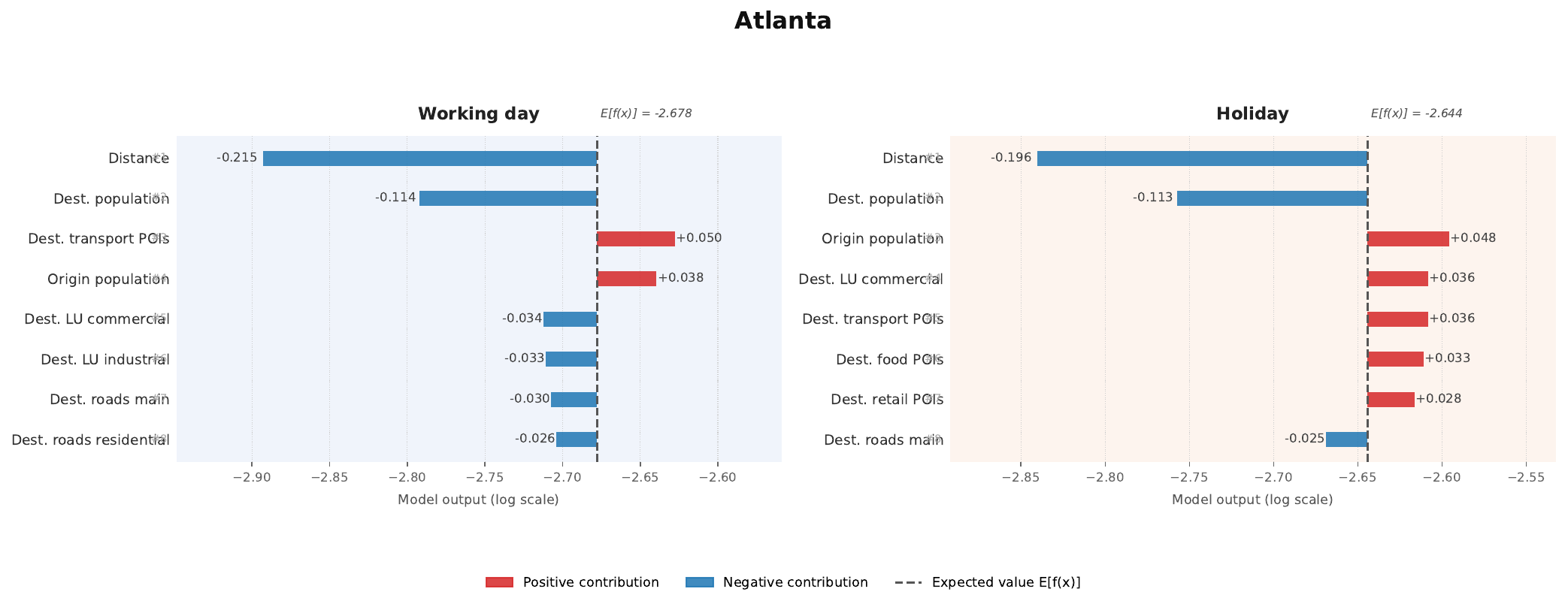}{Atlanta}
\shapcity{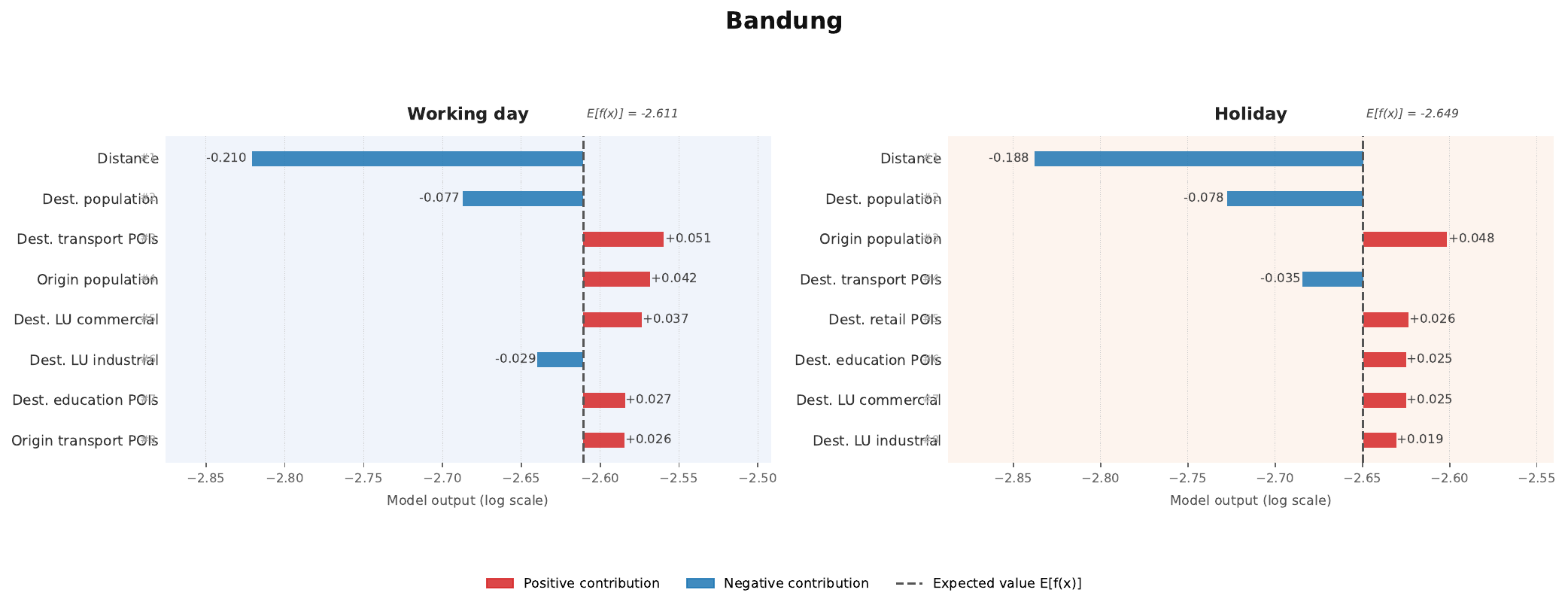}{Bandung}
\shapcity{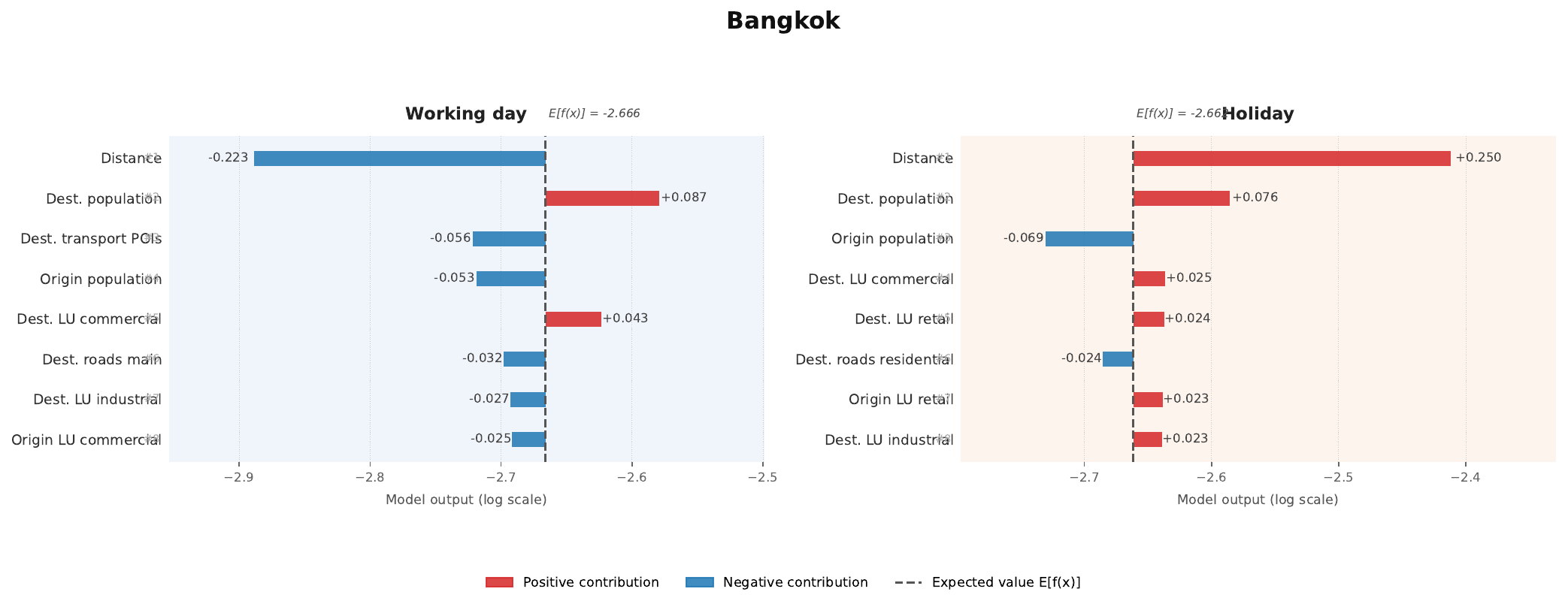}{Bangkok}
\shapcity{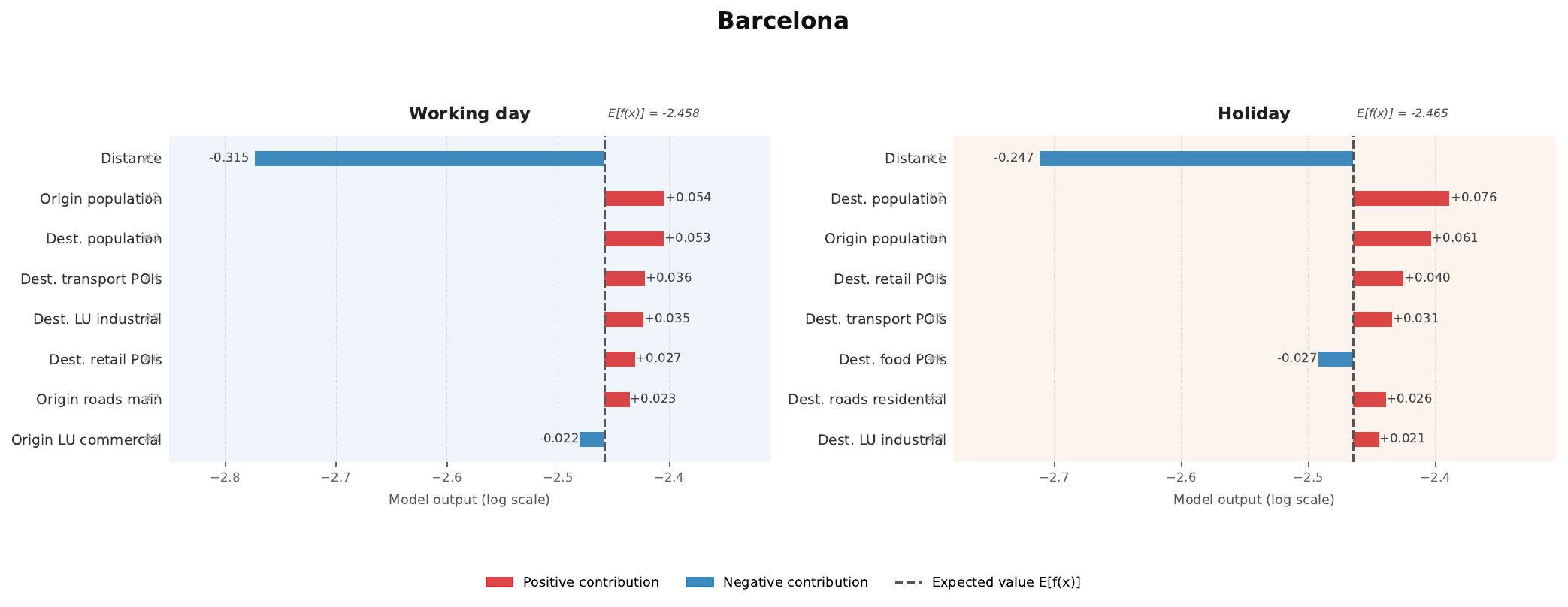}{Barcelona}
\shapcity{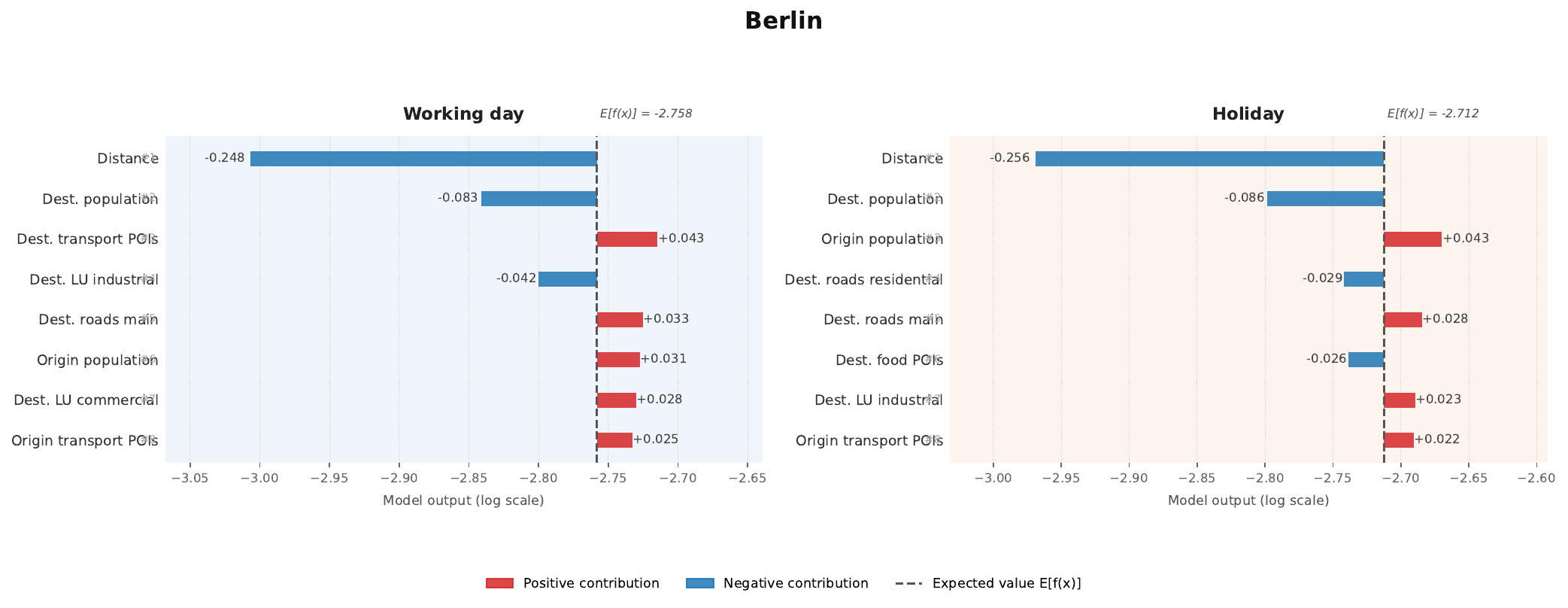}{Berlin}
\shapcity{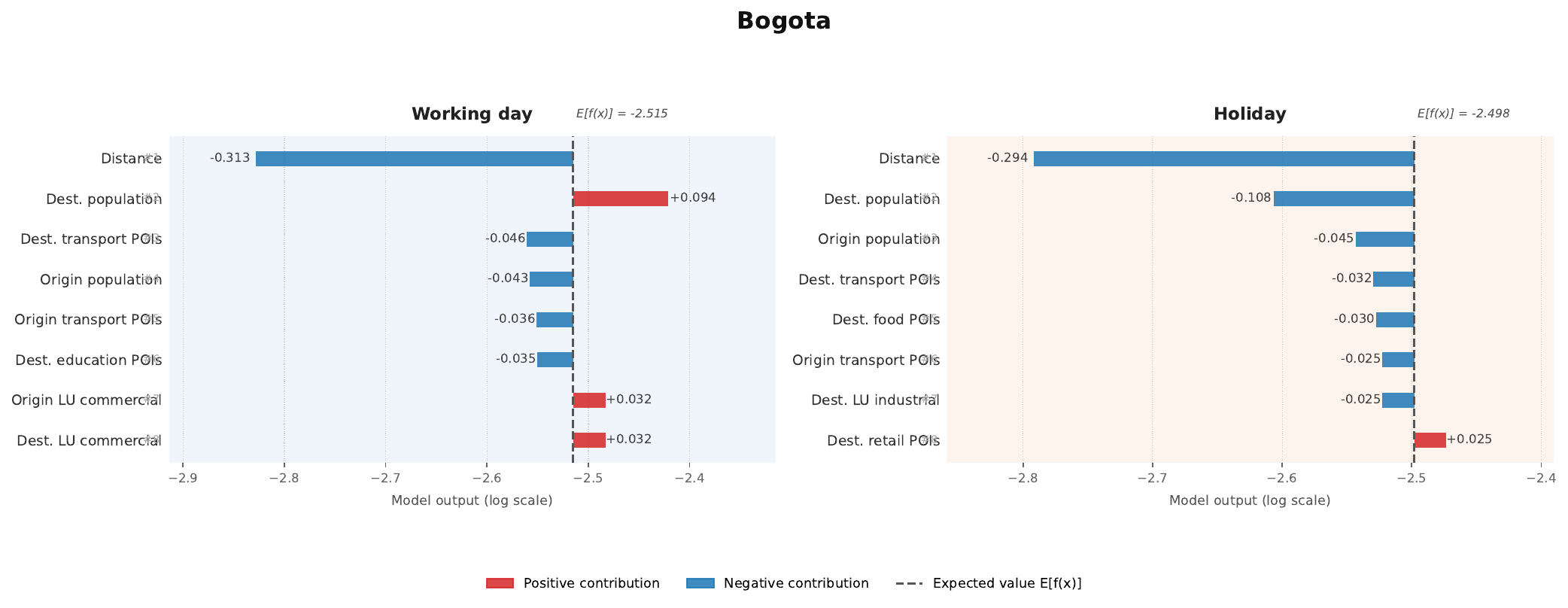}{Bogota}
\shapcity{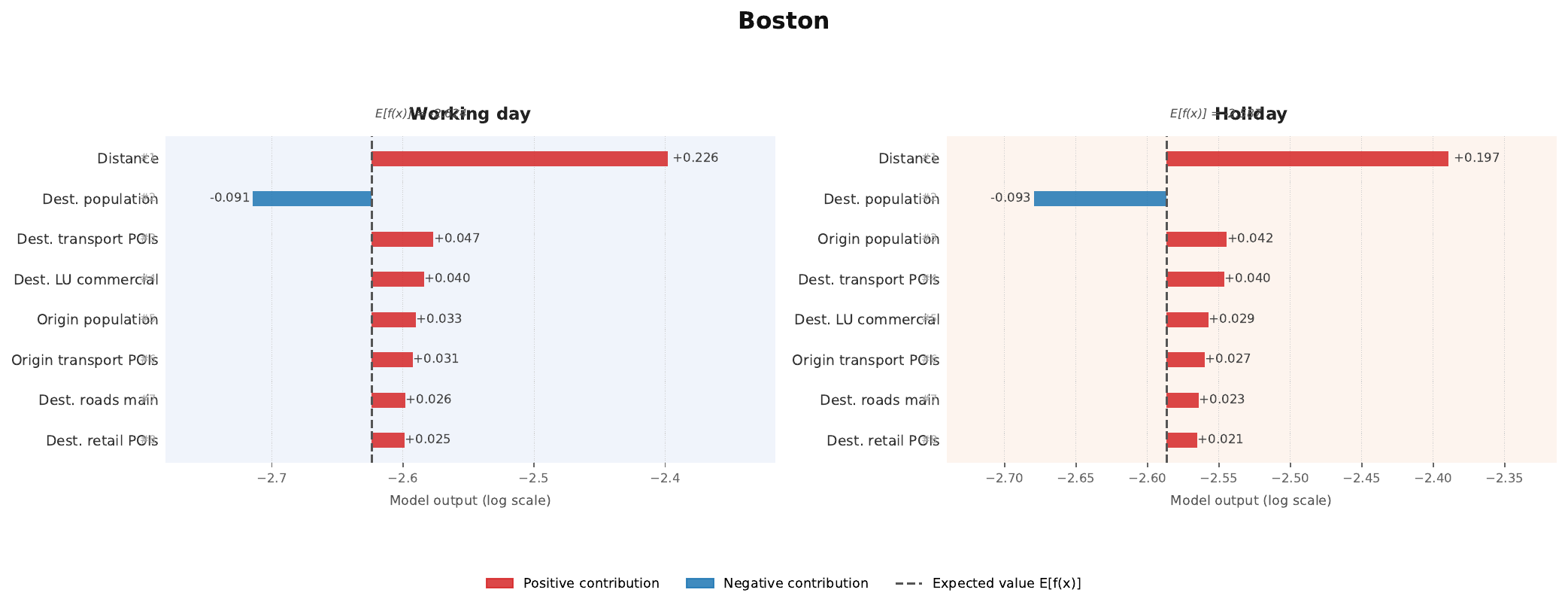}{Boston}
\shapcity{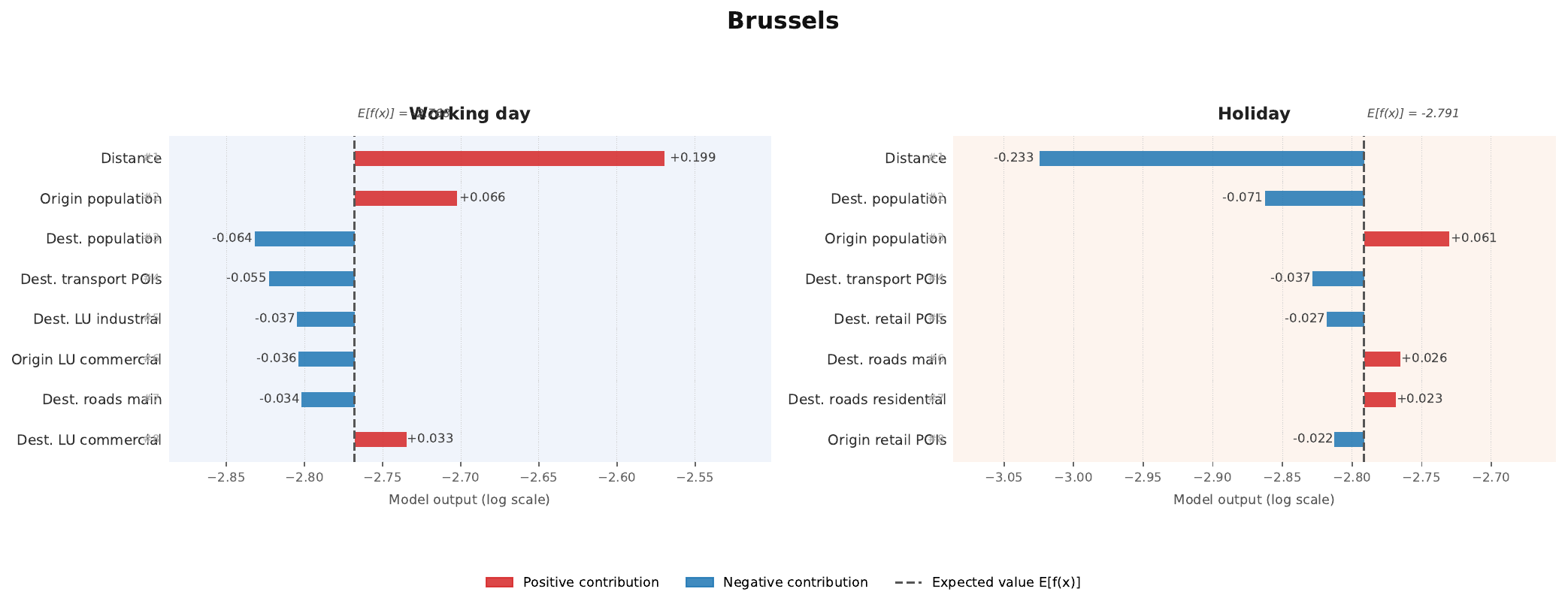}{Brussels}
\shapcity{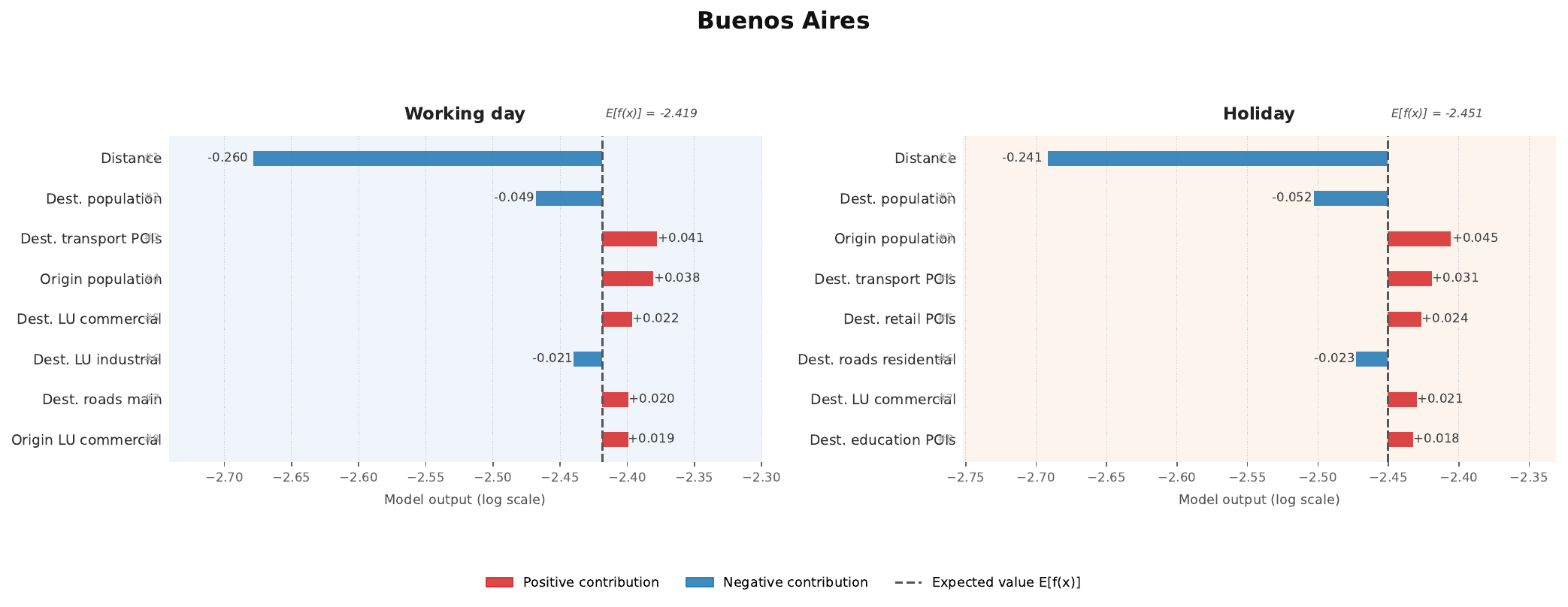}{Buenos Aires}
\shapcity{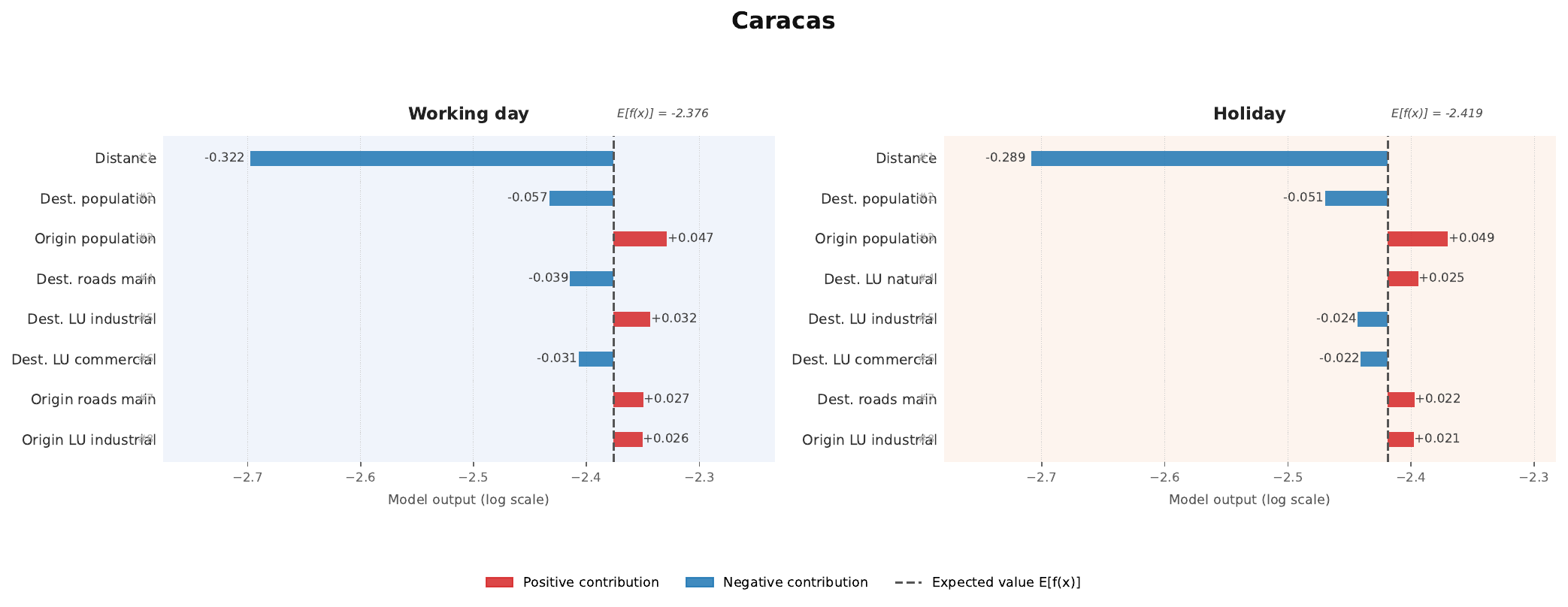}{Caracas}
\shapcity{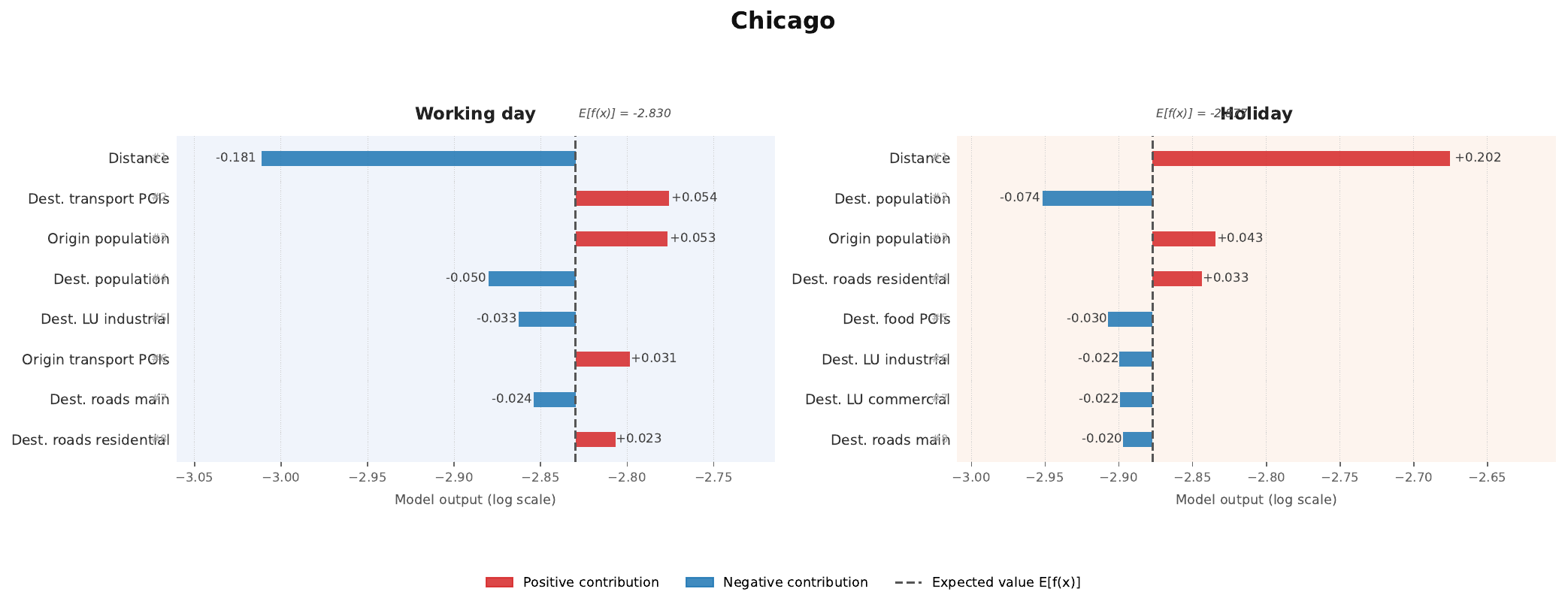}{Chicago}
\shapcity{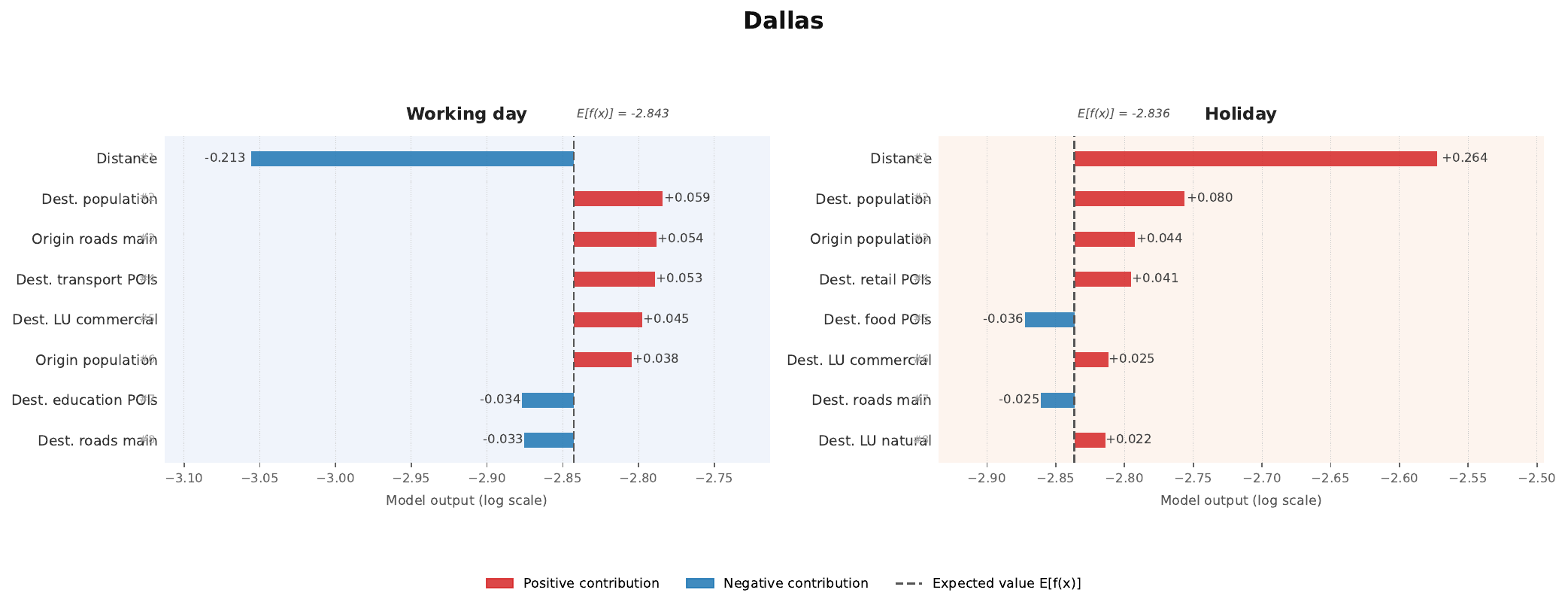}{Dallas}
\shapcity{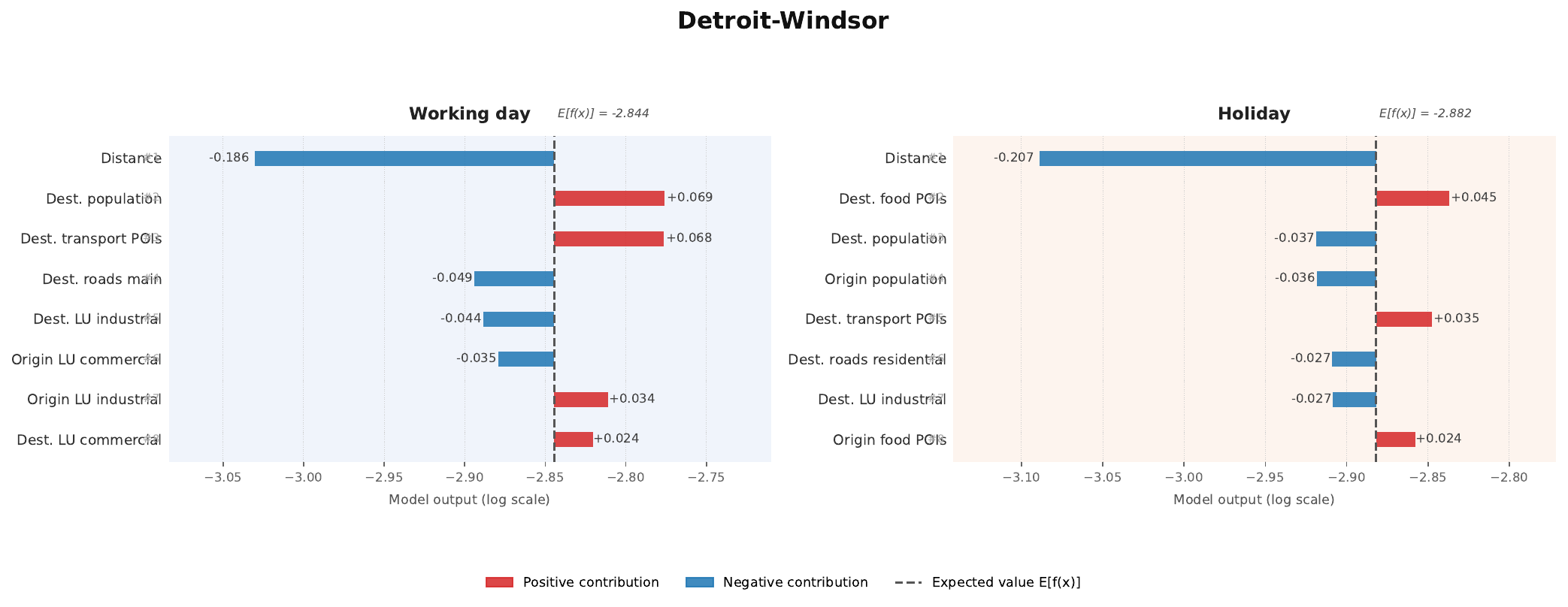}{Detroit--Windsor}
\shapcity{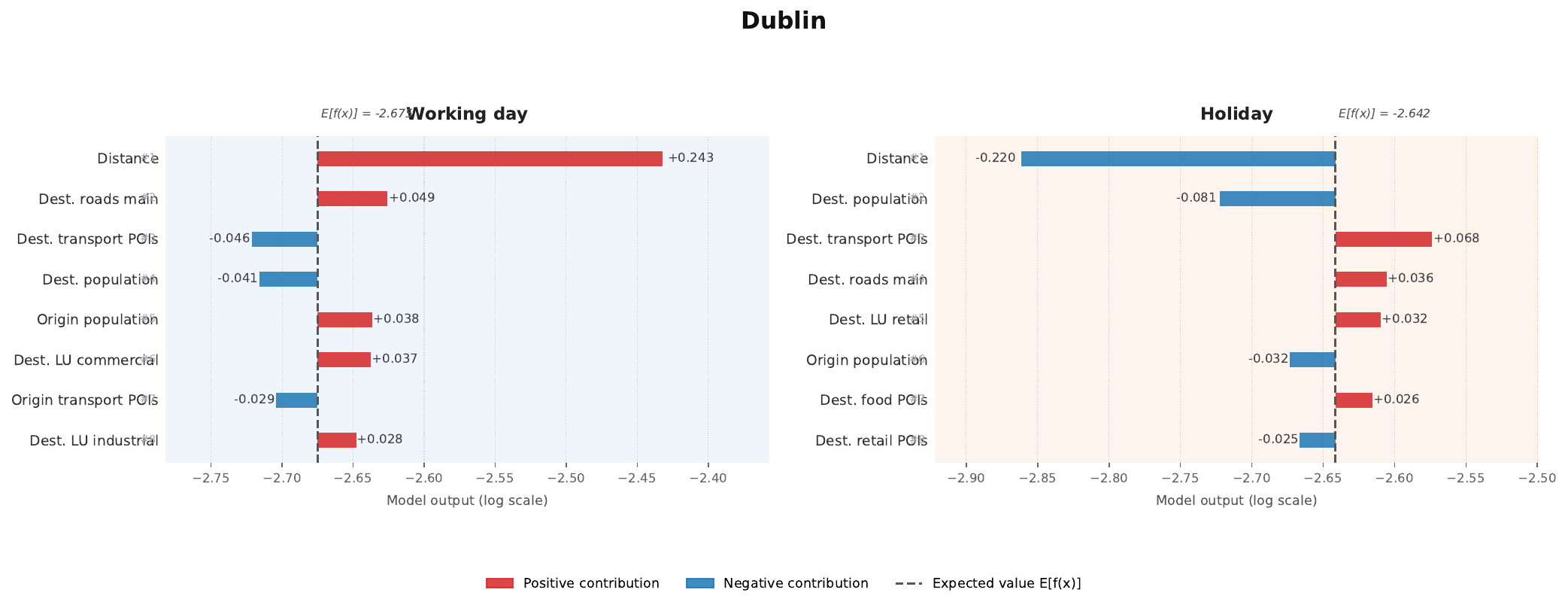}{Dublin}
\shapcity{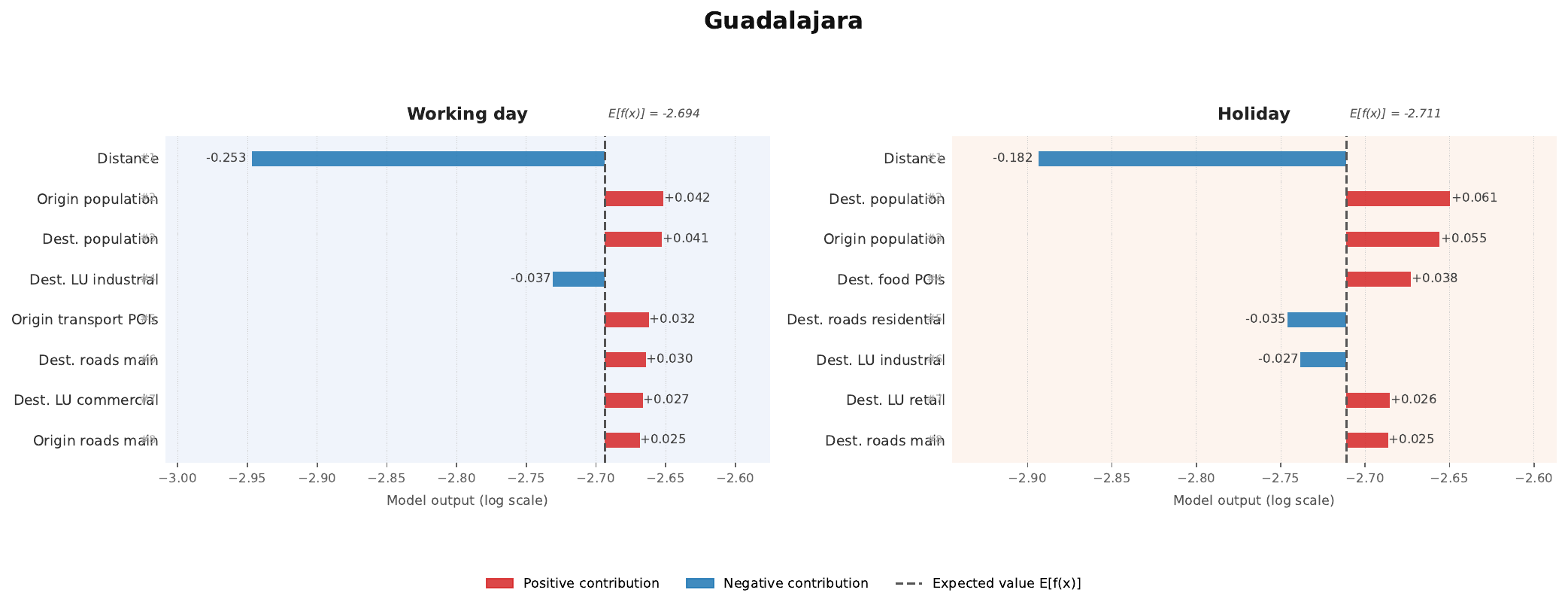}{Guadalajara}
\shapcity{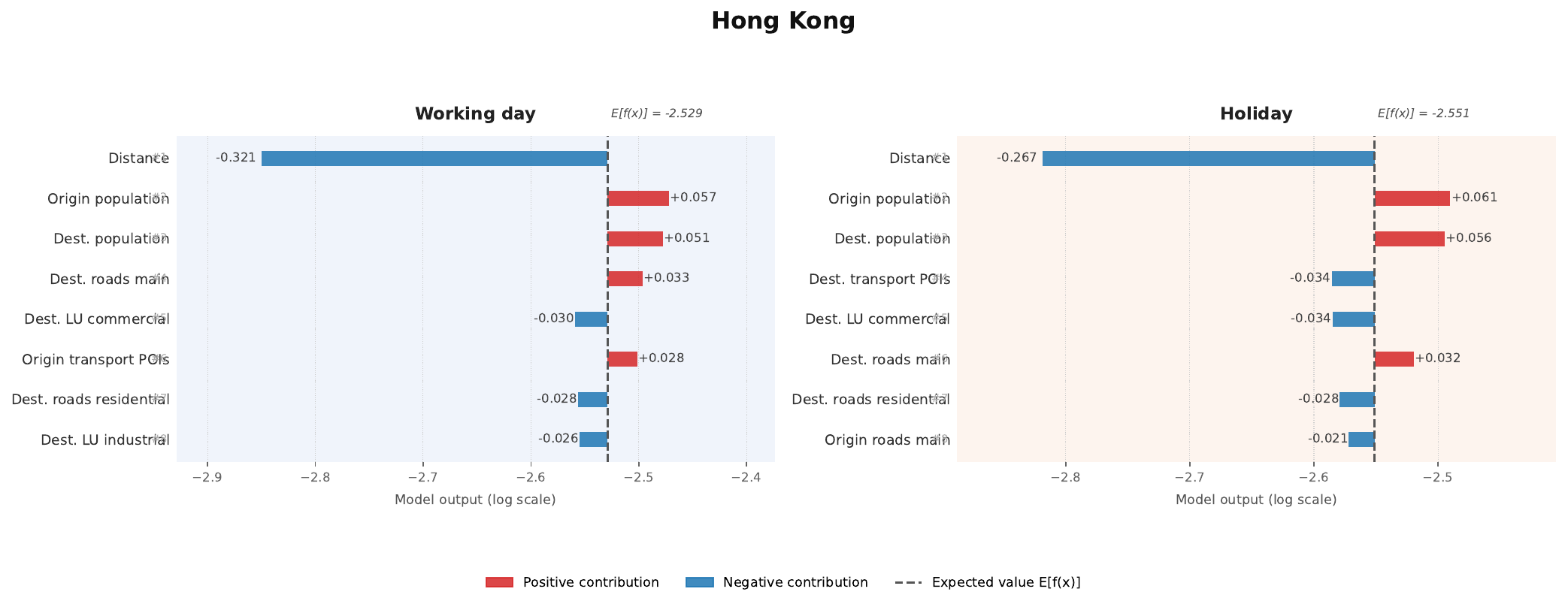}{Hong Kong}
\shapcity{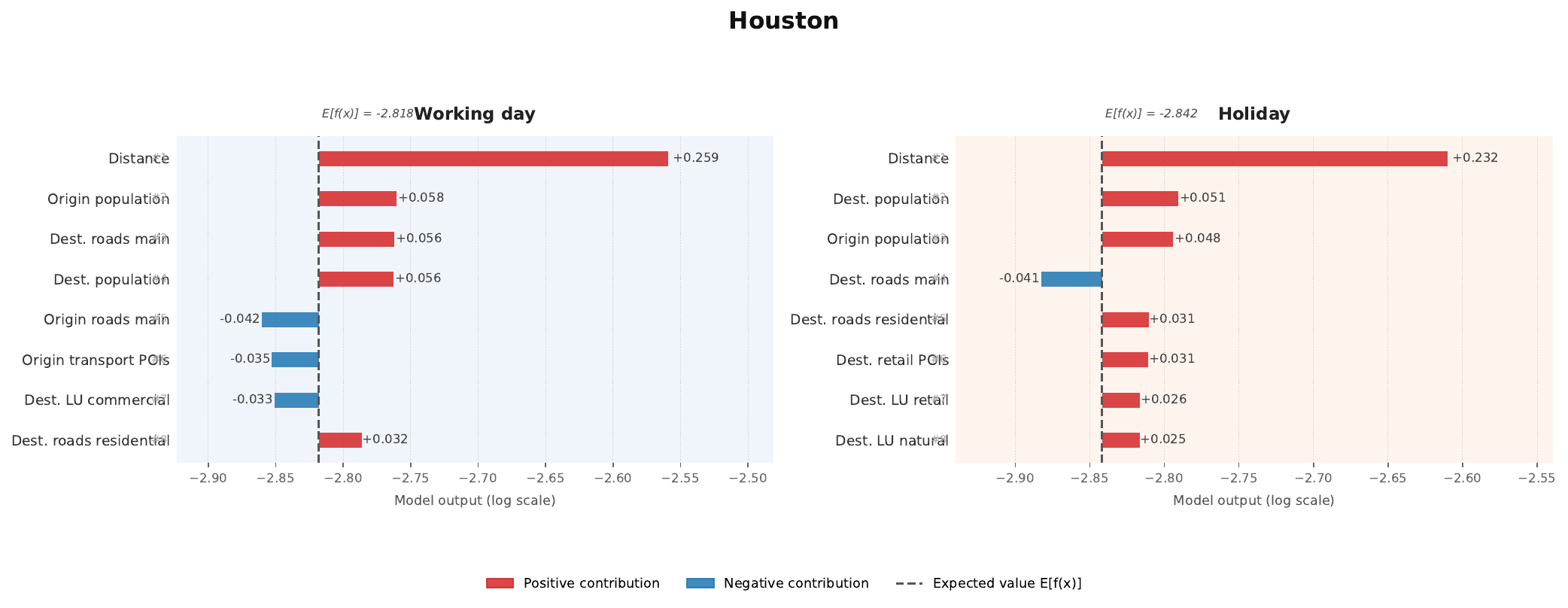}{Houston}
\shapcity{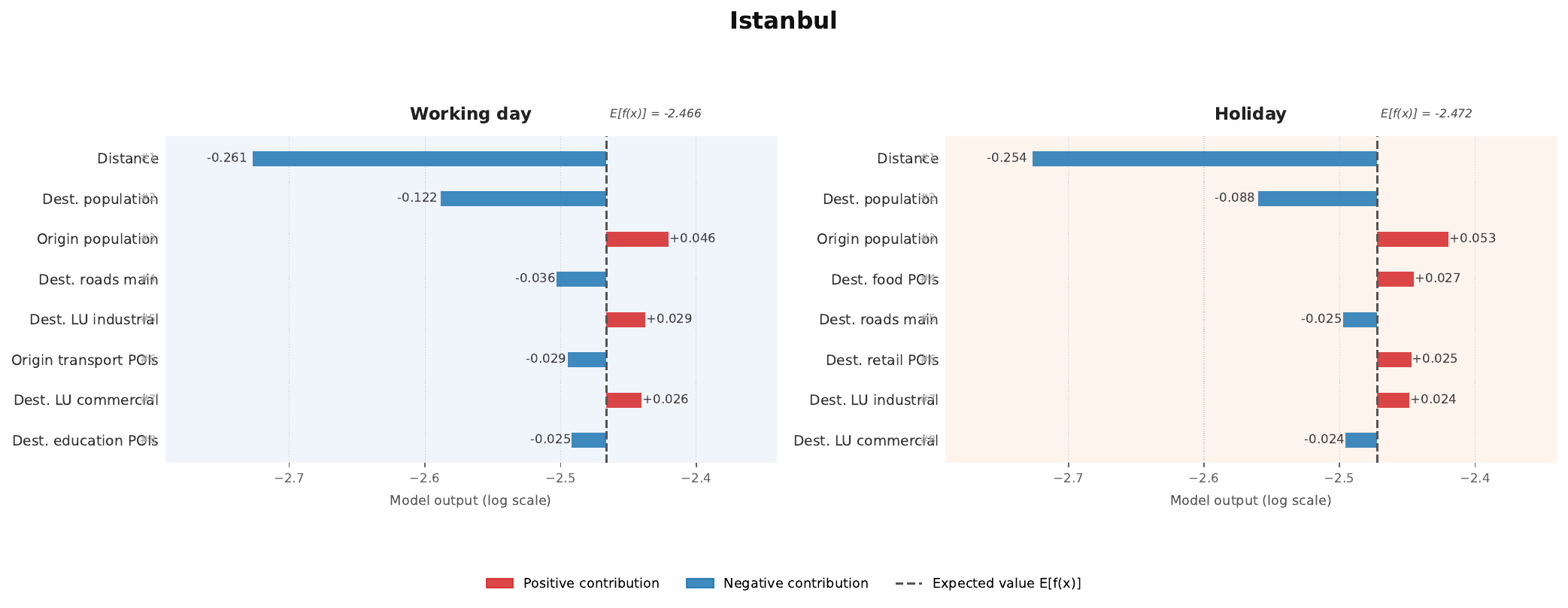}{Istanbul}
\shapcity{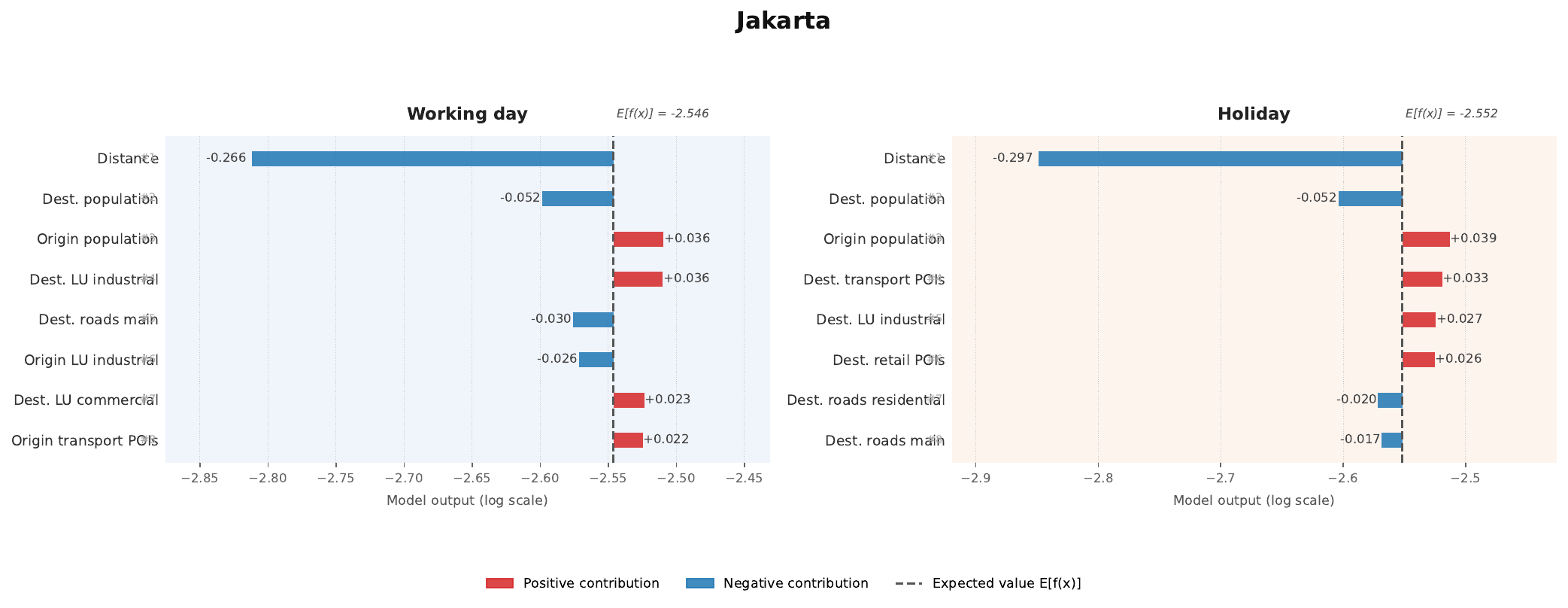}{Jakarta}
\shapcity{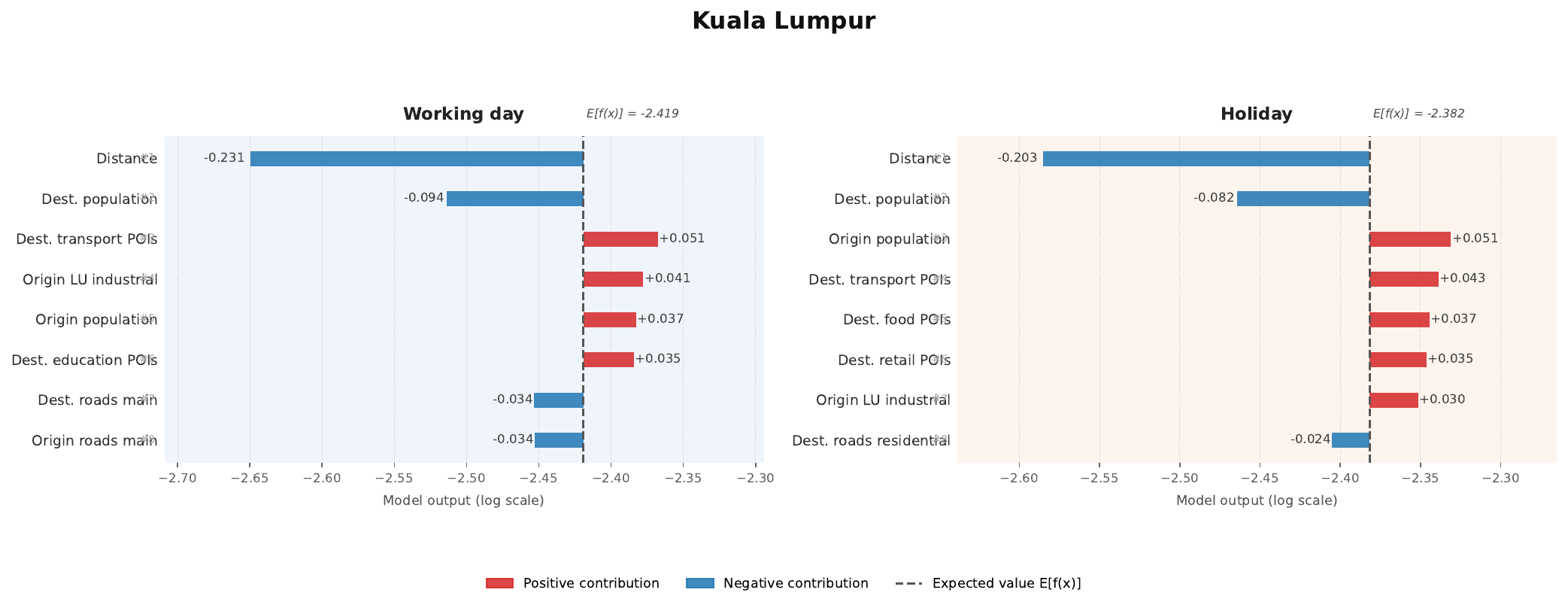}{Kuala Lumpur}
\shapcity{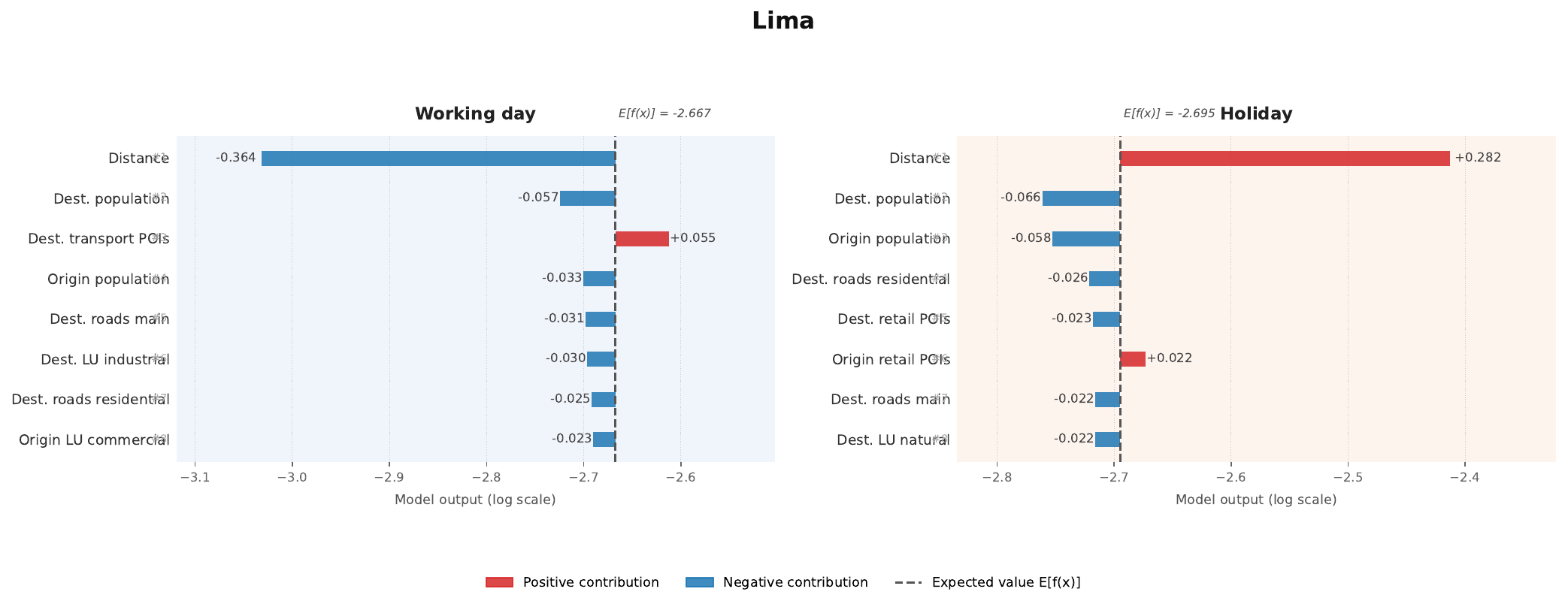}{Lima}
\shapcity{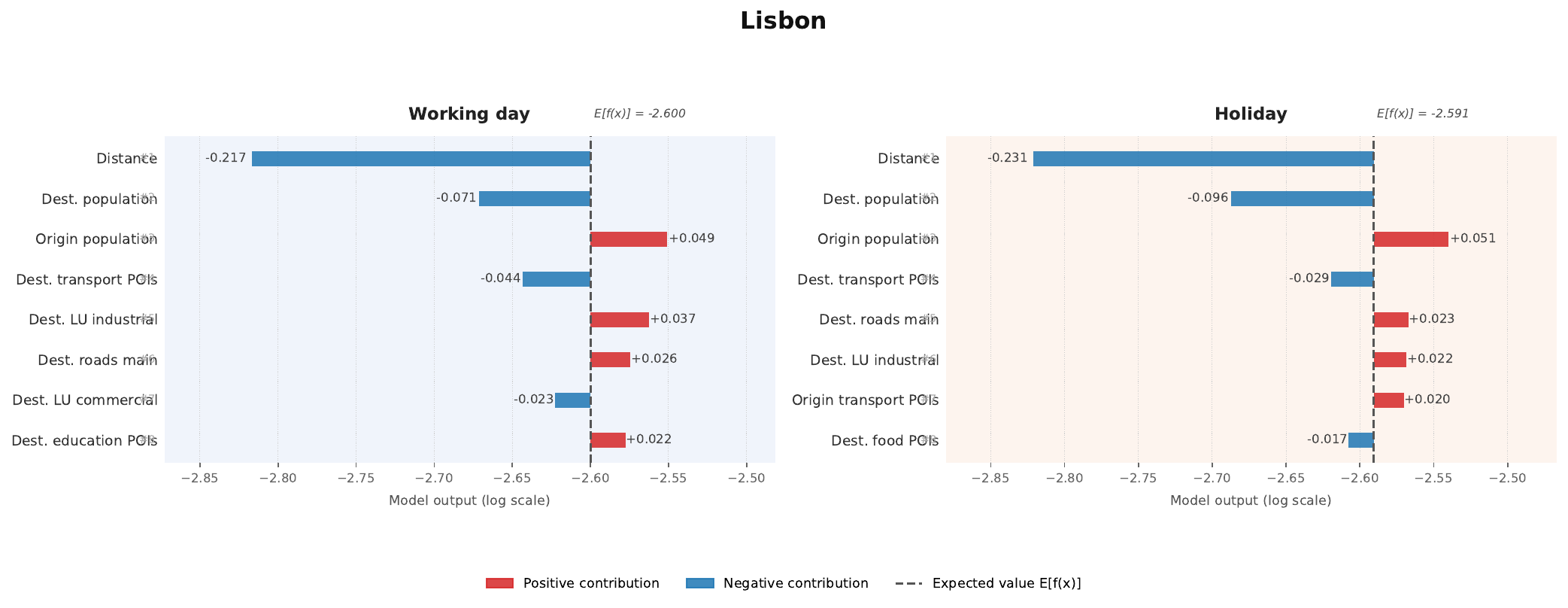}{Lisbon}
\shapcity{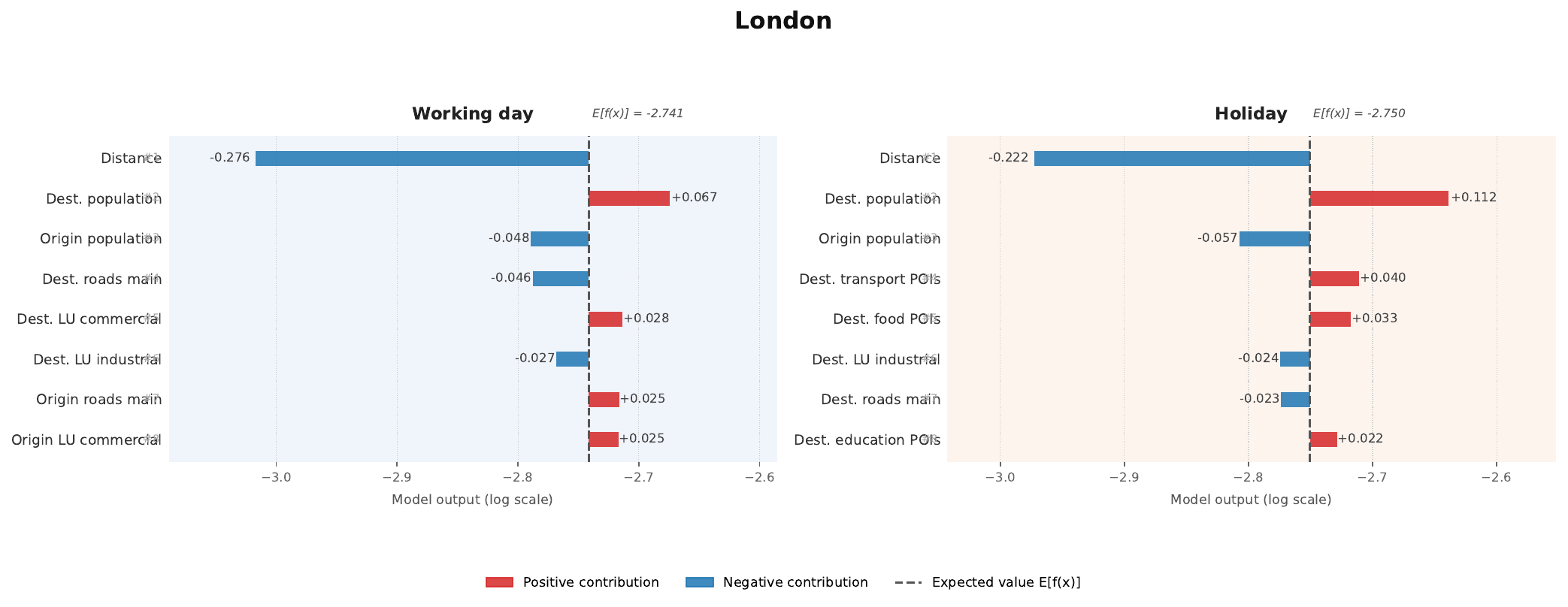}{London}
\shapcity{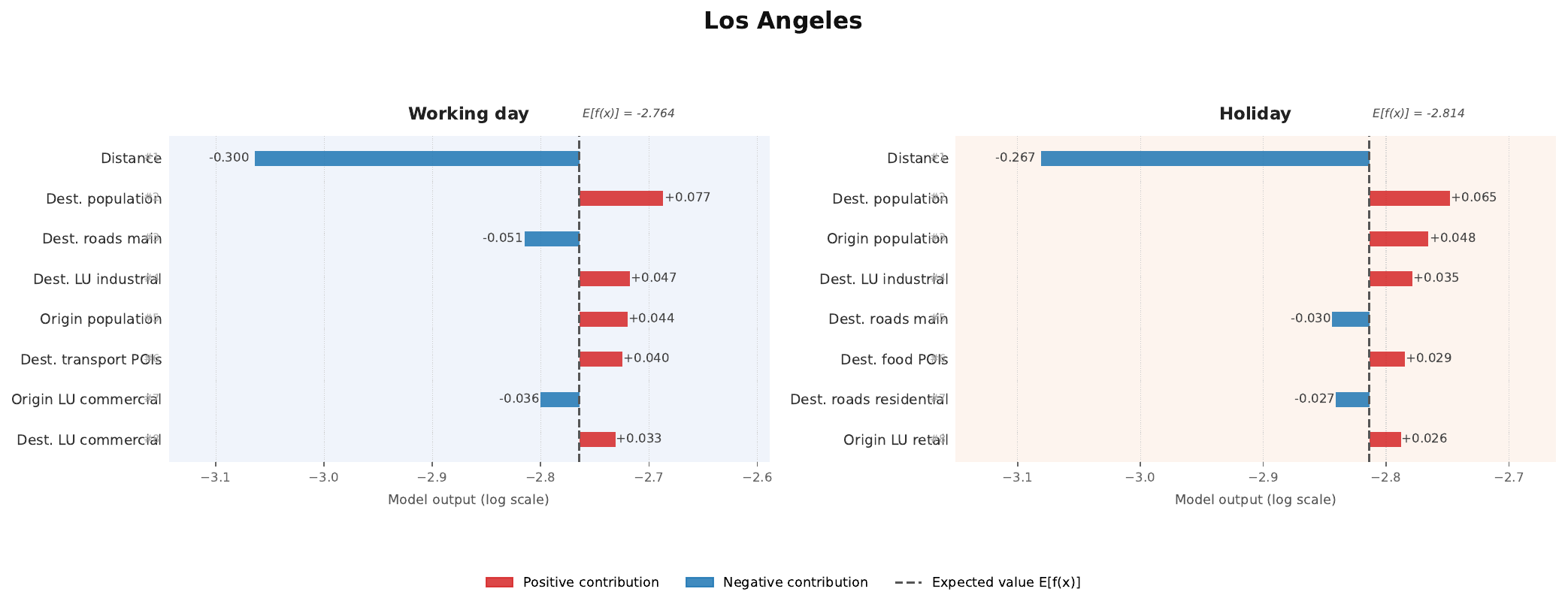}{Los Angeles}
\shapcity{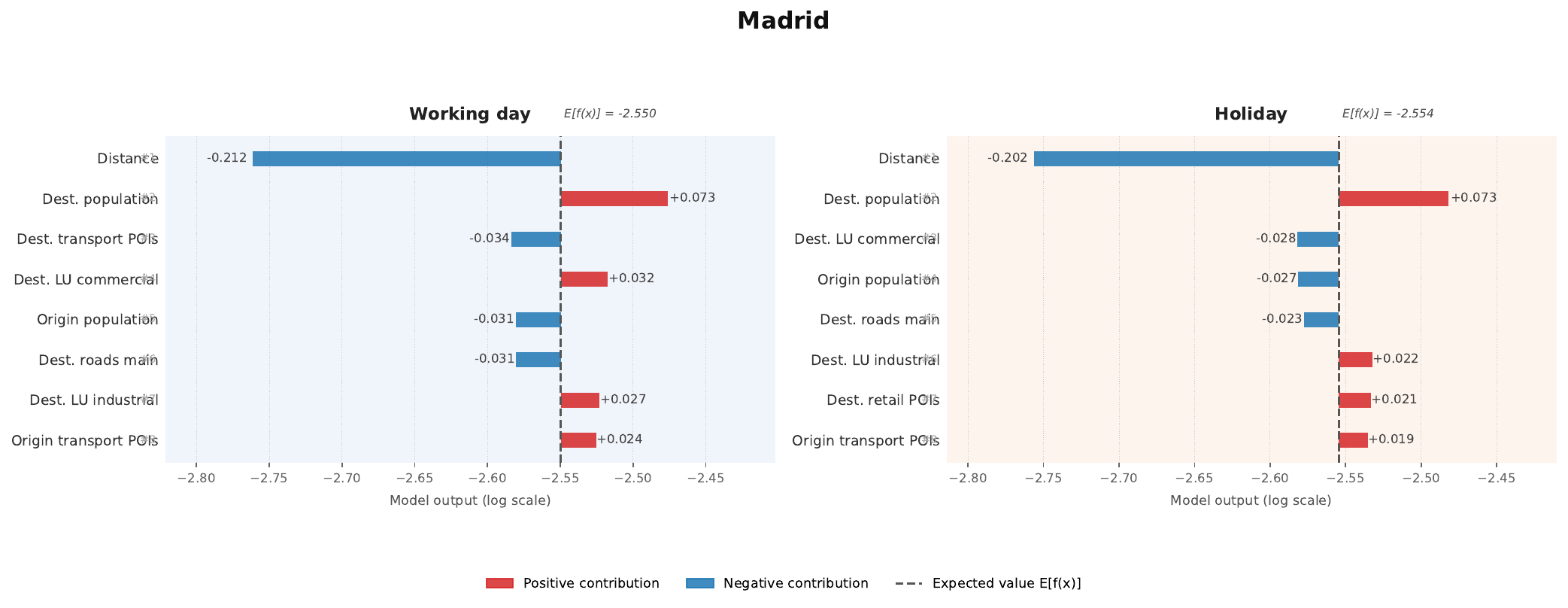}{Madrid}
\shapcity{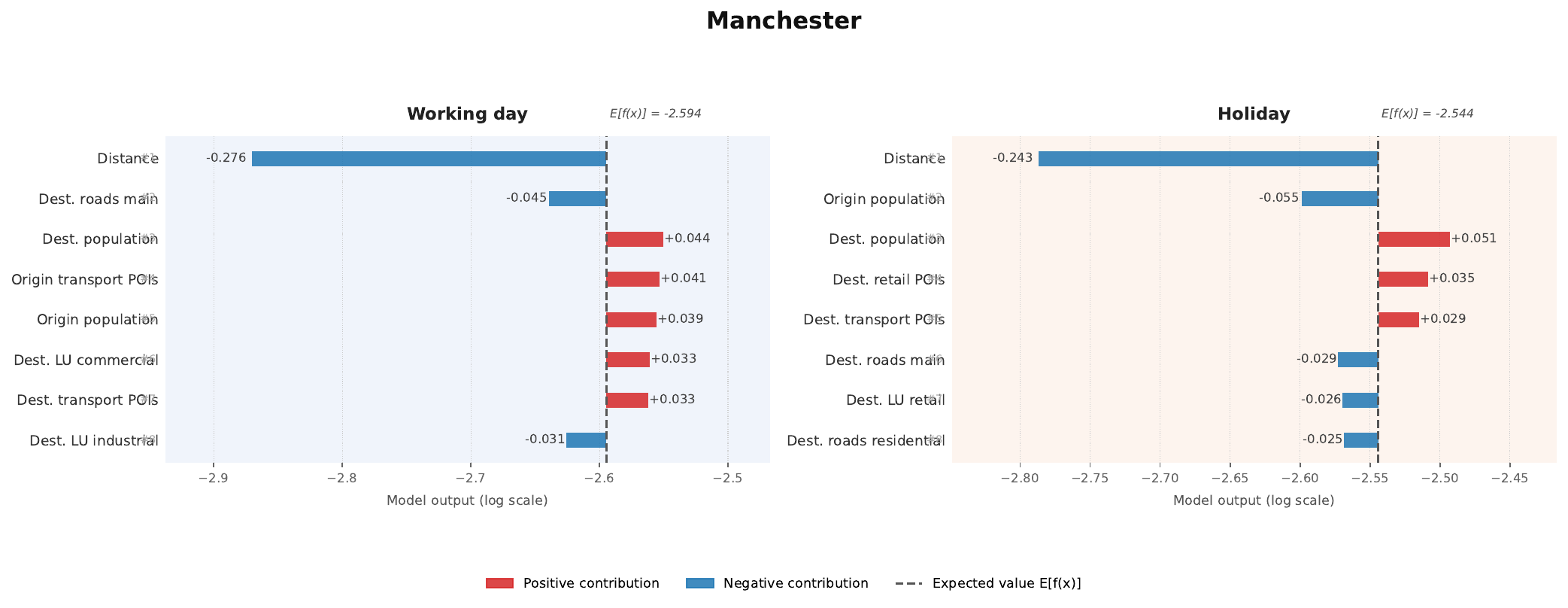}{Manchester}
\shapcity{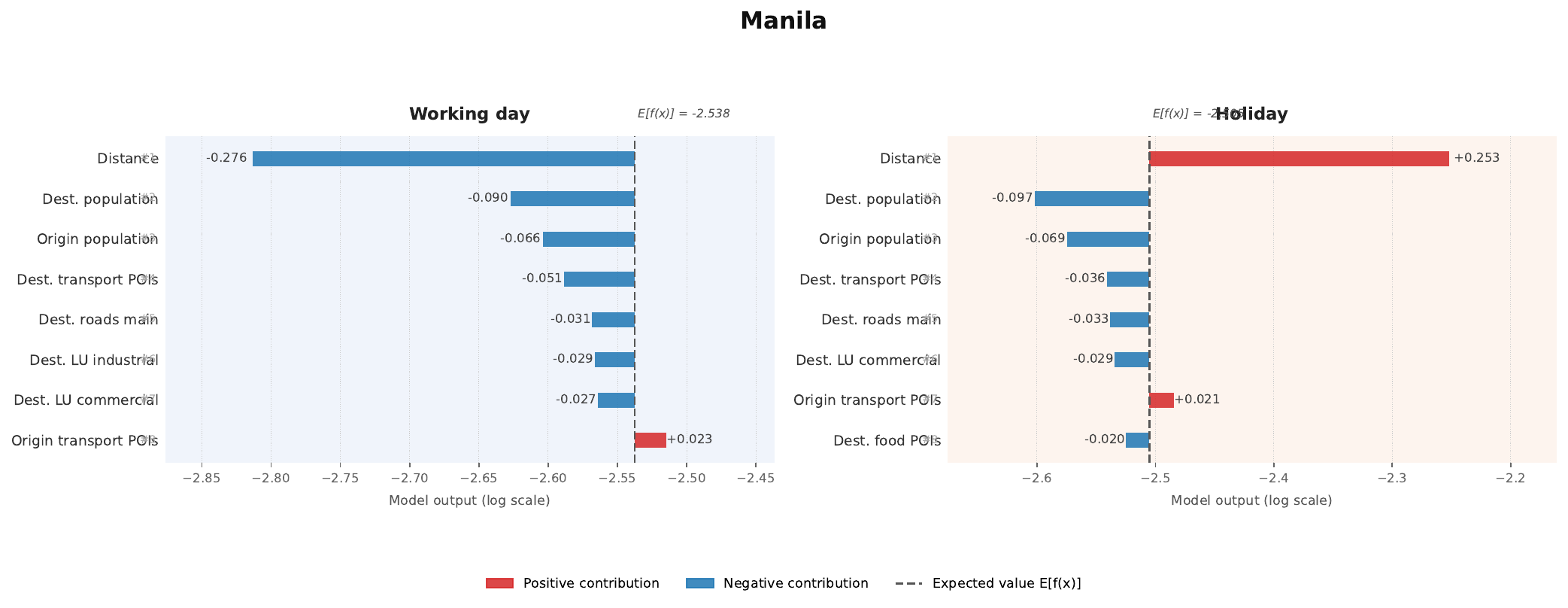}{Manila}
\shapcity{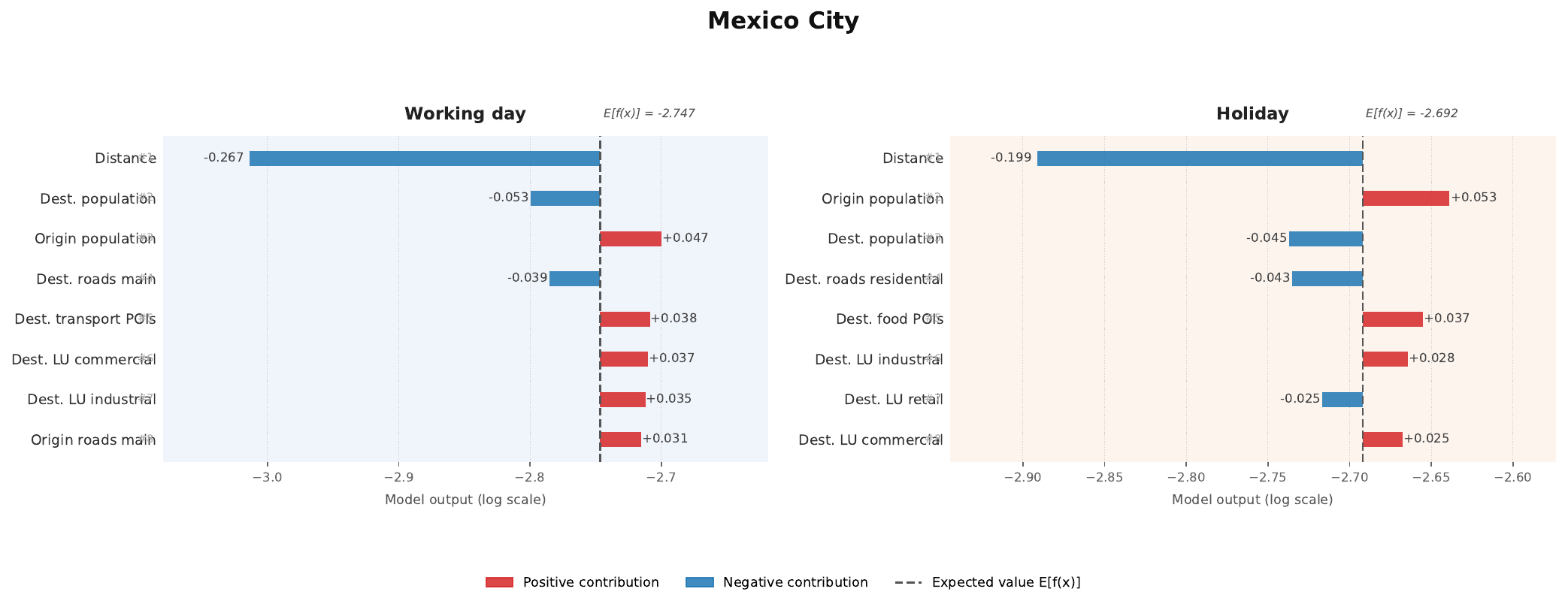}{Mexico City}
\shapcity{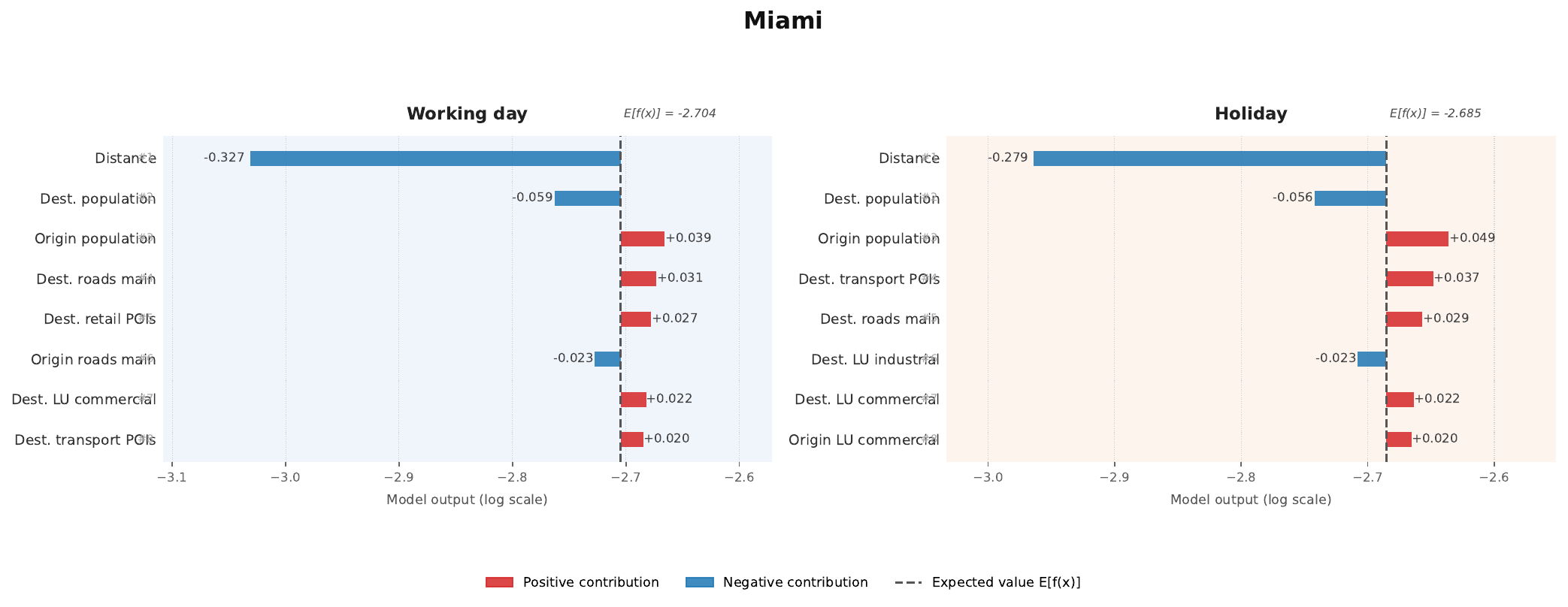}{Miami}
\shapcity{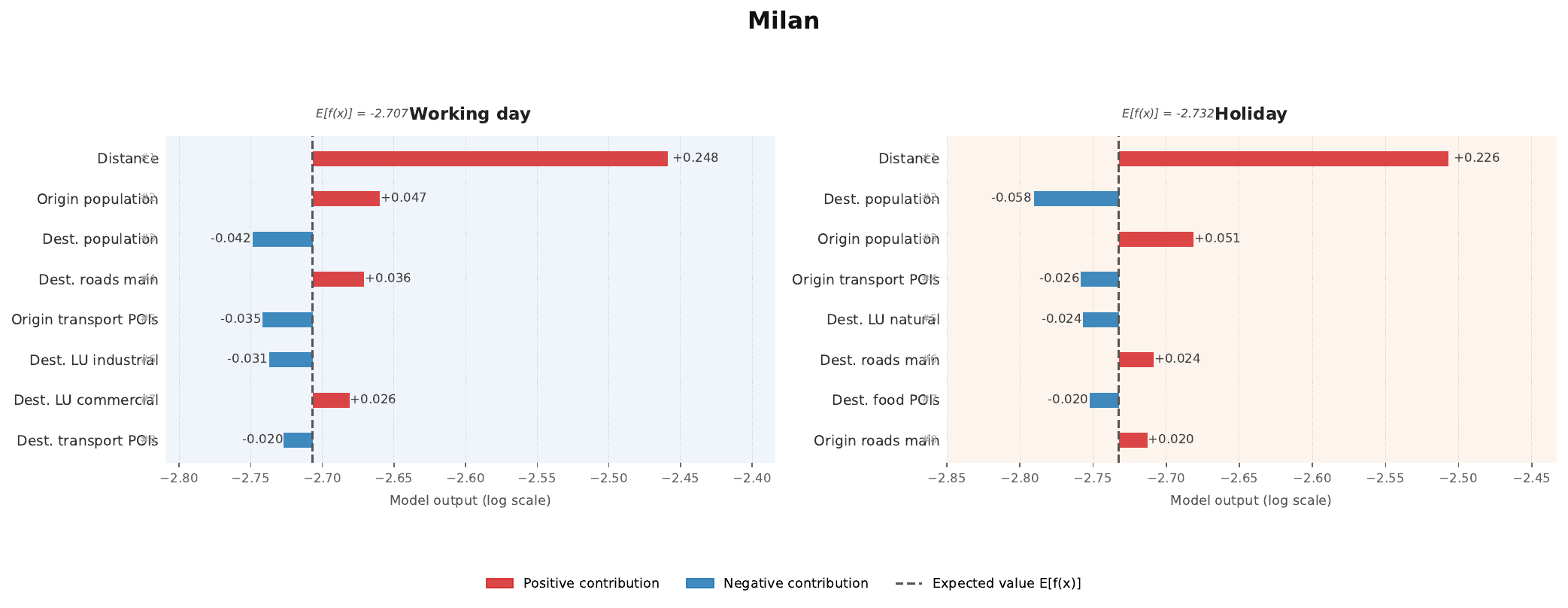}{Milan}
\shapcity{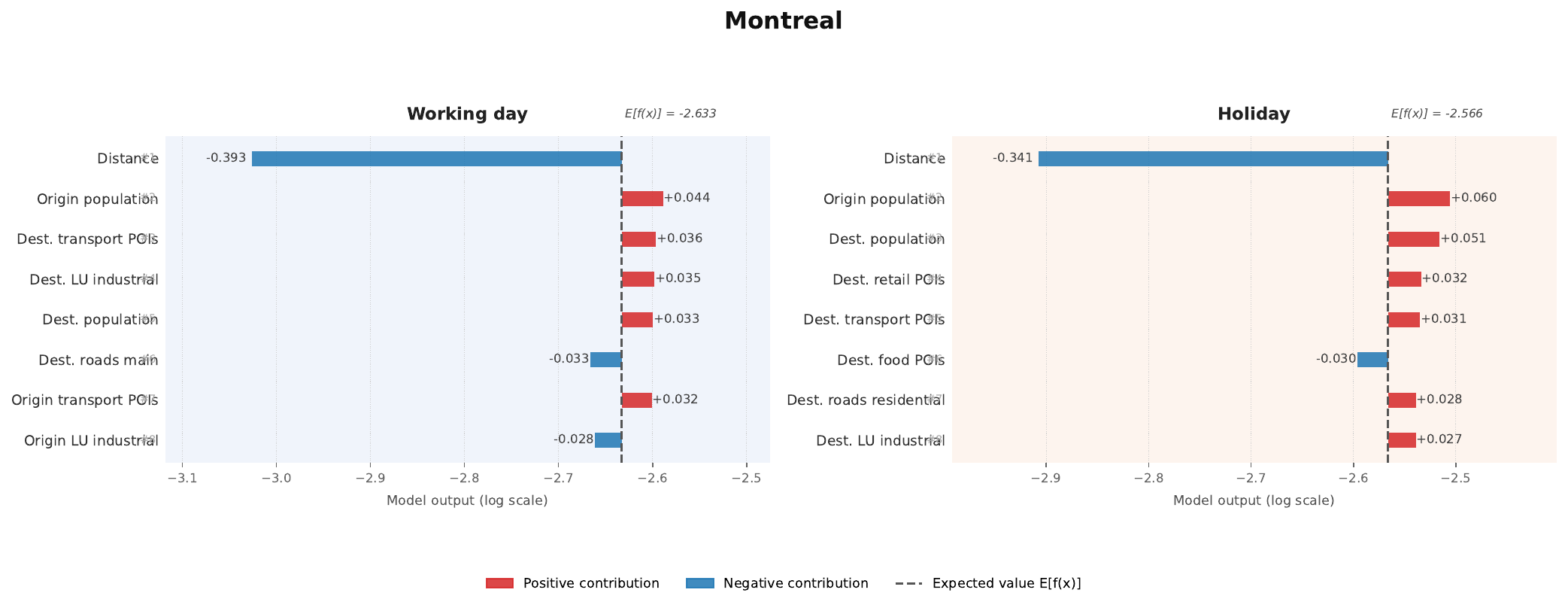}{Montreal}
\shapcity{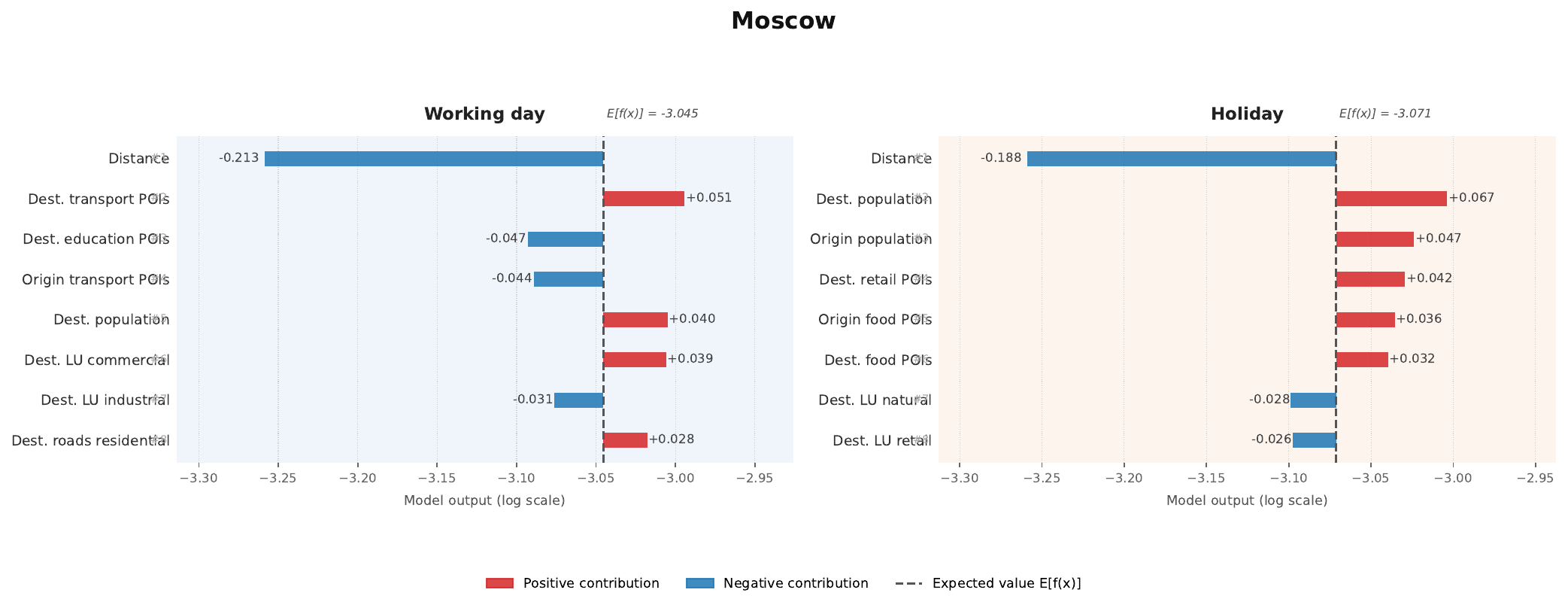}{Moscow}
\shapcity{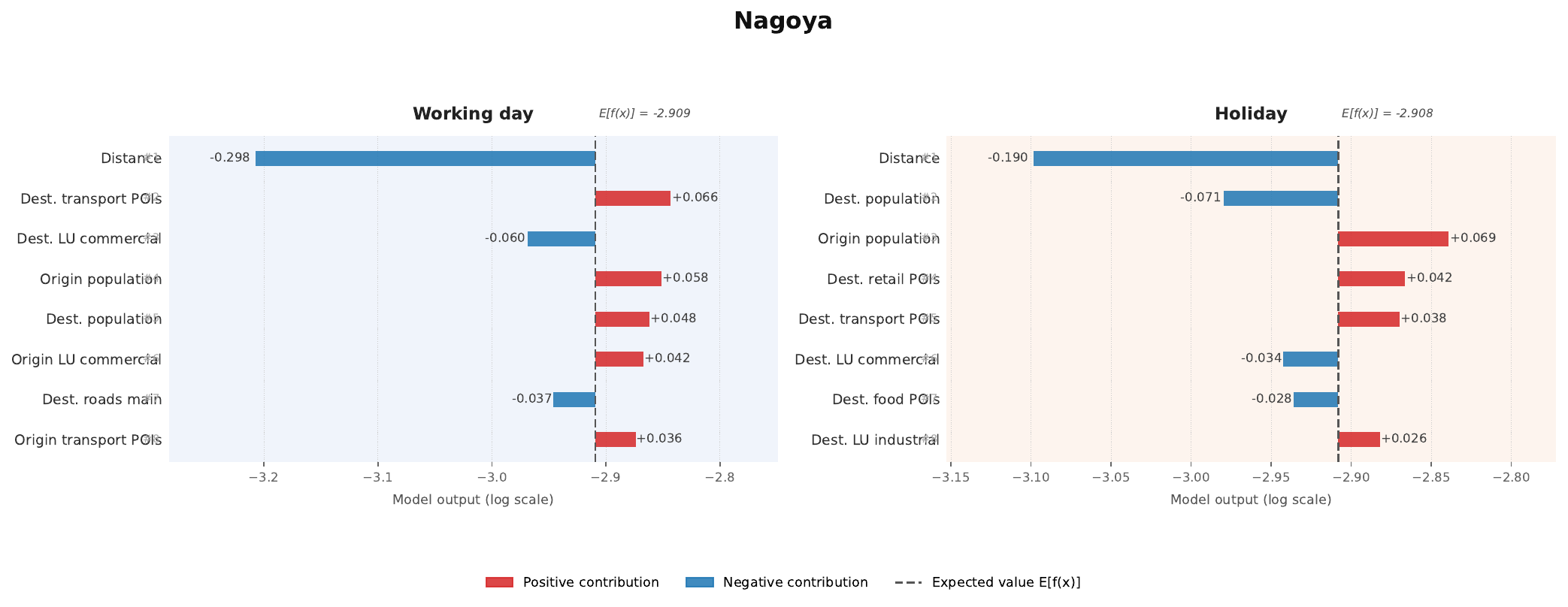}{Nagoya}
\shapcity{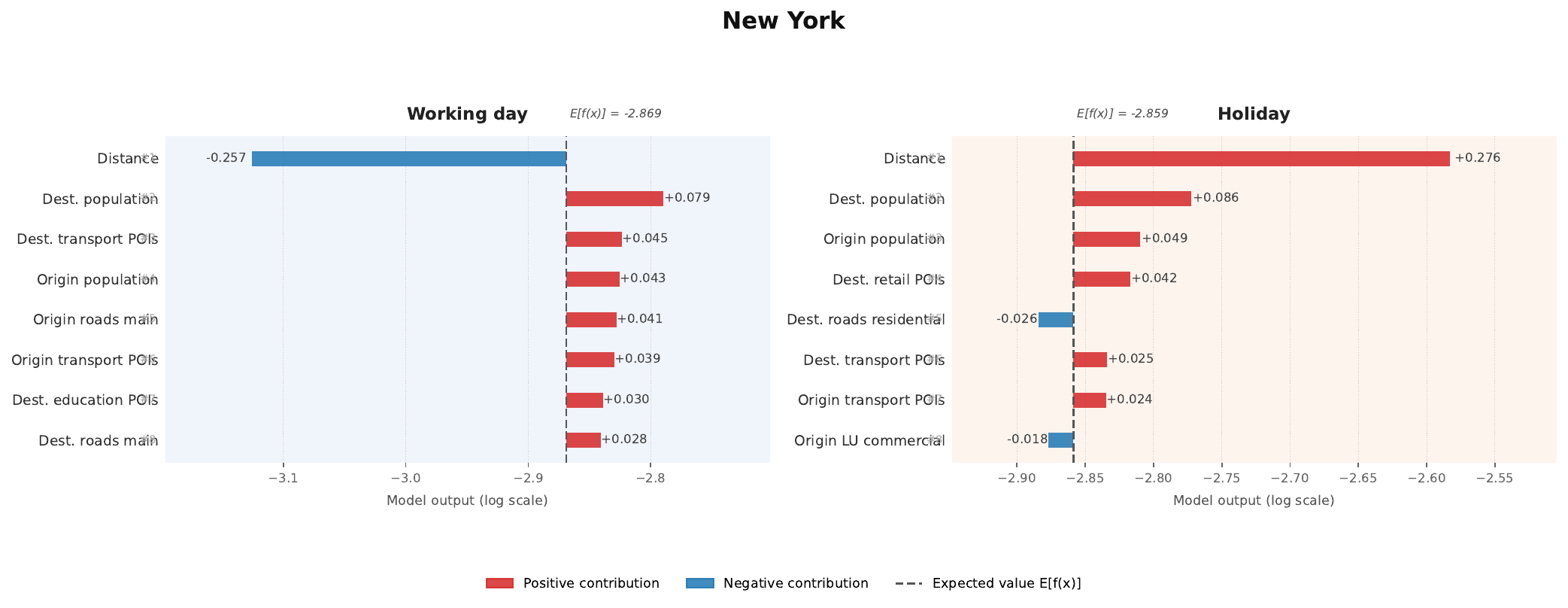}{New York}
\shapcity{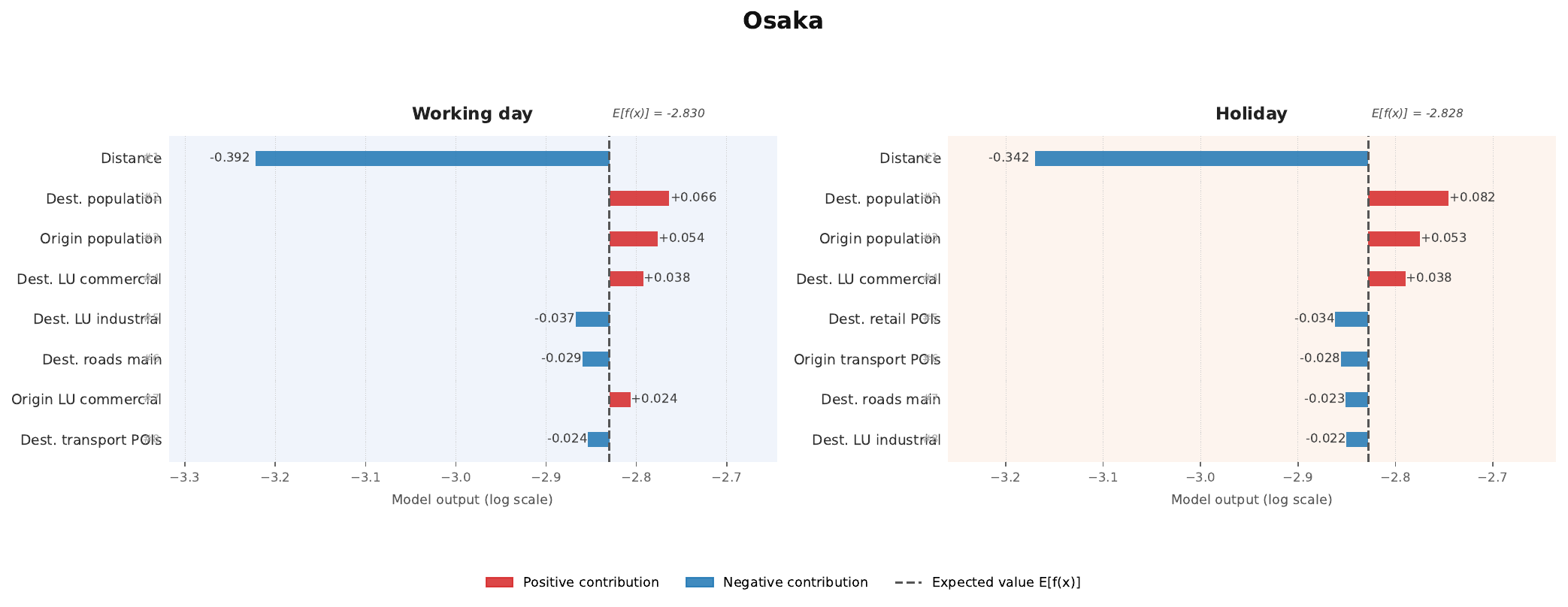}{Osaka}
\shapcity{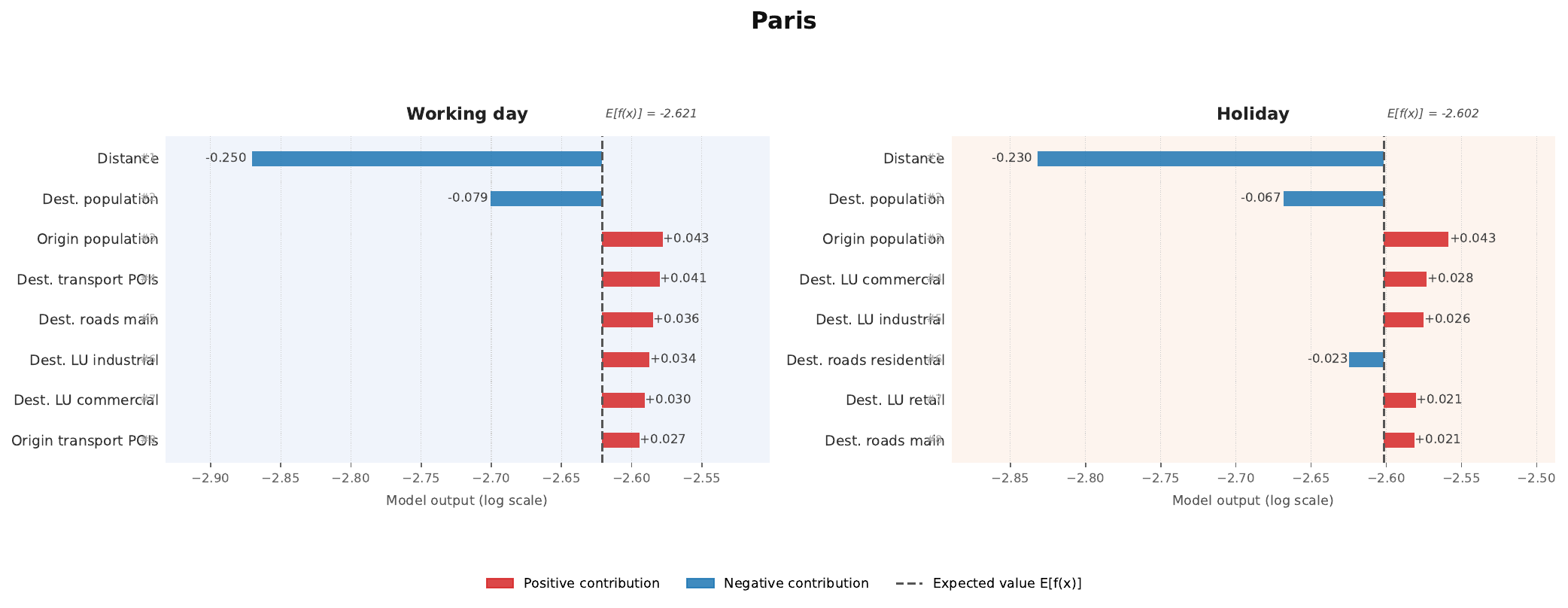}{Paris}
\shapcity{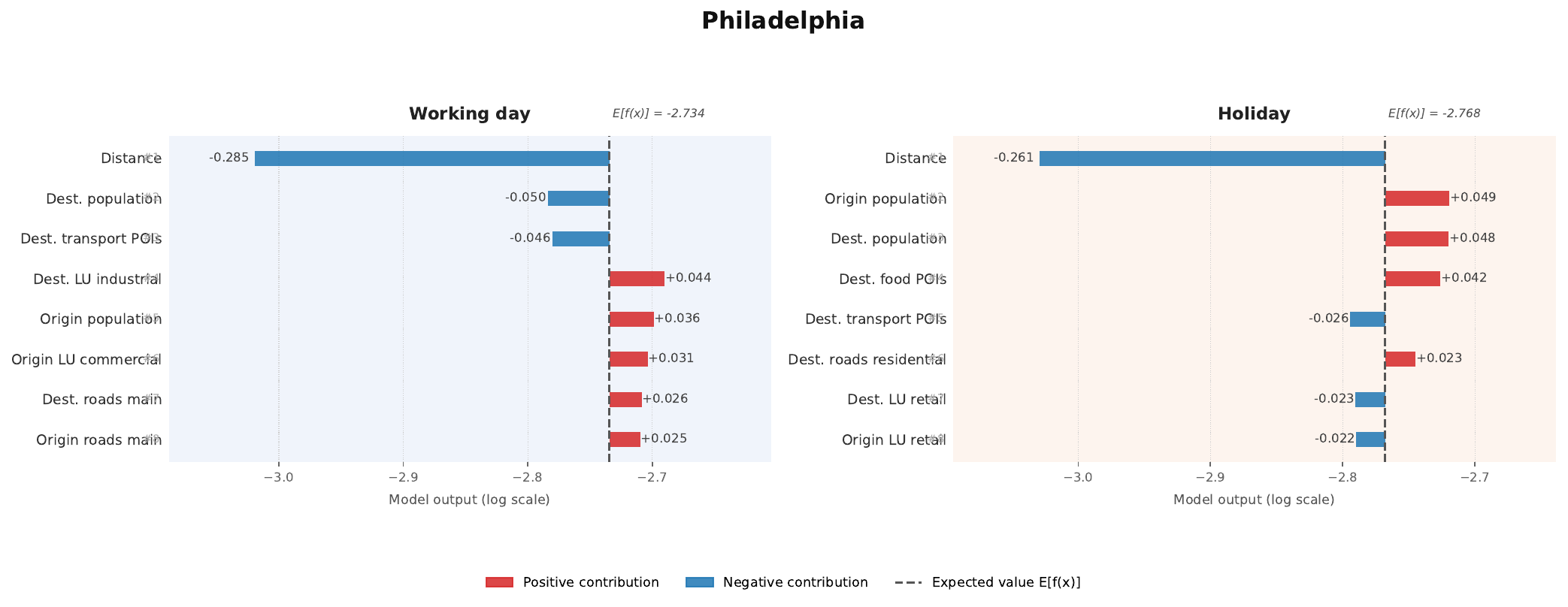}{Philadelphia}
\shapcity{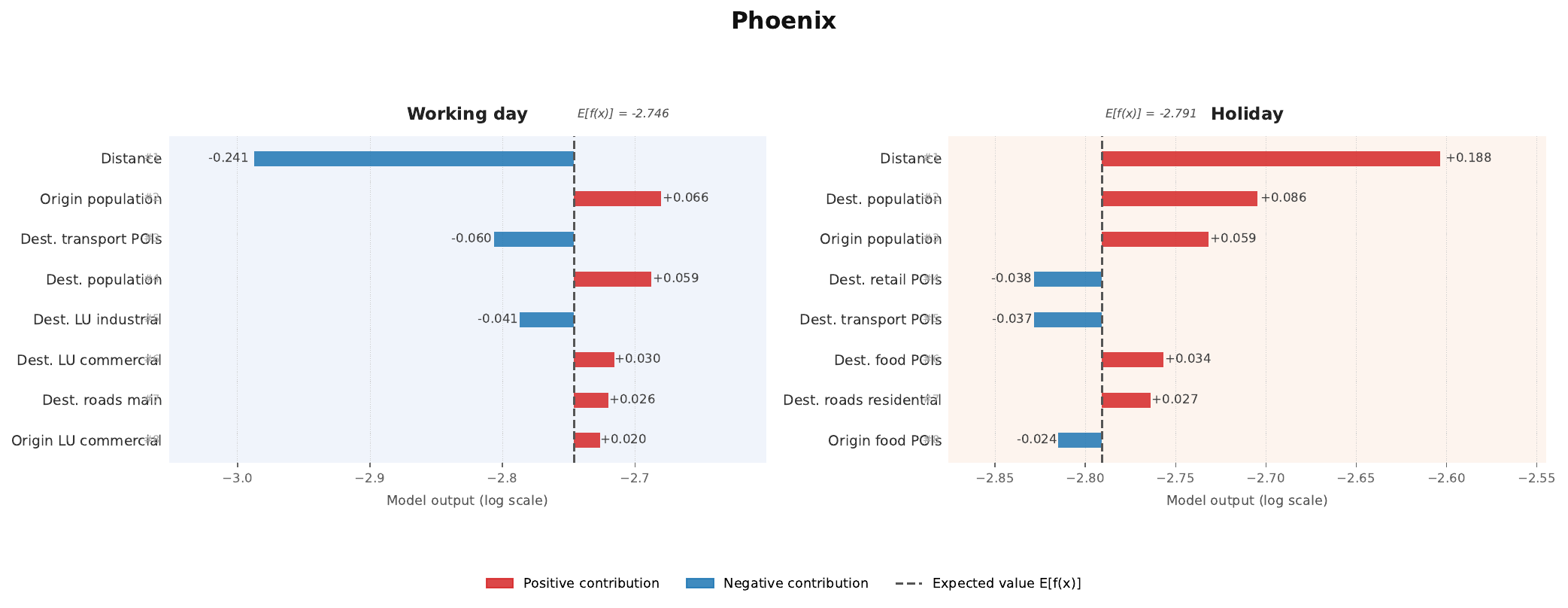}{Phoenix}
\shapcity{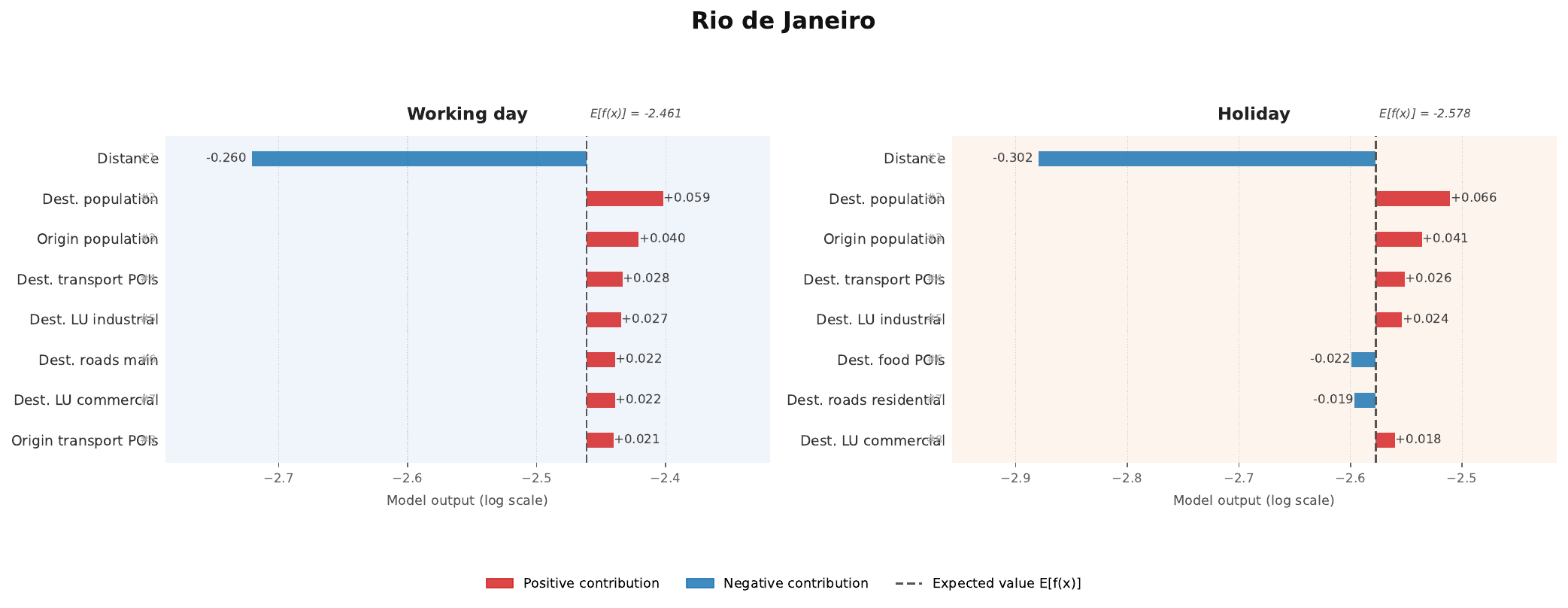}{Rio de Janeiro}
\shapcity{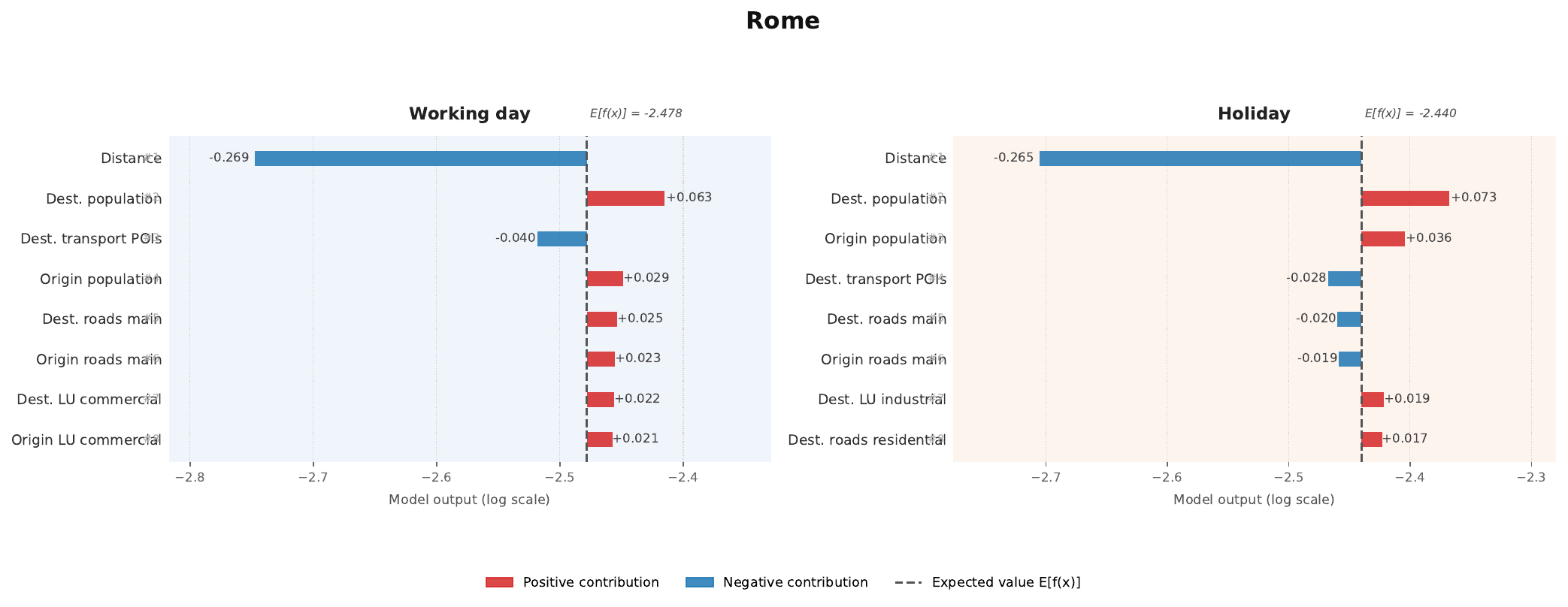}{Rome}
\shapcity{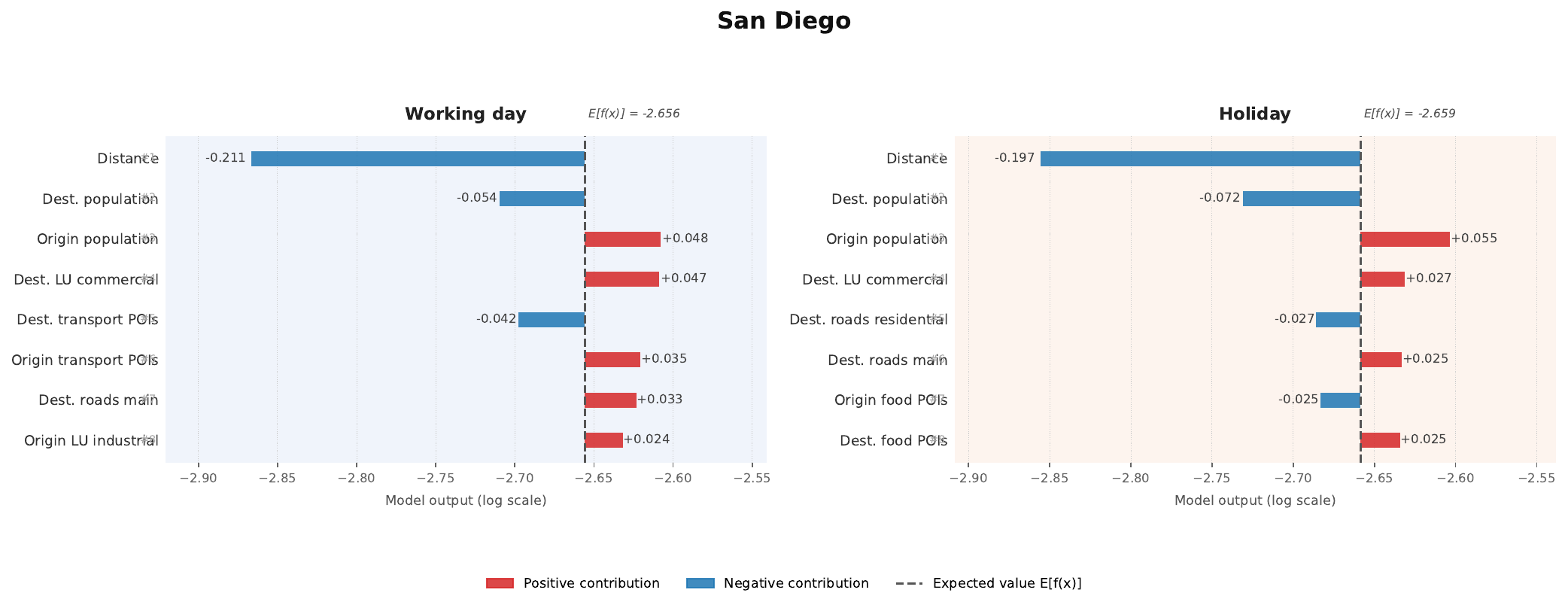}{San Diego}
\shapcity{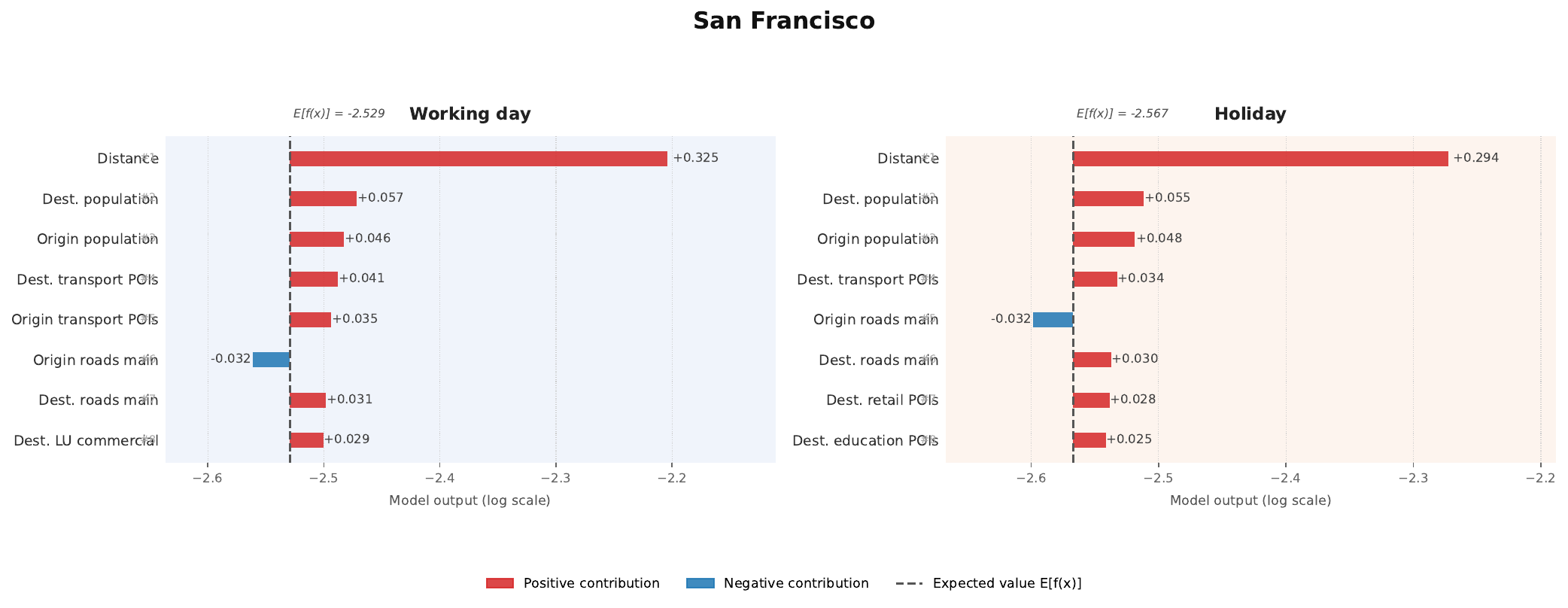}{San Francisco}
\shapcity{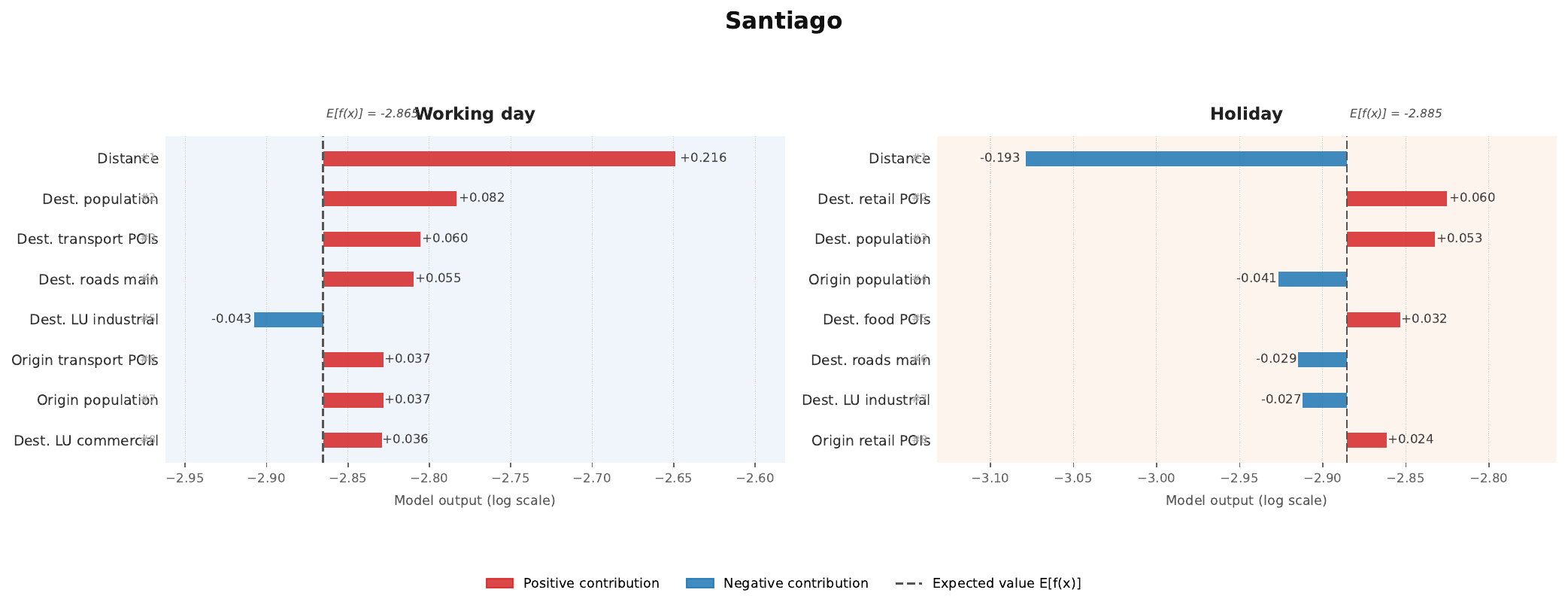}{Santiago}
\shapcity{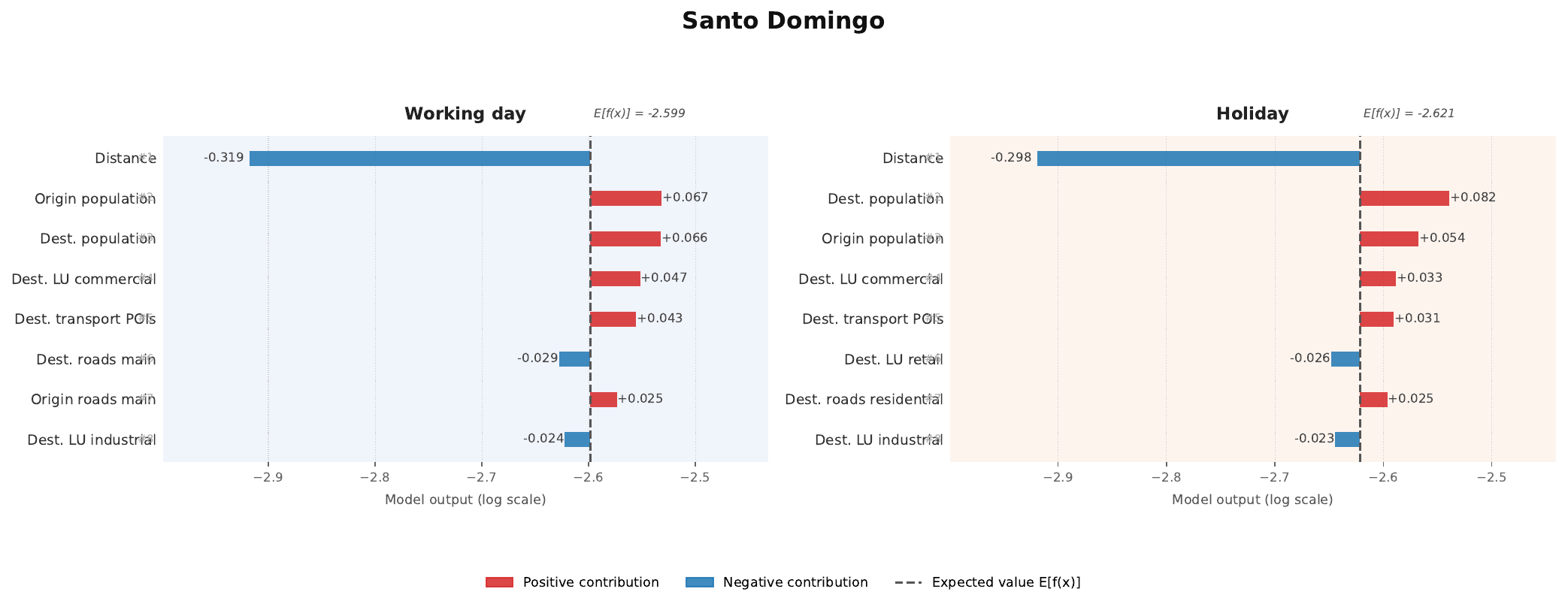}{Santo Domingo}
\shapcity{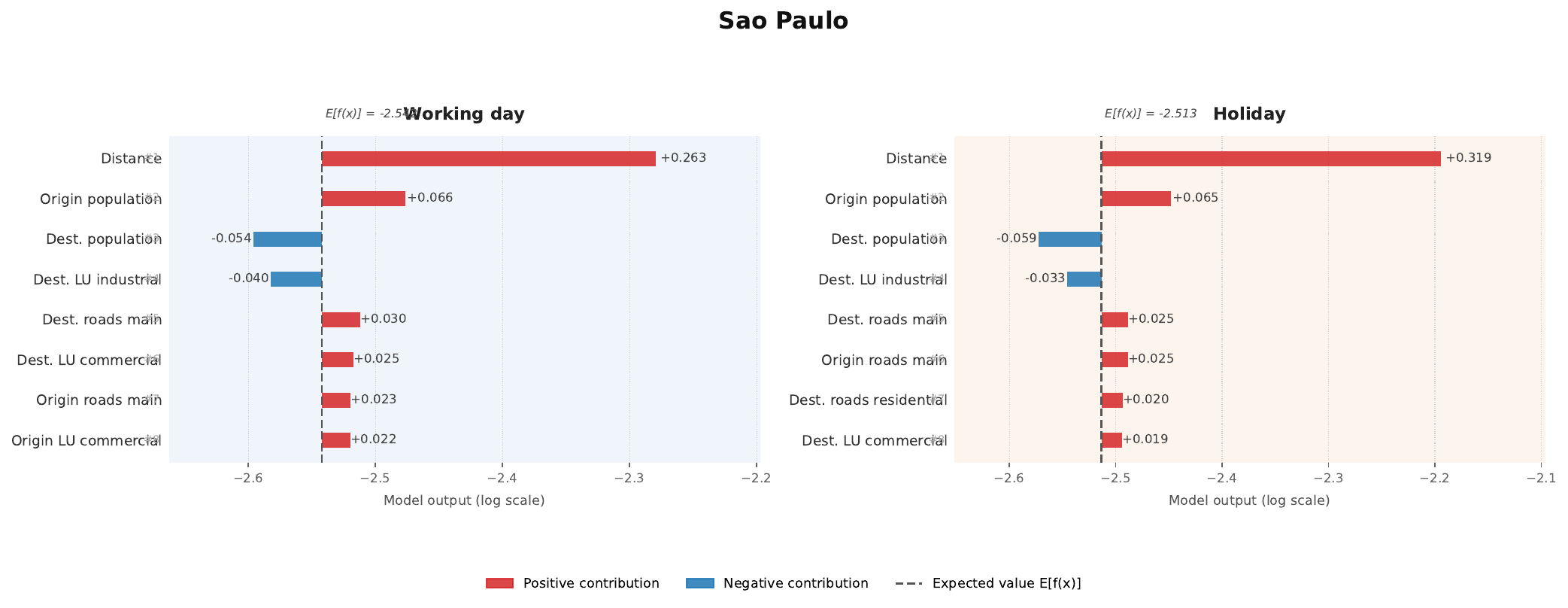}{Sao Paulo}
\shapcity{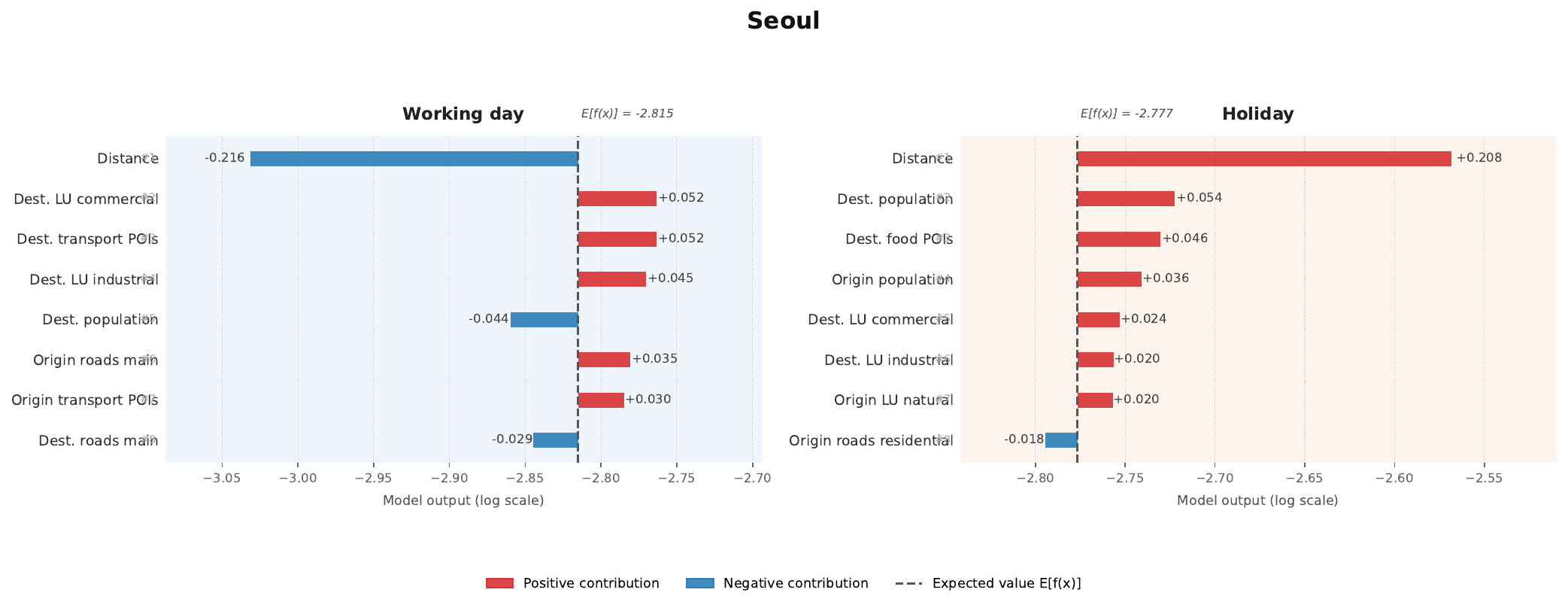}{Seoul}
\shapcity{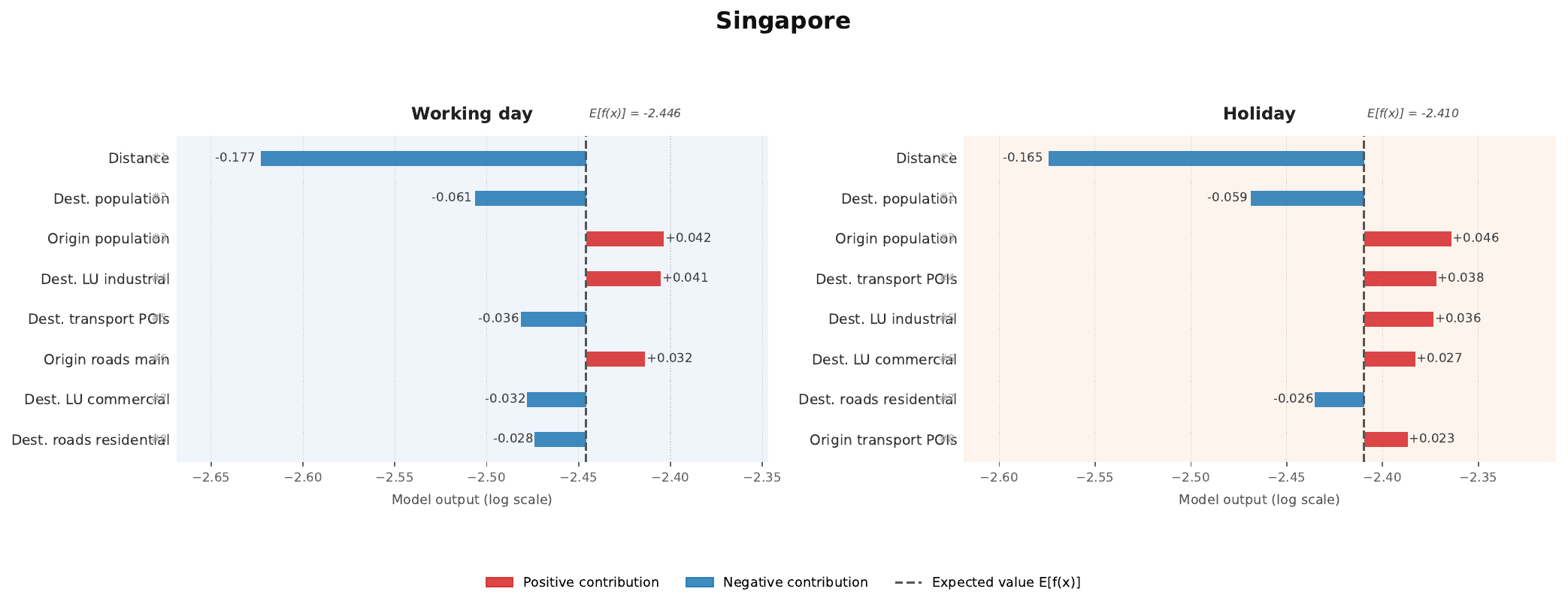}{Singapore}
\shapcity{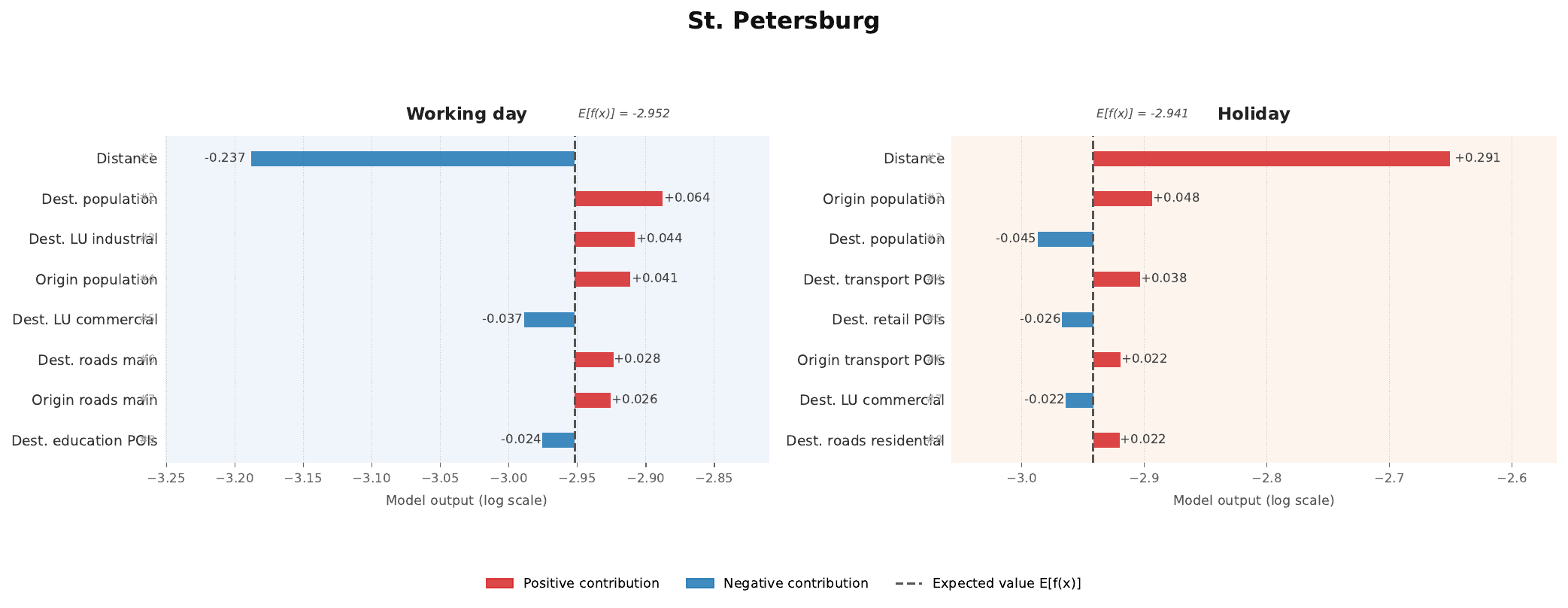}{St.~Petersburg}
\shapcity{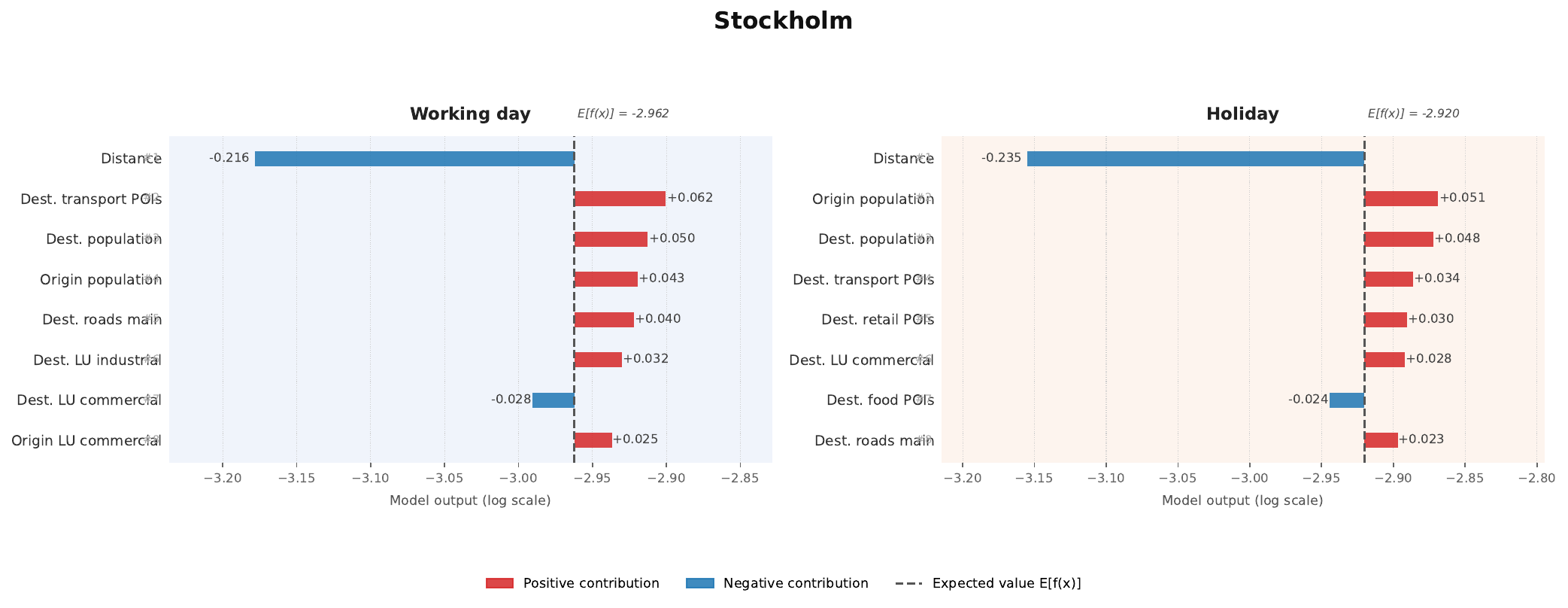}{Stockholm}
\shapcity{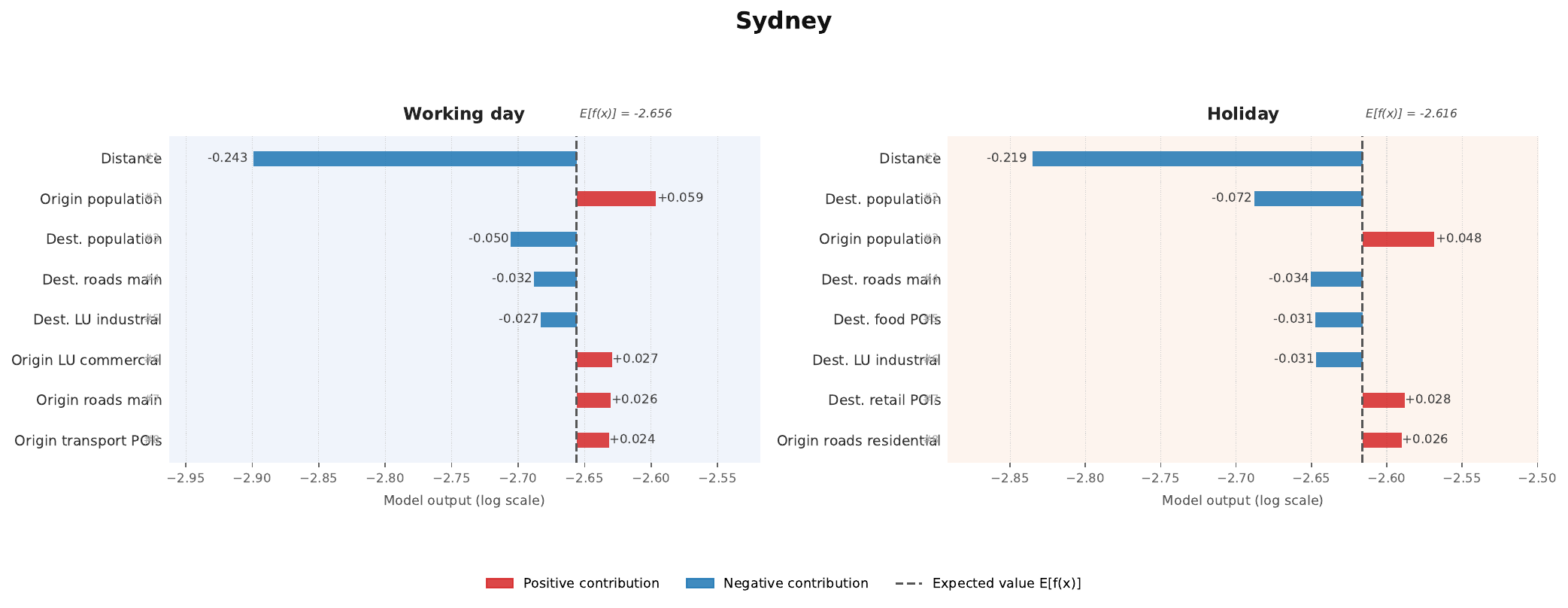}{Sydney}
\shapcity{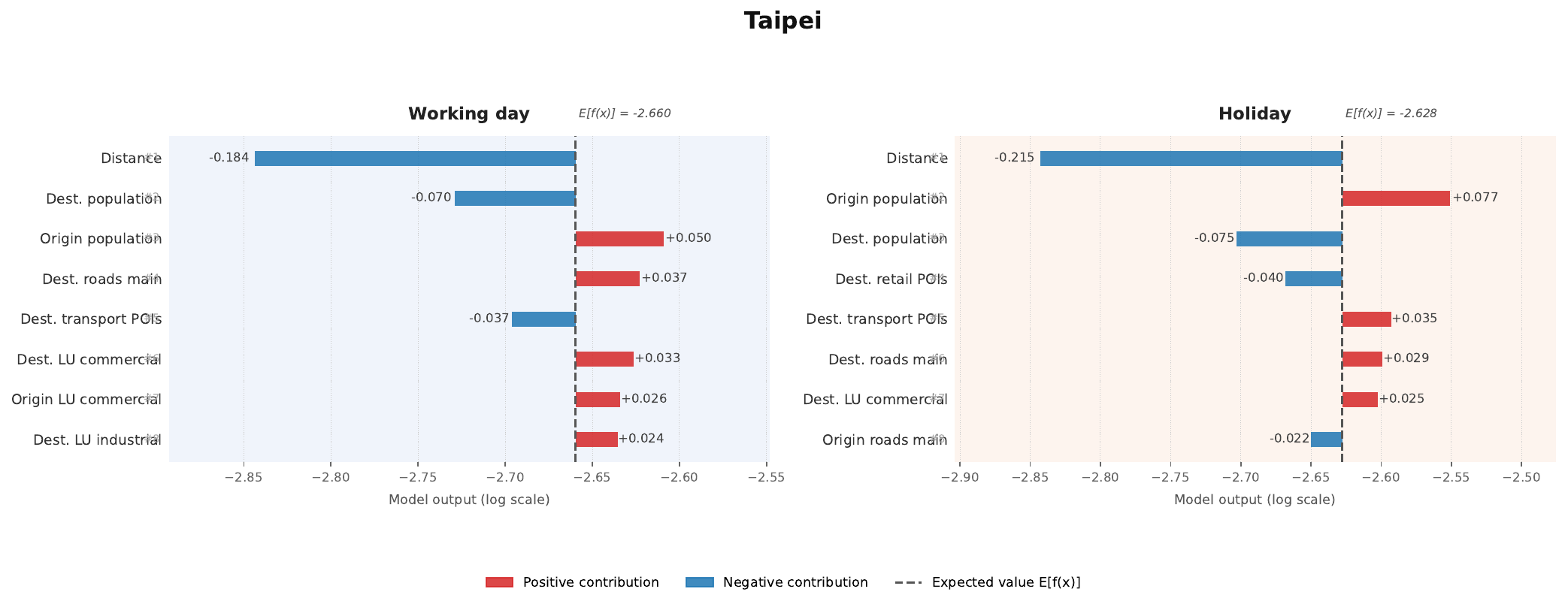}{Taipei}
\shapcity{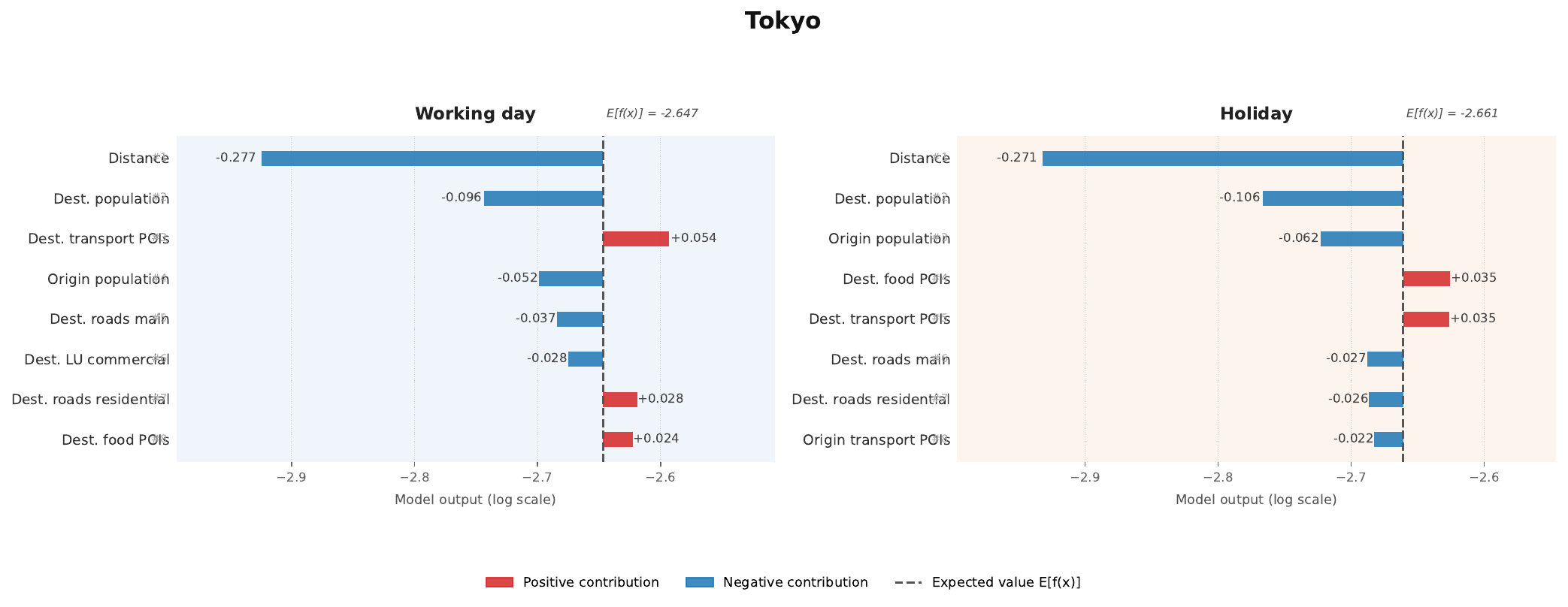}{Tokyo}
\shapcity{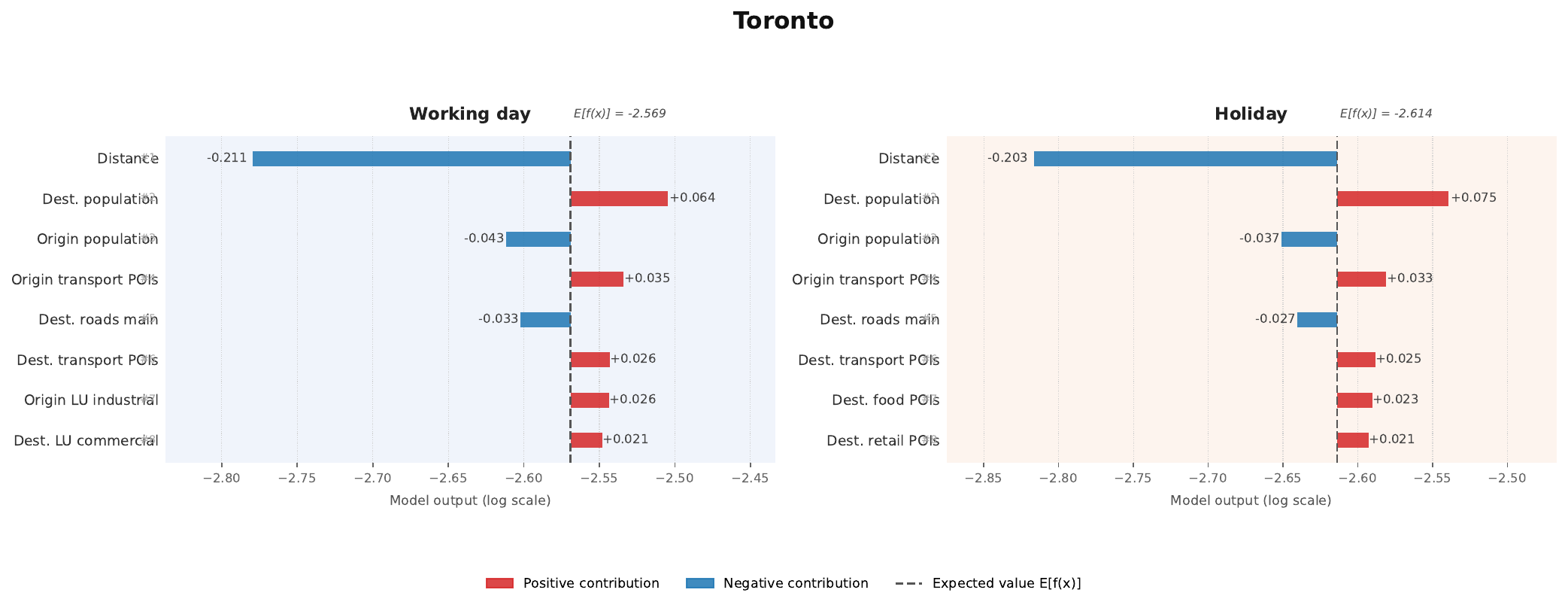}{Toronto}
\shapcity{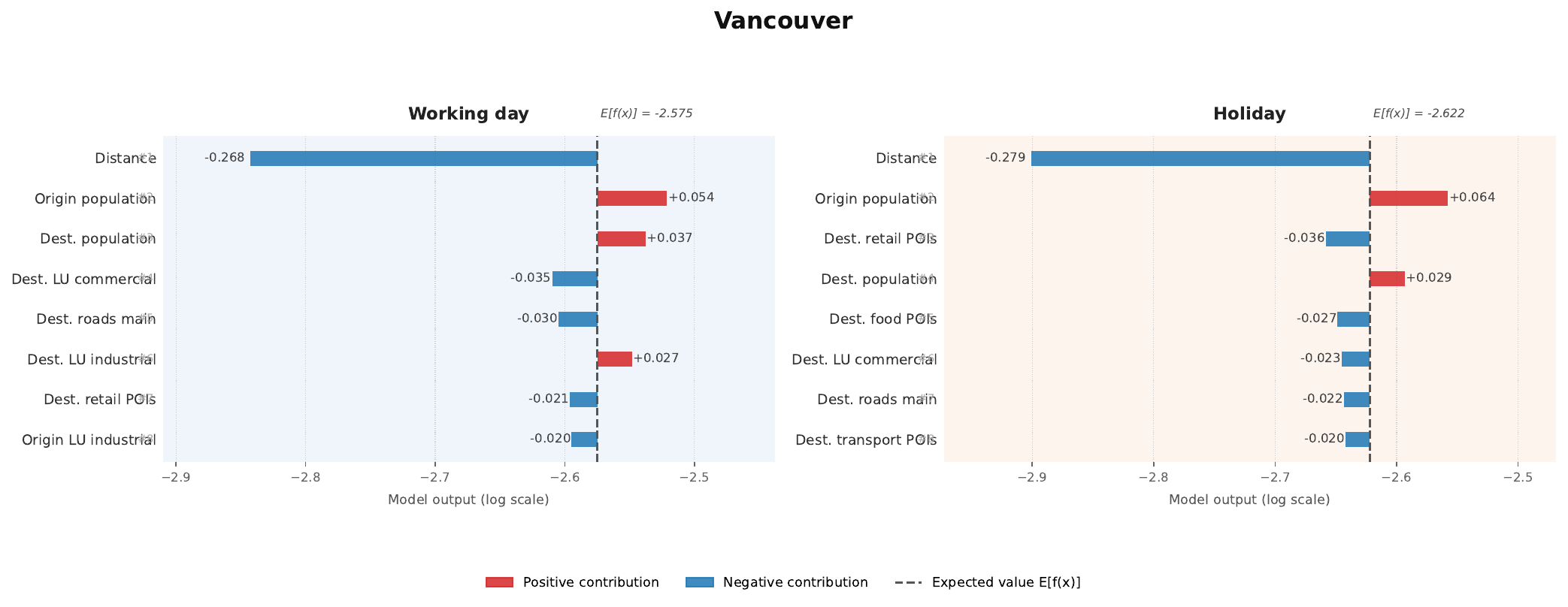}{Vancouver}
\shapcity{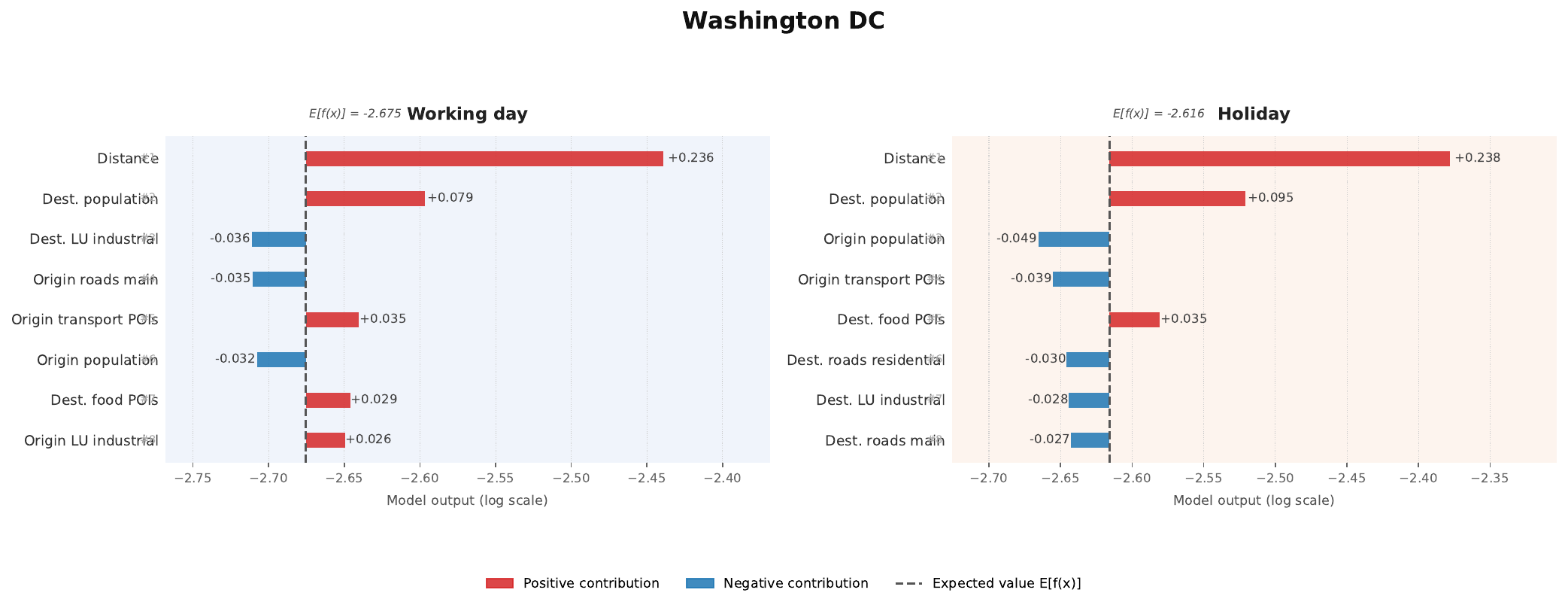}{Washington DC}

\FloatBarrier

\section{Robustness to city-clustered standard errors}

Each city enters the regression twice, once with its origin-side and once with its destination-side SHAP shifts. Both observations share the same CPC. To account for this, we re-estimated the model of Table 1 with standard errors clustered by city (56 clusters) in Table~\ref{tab:model_summary_cluster}). The point estimates are unchanged, and so are the qualitative conclusions. Population ($p = 0.014$), trip distance ($p = 0.011$) and retail POIs ($p = 0.006$) remain significantly associated with lower CPC at the 5\% level. Natural land use ($p = 0.062$) and health POIs ($p = 0.065$) are significant at the 10\% level. Europe remains the only region that differs significantly from Asia ($p = 0.003$). The direction effect is estimated more precisely ($p < 0.001$), consistent with clustering treating each city as a matched origin–destination pair. Overall, the clustered standard errors are similar to or slightly smaller than the HC3 ones. We report the more conservative HC3 estimates in the main text.

\begin{table}[htbp!]
\centering
\small
\begin{tabular}{
    l
    S[table-format=-1.4]
    S[table-format=1.3]
    S[table-format=-1.3]
    S[table-format=<1.3]
}
\toprule
\textbf{Predictor} & {\textbf{Coef.}} & {\textbf{SE}} 
& {$\boldsymbol{z}$} & {$\boldsymbol{p}$} \\
\midrule
Intercept                     &  0.4350 & 0.050 &  8.753 & <0.001 \\
Direction (origin)            & -0.0261 & 0.007 & -3.886 & <0.001 \\
\midrule
\multicolumn{5}{l}{\textit{Region (ref.\ Asia)}} \\
\quad Europe                  & -0.0427 & 0.015 & -2.937 & 0.003 \\
\quad Latin America \& Caribbean
                              &  0.0136 & 0.015 &  0.878 & 0.380 \\
\quad Northern America        & -0.0213 & 0.012 & -1.717 & 0.086 \\
\midrule
\multicolumn{5}{l}{\textit{SHAP shifts}} \\
\quad Population              & -0.0074 & 0.003 & -2.467 & 0.014 \\
\quad Residential land use    &  0.0004 & 0.003 &  0.164 & 0.870 \\
\quad Natural land use        & -0.0095 & 0.005 & -1.865 & 0.062 \\
\quad Food \& beverage POIs   & -0.0065 & 0.005 & -1.259 & 0.208 \\
\quad Retail land use         & -0.0036 & 0.005 & -0.738 & 0.461 \\
\quad Commercial land use     & -0.0050 & 0.004 & -1.360 & 0.174 \\
\quad Retail POIs             & -0.0101 & 0.004 & -2.752 & 0.006 \\
\quad Distance                & -0.0088 & 0.003 & -2.546 & 0.011 \\
\quad Main roads              & -0.0056 & 0.004 & -1.545 & 0.122 \\
\quad Industrial land use     & -0.0005 & 0.003 & -0.183 & 0.855 \\
\quad Residential roads       & -0.0039 & 0.003 & -1.369 & 0.171 \\
\quad Other roads             & -0.0038 & 0.004 & -1.019 & 0.308 \\
\quad Transport POIs          & -0.0053 & 0.004 & -1.299 & 0.194 \\
\quad Education POIs          & -0.0007 & 0.003 & -0.229 & 0.819 \\
\quad Health POIs             & -0.0053 & 0.003 & -1.846 & 0.065 \\
\bottomrule
\end{tabular}

\vspace{5pt}
\parbox{0.95\linewidth}{\centering\footnotesize
$N = 112$ observations (56 city clusters), $R^2 = 0.621$, adjusted $R^2 = 0.542$, 
$F(19,55) = 7.636$, $p < 2 \times 10^{-9}$.
}
\caption{\textbf{Association between SHAP shifts and mobility 
network similarity across cities, with city-clustered standard errors.}
Same ordinary least squares (OLS) specification as Table 1: 
regression of the Common Part of Commuters (CPC) between weekday and holiday 
mobility networks on feature-specific SHAP shifts, controlling for direction 
and region. Each city contributes two observations, corresponding to origin- 
and destination-side SHAP shifts, which share the same CPC. Continuous 
predictors are the log-transformed absolute differences in SHAP values 
between weekday and holiday regimes for each feature. Destination and Asia 
are the reference categories for direction and region, respectively. 
Point estimates are identical to the main-text model; standard errors are 
cluster-robust with clustering by city (56 clusters), and are reported 
alongside $z$-statistics and two-sided $p$-values.}
\label{tab:model_summary_cluster}
\end{table}

\end{document}